\pdfoutput=1
\documentclass[aps,superscriptaddress,onecolumn,10pt,prx]{revtex4-2}

\usepackage{amsmath,mathtools,amsthm,amssymb}
\usepackage[dvipsnames]{xcolor}
\usepackage{bbm}
\usepackage{dsfont}
\usepackage{bm}
\usepackage{enumitem}
\usepackage{graphicx}
\usepackage{pgfplots}
\usepgfplotslibrary{groupplots}
\usetikzlibrary{arrows.meta,calc,positioning,decorations.pathreplacing}
\pgfplotsset{compat=1.18}
\usepackage[a4paper, total={6.3in, 9.4in}]{geometry}
\definecolor{myrefcolor}{rgb}{0.067,0.5,0.5}
\usepackage[breaklinks,colorlinks=true,linkcolor=myrefcolor,citecolor=myrefcolor,urlcolor=myrefcolor]{hyperref}
\usepackage[capitalize]{cleveref}
\usepackage{orcidlink}

\newtheorem*{theorem*}{Theorem}
\newtheorem*{corollary*}{Corollary}
\newtheorem*{proposition*}{Proposition}
\newtheorem{theorem}{Theorem}
\newtheorem{lemma}{Lemma}
\newtheorem{proposition}{Proposition}
\newtheorem{definition}{Definition}
\newtheorem{corollary}{Corollary}

\theoremstyle{remark}

\crefname{fact}{Fact}{Facts}

\newcommand{\be}{\begin{equation}\begin{aligned}\hspace{0pt}}
\newcommand{\ee}{\end{aligned}\end{equation}}
\newcommand{\bbb}{\begin{equation*}\begin{aligned}}
\newcommand{\eee}{\end{aligned}\end{equation*}}
\newcommand{\cyc}[1]{\#(#1)}
\newcommand{\id}{\mathds{1}}
\newcommand{\ket}[1]{\lvert #1\rangle}
\newcommand{\bra}[1]{\langle #1\rvert}

\newcommand{\F}{\mathbb{F}}
\newcommand{\CC}{\mathbb{C}}
\newcommand{\ZZ}{\mathbb{Z}}
\newcommand{\EE}{\mathbb{E}}
\newcommand{\one}{\mathbf{1}}
\newcommand{\qi}[1]{[#1]_q}
\newcommand{\qbin}[2]{\genfrac{[}{]}{0pt}{}{#1}{#2}_{q}}
\newcommand{\qqbin}[2]{\genfrac{[}{]}{0pt}{}{#1}{#2}_{q^2}}
\newcommand{\tbin}[2]{\genfrac{[}{]}{0pt}{}{#1}{#2}_{2}}
\newcommand{\poch}[2]{(#1;q)_{#2}}
\newcommand{\Sig}{\Sigma_{k}(q)}
\newcommand{\BM}{\mathfrak{A}_k}
\newcommand{\qf}{\mathfrak{q}}

\newcommand{\Wg}{\mathrm{Wg}}

\newcommand{\cC}{\mathrm{Cl}}
\newcommand{\cU}{\mathrm{U}}
\newcommand{\cO}{\mathrm{O}}
\newcommand{\USp}{\mathrm{USp}}
\newcommand{\cS}{\mathrm{S}}

\DeclareMathOperator{\Tr}{Tr}
\DeclareMathOperator{\tr}{tr}
\DeclareMathOperator{\rank}{rank}
\DeclareMathOperator{\Span}{span}
\DeclareMathOperator{\com}{Com}

\DeclareMathOperator{\Gen}{Gen}

\DeclareMathOperator{\sgn}{sign}

\newcommand{\dist}{{\mathsf{d}}}
\newcommand{\inta}{{\mathsf{a}}}
\newcommand{\intb}{{\mathsf{b}}}
\newcommand{\intc}{{\mathsf{c}}}

\allowdisplaybreaks
\makeatletter
\renewcommand{\subsubsection}{\@startsection{subsubsection}{3}{0pt}%
  {1.5ex plus 1ex minus .2ex}%
  {1ex plus .2ex}%
  {\bfseries}}
\makeatother
\newcommand{\nocontentsline}[3]{}

\newcommand\stoptoc{\let\addcontentsline\nocontentsline}
\definecolor{csky}{RGB}{152,204,229}\definecolor{cnavy}{RGB}{23,44,81}
\definecolor{cteal}{RGB}{100,153,157}\definecolor{cmauve}{RGB}{183,97,104}
\definecolor{b1}{RGB}{158,202,225}\definecolor{b2}{RGB}{107,174,214}\definecolor{b3}{RGB}{66,146,198}
\definecolor{b4}{RGB}{33,113,181}\definecolor{b5}{RGB}{8,81,156}\definecolor{b6}{RGB}{8,48,107}
\definecolor{o1}{RGB}{233,208,210}\definecolor{o2}{RGB}{219,176,180}\definecolor{o3}{RGB}{205,144,149}
\definecolor{o4}{RGB}{183,97,104}\definecolor{o5}{RGB}{146,78,83}\definecolor{o6}{RGB}{101,53,57}
\pgfplotsset{
  nb/.style={scale only axis,
    tick label style={font=\large},label style={font=\Large},
    tick align=outside,xtick pos=bottom,ytick pos=left,major tick length=3.2pt,
    xminorticks=false,yminorticks=false,
    yticklabel style={inner xsep=2pt},xticklabel style={inner ysep=2.5pt},
    ylabel near ticks,ylabel style={inner sep=1pt},
    every axis x label/.style={at={(rel axis cs:0.94,0)},anchor=base,yshift=-16.5pt,inner sep=0pt,font=\Large},
    legend style={font=\large,draw=none,fill=none,legend cell align=left,row sep=0.5pt,inner sep=1pt,
      /tikz/every even column/.append style={column sep=6pt}},
    every axis plot/.append style={line width=0.85pt},unbounded coords=jump},
  lom/.style={line width=0.65pt,mark=o,mark size=2.2pt,mark options={solid,line width=0.75pt,fill=none},
    legend image code/.code={\draw[##1] (0cm,0cm)--(0.5cm,0cm);\draw[##1,mark indices={},mark repeat=1,mark phase=1] plot coordinates {(0.25cm,0cm)};}},
  ytop/.style={ylabel style={rotate=-90,at={(rel axis cs:0,#1)},anchor=east,xshift=-5pt,inner sep=0pt,font=\Large}},
  /tikz/thk/.style={black,line width=1.05pt,dash pattern=on 6pt off 3pt},
}
\newcommand{\plab}[4]{\node[anchor=#3,font=\Large,inner sep=4pt] at (rel axis cs:#1,#2) {#4};}
\newcommand{\ybn}{0.56}
\newcommand{\ydiag}[4]{\foreach \a/\b/\c in {#4}{\node[ybx,#1] at ({#2+\ybn*(\b-0.5)},{#3-\ybn*(\a-0.5)}) {$\c$};}}
\newcommand{\sphlevel}[5]{%
  \draw[gray!60,line width=0.5pt] ({#2-0.25*#1},{#3})--({#2+0.25*#1},{#3});
  \foreach \v [count=\n from 0] in {#5}{
    \draw[cnavy,line width=1.4pt] ({#2+0.5*\n-0.25*(#1-1)},{#3})--({#2+0.5*\n-0.25*(#1-1)},{#3+#4*\v});
    \node[circle,draw=cnavy,fill=csky,line width=0.9pt,inner sep=0pt,minimum size=6.5pt] at ({#2+0.5*\n-0.25*(#1-1)},{#3+#4*\v}) {};
  }}
\newcommand{\sphaxis}[3]{\pgfmathtruncatemacro{\sphmax}{#1-1}\foreach \n in {0,...,\sphmax}{\node[anchor=base,gray!70!black] at ({#2+0.5*\n-0.25*(#1-1)},{#3-0.42}) {$\n$};}
  \node[anchor=base,gray!70!black] at ({#2+0.25*#1+0.22},{#3-0.42}) {$\dist$};}
\tikzset{
  wbox/.style={draw=cnavy,fill=csky!60,rounded corners=2.5pt,line width=0.8pt,inner sep=0pt},
  wwire/.style={black,line width=0.8pt},
  ybx/.style={draw,line width=0.7pt,minimum size=\ybn cm,inner sep=0pt,outer sep=0pt,font=\small},
  yin/.style={draw=cnavy,fill=csky!55,text=black},
  yout/.style={draw=gray!70,fill=gray!8,text=gray!70!black},
  yor/.style={draw=cmauve!75!black,fill=cmauve!30,text=black},
  ysh/.style={draw=cmauve!75!black,fill=cmauve!60,text=black},
  yplain/.style={draw=cnavy,fill=white,text=black},
  cedge/.style={gray!55,line width=0.45pt},
  cperm/.style={circle,draw=cnavy,fill=csky,line width=0.8pt,inner sep=0pt,minimum size=6.5pt},
  cnonperm/.style={circle,draw=cmauve,fill=white,line width=1.0pt,inner sep=0pt,minimum size=6.5pt},
  cv/.style={draw=cnavy,fill=csky,line width=0.8pt,inner sep=0pt,minimum size=6.5pt},
  cy1111/.style={cv,circle},cy211/.style={cv,circle},cy31/.style={cv,circle},cy4/.style={cv,circle},
  cy22/.style={cv,rectangle,fill=white,line width=0.9pt,minimum size=6pt},
  pbx/.style={draw=cnavy,fill=csky!45,rounded corners=2.5pt,line width=0.8pt,inner sep=0pt},
  npbx/.style={draw=cmauve,fill=cmauve!18,rounded corners=2.5pt,line width=1.0pt,inner sep=0pt},
}

\begin{document}

\title{Spectral Decomposition of the Clifford-Weingarten Calculus\\ with Applications to Quantum Information and Many-Body Physics}

\author{Beatrice Magni\,\orcidlink{0009-0009-8577-0525}}
\email{bmagni@uni-koeln.de}
\affiliation{Institut f\"ur Theoretische Physik, Universit\"at zu K\"oln, Z\"ulpicher Stra\ss e 77, 50937 K\"oln, Germany}

\author{Xhek Turkeshi\,\orcidlink{0000-0003-1093-3771}}
\email{turkeshi@thp.uni-koeln.de}
\affiliation{Institut f\"ur Theoretische Physik, Universit\"at zu K\"oln, Z\"ulpicher Stra\ss e 77, 50937 K\"oln, Germany}
\affiliation{Forschungszentrum J\"ulich GmbH, Institute of Quantum Control, Peter Gr\"unberg Institut (PGI-8), 52425 J\"ulich, Germany}

\begin{abstract}
Weingarten calculus computes averages of polynomial functions of random unitaries by linearizing them in replica space and expressing them through their symmetry algebra (the commutant). 
For the classical compact groups (unitary, orthogonal, and symplectic), it underlies applications from random matrix theory and quantum information to condensed matter and high-energy physics. 
In many-body systems, explicit calculations expand averages in a natural spanning set of the commutant, such as permutations for the unitary group. 
Because these operators are generally non-orthogonal and possibly linearly dependent, practical evaluations rely on the spectral decomposition of their overlap Gram matrix and its pseudoinverse, the Weingarten matrix. 
For the Clifford group, recent advances give access to these matrices, yet explicit computations have remained limited to polynomials of small order. 
Here, we obtain their spectral decomposition for any number of copies $k$ and qudits $n$ by connecting the Clifford commutant to dual polar graphs. 
We find closed-form expressions for the eigenvalues, multiplicities, and projectors, in direct analogy with the unitary group, where Young tableaux are replaced by hook diagrams. 
For qubits, we also treat the real and quaternionic Clifford groups, corresponding to the orthogonal and symplectic groups, respectively. 
From this decomposition, we derive uniform convergence bounds and frame-potential thresholds for approximate unitary $k$-designs in $t$-doped Clifford circuits down to the linear regime $n\ge k$, and obtain exact analytical predictions for many-body problems at arbitrary copy number: we compute the anticoncentration of random matrix-product states with periodic boundary conditions and solve the purification dynamics of a global model of monitored Clifford circuits for all three groups.
\end{abstract}

\maketitle

\tableofcontents

\section{Introduction}\label{sec:intro}
Averages over random unitaries are ubiquitous in quantum physics, with applications from quantum information theory~\cite{MagesanGambettaEmerson2011,HuangKuengPreskill2020,LeoneOlivieroHamma2022} to condensed matter~\cite{NahumVijayHaah2018,vonKeyserlingk2018,ZhouNahum2019,ChanDeLucaChalker2018PRX, FisherKhemaniNahumVijay2023} and high-energy physics~\cite{CotlerHunterJonesLiuYoshida2017}. Typically, one wishes to compute the average of a polynomial of degree $k$ in the entries of $U$ and of $U^\dagger$, with $U$ drawn uniformly, i.e., with respect to the Haar measure, from a group $\mathcal{G}$ of unitaries. Since any polynomial is a linear combination of monomials, a naive approach is to parametrize $U$ in terms of the group generators and explicitly compute the average of each monomial, $\EE_{U\in\mathcal{G}}\left[U_{i_1 j_1}\cdots U_{i_k j_k} U^\dagger_{l_1 m_1}\cdots U^\dagger_{l_k m_k}\right]$. While practical for small systems, this direct evaluation becomes intractable as the number of generators (or elements, for finite groups) explodes with the system size. It is therefore far more effective to change perspective, which leads to the Weingarten calculus (see Refs.~\cite{CollinsMatsumotoNovak2022,Mele2024, Turkeshi2026LectureNotes} for reviews).

In a nutshell, any such monomial can be linearized in a multi-copy, or replica, space as $\tr\left[A\,U^{\otimes k} O\,U^{\dagger\otimes k}\right]$ for suitable operators $A$ and $O$ acting on $k$ copies of the Hilbert space. By linearity, its average takes the form $\tr\left[A\,\Phi^{(k)}_{\mathcal{G}}(O)\right]$, so that the entire computation reduces to evaluating the twirling operator
\be\label{eq:intro-twirl}
\Phi^{(k)}_{\mathcal{G}}(\bullet)\coloneqq\EE_{U\in\mathcal{G}}\left[U^{\otimes k}\,\bullet\,U^{\dagger\otimes k}\right].
\ee
By invariance of the uniform measure, this is the orthogonal projector onto the algebra of operators that commute with $U^{\otimes k}$ for every $U\in\mathcal{G}$, i.e., the $k$-th order commutant $\com_k(\mathcal{G})$. In many-body physics, these operators are often called \emph{replica symmetries}, as they act on multiple copies of the Hilbert space while leaving the replicated group action invariant. For example, for the unitary group, the operators implementing the permutations of the $k$ copies span the whole commutant, a statement known as Schur-Weyl duality~\cite{GoodmanWallach2009}. In general, expanding the twirling operator in a natural spanning set $\{R(x)\}_{x\in X}$ of the commutant yields
\be\label{eq:intro-wg}
\Phi^{(k)}_{\mathcal{G}}(\bullet)=\sum_{x,y\in X}\Wg_{x,y}\,\tr\left[R(y)^\dagger \bullet\right]\,R(x),\qquad G_{x,y}\coloneqq\tr\left[R(x)^\dagger R(y)\right].
\ee
Here $G$ is the Gram matrix of overlaps of the operators $R(x)$, which are generally non-orthogonal and possibly linearly dependent, and its pseudoinverse $\Wg=G^{+}$ is the Weingarten matrix.

Applying this formalism hinges on computing the pseudoinverse of $G$, which is in general a hard problem. For the classical compact groups, this problem was solved in Refs.~\cite{Weingarten1978,Samuel1980,BrouwerBeenakker1996,Collins2003,CollinsSniady2006,CollinsMatsumoto2009,Matsumoto2013,CollinsMatsumoto2017} by finding the spectral decomposition of $G$ according to the algebraic structure of the commutant. For the unitary group, the Gram matrix is diagonalized by the irreducible representations of the group of permutations, yielding closed-form expressions for its eigenvalues, multiplicities, and projectors in terms of Young tableaux with $k$ boxes. A similar decomposition holds for the orthogonal and symplectic groups~\cite{CollinsSniady2006,CollinsMatsumoto2009,ZinnJustin2010,Matsumoto2013,CollinsMatsumoto2017}, although permutations are replaced by pairings of $2k$ points~\cite{Brauer1937}. These decompositions enable several results in many-body physics,  from operator spreading and the emergence of unitary designs in random circuits~\cite{BrandaoHarrowHorodecki2016,HunterJones2019,SchusterHaferkampHuang2025,HunterJones2018, TanBrouwer2025, TanBrouwer2026a, KhannaKumarVasseurLudwig2026}, to the computation of spectral form factors in quantum chaos~\cite{DiaconisShahshahani1994,ChanDeLucaChalker2018PRX}, and analytical results in monitored quantum dynamics~\cite{BaoChoiAltman2020, JianYouVasseurLudwig2020, DeLucaLiuNahumZhou2023,Gerbino2026}. For a generic group, however, finding the spectral decomposition of the Gram matrix remains an open problem.

A group of particular importance in quantum information science and many-body physics is the Clifford group $\cC_n$ of $n$ qudits of prime local dimension $q$, with Hilbert space dimension $d=q^n$. Clifford operations are the backbone of quantum error correction and fault-tolerant quantum computing~\cite{CalderbankRainsShorSloane1997,Gottesman1998FT,BravyiKitaev2005}. Moreover, at low order the twirling operator of the Clifford group coincides with that of the full unitary group $\cU(d)$,
\be\label{eq:intro-design}
\Phi^{(k)}_{\cC_n}=\Phi^{(k)}_{\cU(d)}\qquad\text{for }k\le2,
\ee
and for qubits also for $k=3$. In other words, the Clifford group is a unitary $2$-design~\cite{DiVincenzoLeungTerhal2002,DankertEtAl2009}, and a $3$-design for qubits~\cite{Zhu2017,Webb2016,KuengGross2015}. This makes random Clifford unitaries a practical resource in experiments on today's quantum devices, from randomized benchmarking~\cite{MagesanGambettaEmerson2011,RothEtAl2018} to classical shadow tomography~\cite{HuangKuengPreskill2020, BertoniEtAl2024}, where one also exploits that Clifford circuits can be efficiently simulated on classical computers~\cite{Gottesman1998,AaronsonGottesman2004}. For the same reason, random Clifford circuits have emerged as minimal models of monitored and measurement-induced dynamics~\cite{LiChenFisher2018,SkinnerRuhmanNahum2019,GullansHuse2020,LiVasseurFisherLudwig2024, SierantTurkeshi2022, FisherKhemaniNahumVijay2023,TurkeshiSierant2024PRL, LiraSolanillaTurkeshiPappalardi2025}.

Analytical computations in all these settings require the Weingarten calculus of the Clifford group, on which major progress has been made in recent years. Building on the invariant theory of self-dual codes~\cite{Runge1996,NebeRainsSloane2001,NebeRainsSloane2006}, Ref.~\cite{GNW2021} showed that the commutant is spanned by operators $R(T)$ labelled by the \emph{stochastic Lagrangian subspaces} $T\in\Sigma_{k}(q)$, which remain a spanning set for all $n$~\cite{NebeScheeren2024}, while Ref.~\cite{BittelEtAl2025} developed an alternative picture in terms of Pauli monomials. These operators also provide the degrees of freedom of random stabilizer tensor networks~\cite{NezamiWalter2020} and of the statistical mechanics of random Clifford circuits~\cite{LiVasseurFisherLudwig2024,MagniChristopoulosDeLucaTurkeshi2025,MagniTurkeshi2025,MagniHeinrichLeoneTurkeshi2026,MagniGerbinoTurkeshiDeLuca2026}. Nevertheless, because $|\Sigma_k(q)|$ grows as $q^{k^2/2}$, explicit computations have remained limited to specific regimes: either settings controlled only by row or column sum rules of the Gram and Weingarten matrices (their uniform sector)~\cite{GNW2021,HaferkampEtAl2023,HinscheEtAl2025,MagniChristopoulosDeLucaTurkeshi2025,MagniHeinrichLeoneTurkeshi2026,LeoneOlivieroHammaEisertBittel2026}, or small copy numbers where the Gram matrix can be inverted symbolically or numerically~\cite{ZhuKuengGrasslGross2016,RothEtAl2018,LeoneOlivieroZhouHamma2021,MagniTurkeshi2025,BittelEtAl2025,CusumanoEspositoHamma2026,Turkeshi2026LectureNotes}, with an exact diagonalization known only for $k=3$~\cite{ZhuMaoYi2024}. This motivates the simple yet challenging question:
\begin{center}
\emph{What is the spectral decomposition of the Clifford-Weingarten calculus?}
\end{center}
The answer is particularly valuable when arbitrary copy numbers are required, as in high-order approximate unitary designs~\cite{HaferkampEtAl2023,LeoneOlivieroHammaEisertBittel2026} and high-moment characterizations of anticoncentration and random tensor networks~\cite{LamiDeNardisTurkeshi2025,MagniChristopoulosDeLucaTurkeshi2025,SauliereEtAl2026, LamiDeLucaTurkeshiDeNardis2025}, or when an analytic continuation in the number of copies is needed, as for the purification of monitored systems~\cite{DeLucaLiuNahumZhou2023,Gerbino2026,MagniGerbinoTurkeshiDeLuca2026}.

In this work, we obtain the spectral decomposition of the Gram and Weingarten matrices of the Clifford group for any number of copies $k$, number of qudits $n$, and prime local dimension $q$. We do so by connecting the algebraic structure of the Clifford commutant to that of \emph{dual polar graphs}. In these highly symmetric, distance-regular graphs, the stochastic Lagrangian subspaces are the vertices, and the Gram matrix depends only on the distance between them; its spectral decomposition then follows from that of the graph~\cite{Stanton1980,BCN1989,KoohestaniObataTanaka2021}. We find closed-form expressions for the eigenvalues, multiplicities, and projectors, in direct analogy with the unitary group: the eigenvalues are products of linear factors in $d=q^n$ determined by \emph{hook diagrams}, which replace Young tableaux. From this decomposition, the Clifford-Weingarten functions follow for any $k$ and $n$, recovering several known results~\cite{ZhuMaoYi2024,GNW2021,BittelEtAl2025} as special cases. For qubits, we also treat the real and quaternionic Clifford groups, which in this analogy correspond to the orthogonal and symplectic groups, respectively: as for the latter, their Gram matrices are related by a change of sign of $d$. 
Finally, this decomposition unlocks both improved quantum-information bounds and exact many-body calculations at arbitrary copy number: we establish size-independent convergence bounds and frame-potential thresholds for approximate unitary $k$-designs in $t$-doped Clifford circuits at $n\ge k$, compute the anticoncentration of random matrix-product states with periodic boundary conditions, and solve the purification dynamics of a global model of monitored Clifford circuits for all three groups.

The rest of this paper is organized as follows. In \cref{sec:overview}, we present the spectral theory behind our results in a nutshell, starting from the example of a particle in a ring. In \cref{sec:preliminaries}, we recall the Weingarten calculus and the spectral decomposition of the Gram matrix for the unitary, orthogonal, and symplectic groups. \Cref{sec:Cliff_dec} contains the spectral decomposition for the complex Clifford group, the Clifford-Weingarten functions, and the extension to the real and quaternionic Clifford groups. Applications to quantum information and many-body physics are presented in \cref{sec:applications}, with technical proofs for doped Clifford circuits collected in Appendix~\ref{app:doped}, and \cref{sec:conclusion} contains our conclusions and outlook.

\section{Kurzgesagt}\label{sec:overview}
In this section, we outline the general strategy behind our spectral decomposition and preview our main results for the Clifford groups (\cref{sec:overview-clifford}) and their applications (\cref{sec:overview-apps}).

Consider the natural spanning set $\{R(x)\}_{x\in X}$ of the commutant introduced in \cref{eq:intro-wg}. For all cases of interest in this work, its elements are indexed by the vertices $x\in X$ of a graph, with a notion of relative position $s(x,y)$ between any two vertices such that the Gram matrix depends only on $s(x,y)$,
\be
G_{x,y}=\tr\left[R(x)^\dagger R(y)\right] = F\left(s(x,y)\right),
\ee
for some function $F$. Defining the matrices $A_s$ with entries $(A_s)_{x,y}=1$ if $s(x,y)=s$ and $0$ otherwise, we can decompose the Gram matrix as $G = \sum_s F(s)A_s$.

These matrices commute and can be diagonalized simultaneously whenever the vertex set $X$ is sufficiently symmetric, a result formalized in harmonic analysis by the theory of Gelfand pairs~\cite{CeccheriniSilbersteinScarabottiTolli2008,Macdonald1995,BannaiIto1984}. The underlying mechanism rests on two properties of a symmetry group $\mathfrak{G}$ acting on $X$. First, whenever two pairs of vertices have the same relative position $s$ if and only if they lie in the same orbit of $\mathfrak{G}$, then the matrices $A_s$ form a basis of the algebra of $\mathfrak{G}$-invariant matrices, which is closed under matrix multiplication. Second, if any two vertices $x,y\in X$ can be exchanged by an element of $\mathfrak{G}$, then every matrix in this algebra is symmetric; since the product of any two $\mathfrak{G}$-invariant matrices must also be symmetric, all $A_s$ commute. As a consequence, the matrices $A_s$ are simultaneously diagonalizable, and the orthogonal projectors onto their common eigenspaces form a second basis of the same algebra: there are therefore as many eigenspaces as distinct relative positions, and the entries of each projector again depend only on $s(x,y)$.

These common eigenspaces $V_\lambda$, also called \emph{sectors}, consequently encode the full spectral decomposition of $G$. Denoting by $E_\lambda$ the orthogonal projector onto $V_\lambda$ and by $m_\lambda = \tr E_\lambda$ its multiplicity, we can write
\be\label{eq:general-spec}
G = \sum_\lambda g_\lambda E_\lambda,\qquad
(E_\lambda)_{x,y} = \frac{m_\lambda}{|X|}\,\omega_\lambda\left(s(x,y)\right),
\ee
where $\omega_\lambda$ is the \emph{spherical function} of the sector $V_\lambda$, normalized so that $\omega_\lambda\left(s(x,x)\right)=1$ (since all diagonal entries of $E_\lambda$ are equal by $\mathfrak{G}$-invariance and sum to $m_\lambda$). Taking the diagonal entry of $G E_\lambda = g_\lambda E_\lambda$ then yields the eigenvalues directly as the transform of $F$ with the spherical functions,
\be\label{eq:general-eig}
g_\lambda = \sum_s k_s\,F(s)\,\omega_\lambda(s),
\ee
where $k_s$ is the number of vertices at relative position $s$ from a given vertex. Once this decomposition is known, every function of $G$ follows immediately. In particular, the Weingarten matrix is $\Wg = \sum_\lambda E_\lambda/g_\lambda$, with the sum restricted to $g_\lambda \neq 0$. To make this procedure clear, we first illustrate it using an example from undergraduate quantum mechanics: a particle in a ring.

\subsection{The quantum particle in a ring}\label{sec:ring}

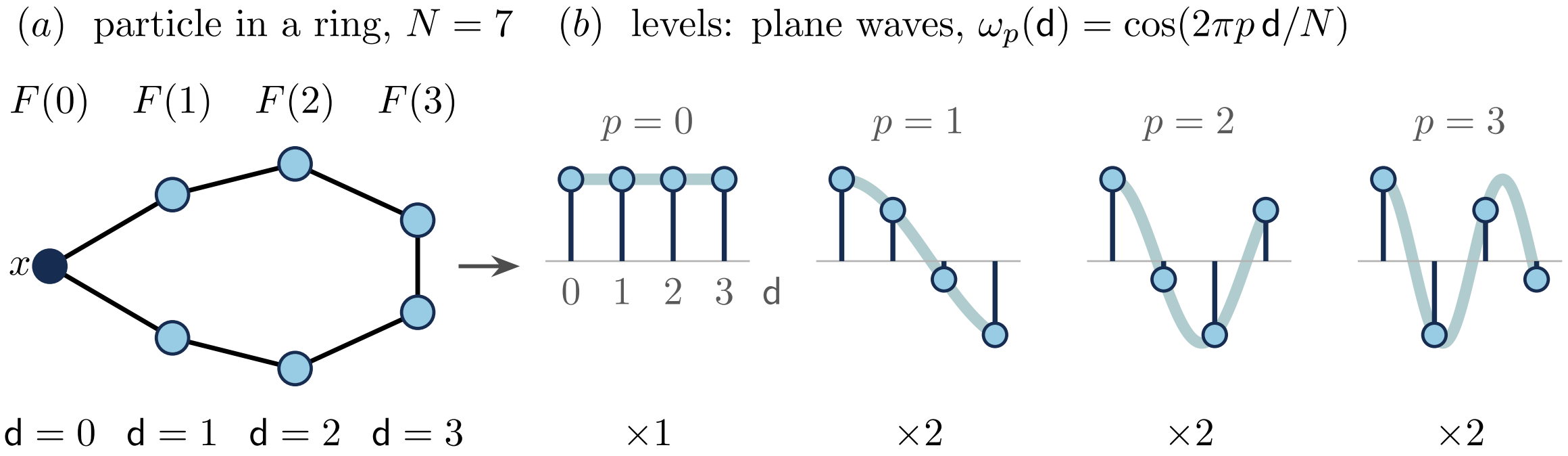
\begin{figure}[t]
\centering
% the continuous form of a plane wave, behind the stems of its spherical function
\newcommand{\ringwave}[4]{\draw[cteal,line width=3.2pt,opacity=0.5,line cap=round] plot[domain=0:3,samples=61,smooth,variable=\x] ({#1-0.75+0.5*\x},{#2+#3*(#4)});}
\begin{tikzpicture}[font=\fontsize{10.8}{13}\selectfont,>=Stealth,site/.style={cperm,minimum size=9pt,line width=0.9pt}]
% ---------------- (a) the ring of N = 7 sites, drawn in layers of the distance from the site x
\node[anchor=base west] at (-0.45,2.25) {$(a)$\ \ particle in a ring, $N=7$};
\draw[black,line width=1.3pt] (0,0)--(1.2,0.7)--(2.4,1.0)--(3.6,0.45)--(3.6,-0.45)--(2.4,-1.0)--(1.2,-0.7)--cycle;
\node[site,fill=cnavy] at (0,0) {};
\foreach \x/\y in {1.2/0.7,1.2/-0.7,2.4/1.0,2.4/-1.0,3.6/0.45,3.6/-0.45}{\node[site] at (\x,\y) {};}
\foreach \x/\i in {0/0,1.2/1,2.4/2,3.6/3}{
  \node[anchor=base] at (\x,1.5) {$F(\i)$};
  \node[anchor=base] at (\x,-1.75) {$\dist=\i$};
}
\node[anchor=east,inner sep=5pt] at (0,0) {$x$};
\draw[->,line width=1.1pt,black!70] (4.0,0)--(4.6,0);
% ---------------- (b) levels: plane waves
\node[anchor=base west] at (4.85,2.25) {$(b)$\ \ levels: plane waves, $\omega_p(\dist)=\cos(2\pi p\,\dist/N)$};
\ringwave{5.85}{0.05}{0.8}{1}\sphlevel{4}{5.85}{0.05}{0.8}{1,1,1,1}\sphaxis{4}{5.85}{0.05}
\ringwave{8.5}{0.05}{0.8}{cos(360*\x/7)}\sphlevel{4}{8.5}{0.05}{0.8}{1,0.6235,-0.2225,-0.9010}
\ringwave{11.15}{0.05}{0.8}{cos(720*\x/7)}\sphlevel{4}{11.15}{0.05}{0.8}{1,-0.2225,-0.9010,0.6235}
\ringwave{13.8}{0.05}{0.8}{cos(1080*\x/7)}\sphlevel{4}{13.8}{0.05}{0.8}{1,-0.9010,0.6235,-0.2225}
\foreach \x/\p/\m in {5.85/0/1,8.5/1/2,11.15/2/2,13.8/3/2}{
  \node[anchor=base,gray!70!black] at (\x,1.3) {$p=\p$};
  \node[anchor=base] at (\x,-1.75) {$\times\m$};
}
\end{tikzpicture}
\caption{\textit{Toy model of spectral decomposition via Gelfand pairs: a particle in a ring.} (a) A ring of $N=7$ sites grouped by their distance $\dist$ from a reference site $x$ (dark), with matrix entries $G_{xy}=F(\dist)$ and $k_{\dist}=1,2,2,2$ sites at distance $\dist$. (b) The $M+1=4$ sectors $p=0,\dots,3$ (multiplicities $\times m_p$ below), spanned by plane waves with momenta $\pm p$. Stems show the spherical functions $\omega_p(\dist)$ at $\dist=0,1,2,3$ (solid curves: $\cos(2\pi p\,\dist/N)$ at continuous $\dist$), yielding the eigenvalues $\sum_{\dist} k_{\dist} F(\dist)\,\omega_p(\dist)$. This picture compares with the Clifford group in \cref{fig:overview}.}
\label{fig:ring}
\end{figure}

Let us consider a particle moving around a tight-binding ring of $N$ sites, $X = \{0, 1, \dots, N-1\}$, with $N = 2M+1$ odd to avoid a special case [\cref{fig:ring}]. 
Here, the underlying symmetry $\mathfrak{G}$ is the dihedral group of the ring, generated by the one-site shift operator $\mathsf{S}$, acting as $x \mapsto x+1 \bmod N$ on sites (and $(\mathsf{S}u)(x)=u(x+1)$ on functions), and the reflection $x \mapsto -x \bmod N$. 
Two pairs of sites lie in the same orbit of $\mathfrak{G}$ if and only if they are at the same distance along the ring, so the relative position $s(x,y)$ reduces to the graph distance $\dist(x,y) \in \{0, 1, \dots, M\}$. 
Moreover, any two sites $x$ and $y$ can be exchanged by combining shifts with reflection. Both conditions of the Gelfand-pair mechanism above are thus satisfied.

The Hamiltonian $G$ of a particle that hops by $\dist$ sites with amplitude $F(\dist)$ has entries depending only on this distance,
\begin{equation}
  G_{{x,y}} = F\left(\dist(x,y)\right),
  \label{eq:ring-G}
\end{equation}
and decomposes as $G = \sum_{\dist=0}^{M} F(\dist) A_{\dist}$, where $(A_{\dist})_{{x,y}} = 1$ if $\dist(x,y) = \dist$ and $0$ otherwise. For graphs, we call $A_{\dist}$ the \emph{distance-$\dist$ adjacency matrix}, borrowing from the standard nomenclature for $\dist=1$. In terms of the shift operator $\mathsf{S}$, we have $A_0 = \mathds{1}$ and $A_{\dist} = \mathsf{S}^{\dist} + \mathsf{S}^{-\dist}$ for $\dist \geq 1$. As guaranteed by $\mathfrak{G}$-invariance (and directly by translation invariance), the matrices $A_{\dist}$ commute, and by Bloch's theorem the plane waves $u_p(x) = e^{2\pi i p x/N}$ ($p = -M,\dots,M$) are their common eigenvectors, independently of $F$:
\begin{equation}
  A_{\dist}\, u_p = 2\cos\left(\frac{2\pi p\,\dist}{N}\right)\, u_p \quad (\dist \geq 1),
  \qquad
  G\, u_p = \left[F(0) + \sum_{\dist=1}^{M} 2F(\dist)\cos\left(\frac{2\pi p\,\dist}{N}\right)\right] u_p.
  \label{eq:ring-eig}
\end{equation}
Because reflection reverses momentum, the counter-propagating waves $u_p$ and $u_{-p}$ share the same eigenvalue for every $A_{\dist}$. 
The common eigenspaces (sectors) are therefore $V_p = \operatorname{span}\{u_p, u_{-p}\}$ for $p = 0, 1, \dots, M$, matching the $M+1$ distinct distances, with multiplicities $m_0 = 1$ and $m_p = 2$ for $p \geq 1$. 
The orthogonal projector onto $V_p$ is $E_0 = \frac{1}{N} u_0 u_0^\dagger$ and $E_p = \frac{1}{N}\left(u_p u_p^\dagger + u_{-p} u_{-p}^\dagger\right)$ for $p \geq 1$. Its matrix elements read, for all $p = 0, 1, \dots, M$,
\begin{equation}
  (E_p)_{{x,y}} = \frac{m_p}{N}\cos\left(\frac{2\pi p\,(x-y)}{N}\right)
  = \frac{m_p}{N}\,\omega_p\left(\dist(x,y)\right),
  \qquad
  \omega_p(\dist) = \cos\left(\frac{2\pi p\,\dist}{N}\right).
  \label{eq:ring-proj}
\end{equation}
Summing the opposite plane waves $u_{\pm p}$ cancels the directional phase and leaves the spherical function $\omega_p(\dist)$ of \cref{eq:general-spec}. Likewise, the eigenvalues in \cref{eq:ring-eig} match \cref{eq:general-eig} with $k_0 = 1$ and $k_{\dist} = 2$ for $\dist \geq 1$.

In this sense, the theory of Gelfand pairs generalizes Bloch's theorem from the ring to any symmetry group $\mathfrak{G}$ that can exchange pairs of vertices, replacing plane waves with the spherical functions of $\mathfrak{G}$ while preserving two key features: the eigenbasis is independent of $F$, and there are as many sectors as distinct relative positions. 
While a similar structure underlies the classical compact groups (briefly reviewed in \cref{sec:preliminaries}), the same mechanism applies directly to the Clifford groups. There, $\mathfrak{G}$ is the orthogonal group of a quadratic form over $\F_q$ in the complex case and the symplectic group over $\F_2$ in the real and quaternionic cases, with the dual $q$-Krawtchouk polynomials as spherical functions~\cite{Stanton1980,BCN1989}; we now preview the resulting spectral decomposition (derived in full in \cref{sec:Cliff_dec}).

\subsection{The spectrum of the Clifford Gram matrix}\label{sec:overview-clifford}

Given a prime number $q$, we consider $n$ qudits of local dimension $q$, with total Hilbert space $\mathcal{H} = (\mathbb{C}^q)^{\otimes n}$ of dimension $d = q^n$, and $k$ copies of it. The Clifford group $\cC_n$ consists of the unitary transformations (up to global phases) that map the set of Pauli strings $\mathbb{P}_n$ (tensor products of single-qudit Pauli operators) to itself up to a phase $e^{2\pi i m/q}$ with $m\in\F_q$~\cite{BittelEtAl2025}. This is a finite group, so \cref{eq:intro-twirl} becomes the uniform sum $\Phi^{(k)}_{\cC_n}(\bullet)=|\cC_n|^{-1}\sum_{C\in\cC_n}C^{\otimes k}\,\bullet\,C^{\dagger\otimes k}$. Its commutant is spanned by operators $R(T)$ labelled by the \emph{stochastic Lagrangian subspaces} $T\in\Sig$~\cite{GNW2021}, a family of $k$-dimensional subspaces of the vector space $\F_q^{2k}$ whose explicit definition is given in \cref{sec:complex_Clif}. The set $\Sig$ depends on $q$ and $k$, but not on the number of qudits $n$, and contains the permutations $\cS_k$ as a subset.

The key point for this overview is that the elements of $\Sig$ form the vertices of a highly symmetric graph, which we will identify as a \emph{dual polar graph}~\cite{Stanton1980,BCN1989} [\cref{fig:overview}(a)]. Two subspaces are adjacent when they intersect in a subspace of dimension $k-1$, and the resulting graph distance is $\dist(T,T')\coloneqq k-\dim(T\cap T')$. In this notation, the Gram matrix takes the form of \cref{eq:ring-G},
\be\label{eq:gram-nutshell}
G_{T,T'}=\tr\left[R(T)^\dagger R(T')\right]=d^{\,k-\dist(T,T')},
\ee
with $F(\dist)=d^{\,k-\dist}$. The strategy of the ring therefore carries over directly: $G$ decomposes in terms of the commuting distance-$\dist$ adjacency matrices $A_{\dist}$, yielding $k$ sectors labelled by $j=0,\dots,k-1$, one for each distance. The spherical functions for this graph are known in the literature as the dual $q$-Krawtchouk polynomials~\cite{Stanton1980,KoekoekLeskySwarttouw2010}. Altogether, this leads to the main result of this work.

\begin{theorem}[Spectral decomposition of the Gram matrix]\label{thm:gram-nutshell}
For every prime $q$, $k\ge1$, and $n\ge0$, with $r=k-1$, the Gram matrix of the Clifford group is diagonalized as $G=\sum_{j=0}^rg_j(d)\,E_j$, with
\begin{equation}
    \label{eq:gj-nutshell}
g_j(d)=d\prod_{l=0}^{r-j-1}(d+q^l)\prod_{l=0}^{j-1}(d-q^l),\qquad
(E_j)_{T,T'}=\frac{m_j}{|\Sig|}\,\omega_j\left(\dist(T,T')\right),
\end{equation}
where the orthogonal projectors $E_j$ do not depend on $n$, their ranks are
\begin{equation}
    m_j = \frac{q^j+q^{r-j}}{1+q^r}\qqbin{r}{j},
    \label{eq:Clif_multiplicity}
\end{equation}
and the spherical functions $\omega_j$ are the dual $q$-Krawtchouk polynomials~\cite{KoekoekLeskySwarttouw2010}, defined by the generating function
\begin{equation}
    \label{eq:omega-nutshell}
\mathcal{K}_j(z)\coloneqq\sum_{\dist=0}^{r}k_{\dist}\,\omega_j(\dist)\,z^{\dist}=\prod_{l=0}^{r-j-1}(1+q^lz)\prod_{l=0}^{j-1}(1-q^lz),\qquad k_{\dist}=q^{\binom{\dist}{2}}\qbin{r}{\dist},
\end{equation}
with $k_{\dist}$ the number of labels at distance $\dist$ from a given one. Moreover, the eigenvalues $g_j(d)$ with $j\le\min(n,r)$ are positive and distinct, while $g_j(d)=0$ for $j>n$.
\end{theorem}

The symbol $\qbin{a}{b} = \prod_{i=1}^b\frac{q^{a-b+i}-1}{q^i-1}$ is the Gaussian binomial, which in \cref{eq:Clif_multiplicity} appears in base $q^2$. The closed form of the spherical functions is given in \cref{eq:omega}. As for the ring, the eigenvalue is the transform of $F(\dist)=d^{\,k-\dist}$ with the spherical functions, $g_j(d)=\sum_{\dist} k_{\dist} F(\dist)\,\omega_j(\dist)=d^k\mathcal{K}_j(1/d)$, which yields the product in \cref{eq:gj-nutshell}. 

\subsubsection{Hook diagrams: the parallel with the unitary group}\label{sec:overview-hooks}
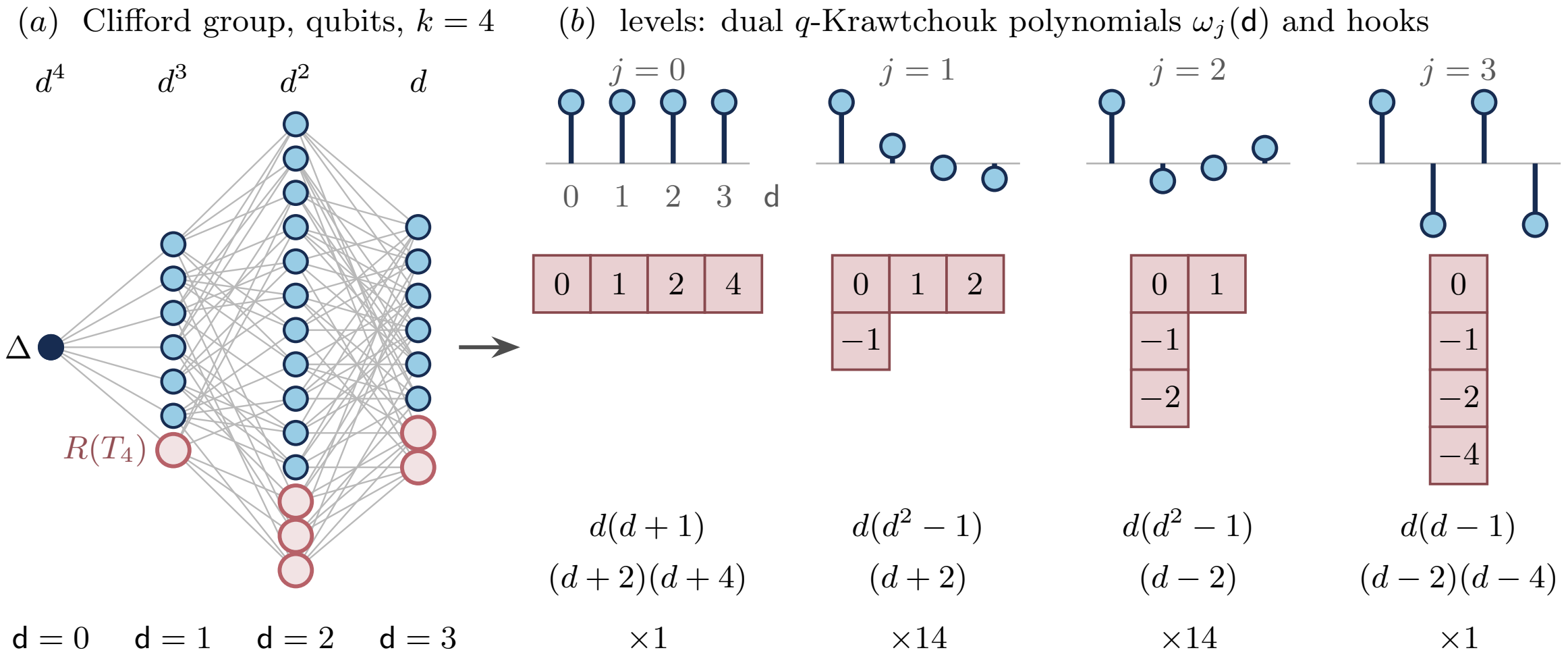
\begin{figure}[t]
\centering
\begin{tikzpicture}[font=\small,>=Stealth,omg/.style={cnonperm,fill=cmauve!18,line width=1.1pt,minimum size=9pt}]
% ---------------- (a) Clifford group of qubits: dual polar graph D_3(2), drawn in layers of the distance from the identity
\node[anchor=base west] at (-0.45,3.1) {$(a)$\ \ Clifford group, qubits, $k=4$};
\begin{scope}[xscale=0.8276,yscale=1.6]
\draw[cedge] (4.350,0.735)--(2.900,1.365);
\draw[cedge] (4.350,0.735)--(2.900,0.945);
\draw[cedge] (4.350,0.735)--(2.900,-1.155);
\draw[cedge] (4.350,0.735)--(2.900,0.525);
\draw[cedge] (4.350,0.735)--(2.900,0.105);
\draw[cedge] (4.350,0.735)--(2.900,-0.315);
\draw[cedge] (4.350,0.735)--(2.900,-0.525);
\draw[cedge] (4.350,0.525)--(2.900,1.365);
\draw[cedge] (4.350,0.525)--(2.900,0.945);
\draw[cedge] (4.350,0.525)--(2.900,0.735);
\draw[cedge] (4.350,0.525)--(2.900,0.315);
\draw[cedge] (4.350,0.525)--(2.900,0.105);
\draw[cedge] (4.350,0.525)--(2.900,-1.365);
\draw[cedge] (4.350,0.525)--(2.900,-0.735);
\draw[cedge] (4.350,-0.525)--(2.900,1.365);
\draw[cedge] (4.350,-0.525)--(2.900,-0.945);
\draw[cedge] (4.350,-0.525)--(2.900,-1.155);
\draw[cedge] (4.350,-0.525)--(2.900,0.315);
\draw[cedge] (4.350,-0.525)--(2.900,-0.105);
\draw[cedge] (4.350,-0.525)--(2.900,-1.365);
\draw[cedge] (4.350,-0.525)--(2.900,-0.525);
\draw[cedge] (4.350,0.315)--(2.900,1.365);
\draw[cedge] (4.350,0.315)--(2.900,-0.945);
\draw[cedge] (4.350,0.315)--(2.900,0.735);
\draw[cedge] (4.350,0.315)--(2.900,0.525);
\draw[cedge] (4.350,0.315)--(2.900,-0.105);
\draw[cedge] (4.350,0.315)--(2.900,-0.315);
\draw[cedge] (4.350,0.315)--(2.900,-0.735);
\draw[cedge] (4.350,0.105)--(2.900,1.155);
\draw[cedge] (4.350,0.105)--(2.900,-0.945);
\draw[cedge] (4.350,0.105)--(2.900,0.735);
\draw[cedge] (4.350,0.105)--(2.900,0.315);
\draw[cedge] (4.350,0.105)--(2.900,0.105);
\draw[cedge] (4.350,0.105)--(2.900,-0.315);
\draw[cedge] (4.350,0.105)--(2.900,-0.525);
\draw[cedge] (4.350,-0.735)--(2.900,1.155);
\draw[cedge] (4.350,-0.735)--(2.900,-0.945);
\draw[cedge] (4.350,-0.735)--(2.900,-1.155);
\draw[cedge] (4.350,-0.735)--(2.900,0.525);
\draw[cedge] (4.350,-0.735)--(2.900,0.105);
\draw[cedge] (4.350,-0.735)--(2.900,-1.365);
\draw[cedge] (4.350,-0.735)--(2.900,-0.735);
\draw[cedge] (4.350,-0.105)--(2.900,1.155);
\draw[cedge] (4.350,-0.105)--(2.900,0.945);
\draw[cedge] (4.350,-0.105)--(2.900,0.735);
\draw[cedge] (4.350,-0.105)--(2.900,0.525);
\draw[cedge] (4.350,-0.105)--(2.900,-0.105);
\draw[cedge] (4.350,-0.105)--(2.900,-1.365);
\draw[cedge] (4.350,-0.105)--(2.900,-0.525);
\draw[cedge] (4.350,-0.315)--(2.900,1.155);
\draw[cedge] (4.350,-0.315)--(2.900,0.945);
\draw[cedge] (4.350,-0.315)--(2.900,-1.155);
\draw[cedge] (4.350,-0.315)--(2.900,0.315);
\draw[cedge] (4.350,-0.315)--(2.900,-0.105);
\draw[cedge] (4.350,-0.315)--(2.900,-0.315);
\draw[cedge] (4.350,-0.315)--(2.900,-0.735);
\draw[cedge] (2.900,1.365)--(1.450,0.630);
\draw[cedge] (2.900,1.365)--(1.450,0.210);
\draw[cedge] (2.900,1.365)--(1.450,0.000);
\draw[cedge] (2.900,1.155)--(1.450,0.630);
\draw[cedge] (2.900,1.155)--(1.450,0.210);
\draw[cedge] (2.900,1.155)--(1.450,0.000);
\draw[cedge] (2.900,0.945)--(1.450,0.630);
\draw[cedge] (2.900,0.945)--(1.450,-0.630);
\draw[cedge] (2.900,0.945)--(1.450,-0.210);
\draw[cedge] (2.900,-0.945)--(1.450,0.630);
\draw[cedge] (2.900,-0.945)--(1.450,-0.630);
\draw[cedge] (2.900,-0.945)--(1.450,-0.210);
\draw[cedge] (2.900,0.735)--(1.450,0.420);
\draw[cedge] (2.900,0.735)--(1.450,-0.630);
\draw[cedge] (2.900,0.735)--(1.450,0.000);
\draw[cedge] (2.900,-1.155)--(1.450,0.420);
\draw[cedge] (2.900,-1.155)--(1.450,-0.630);
\draw[cedge] (2.900,-1.155)--(1.450,0.000);
\draw[cedge] (2.900,0.525)--(1.450,0.420);
\draw[cedge] (2.900,0.525)--(1.450,0.210);
\draw[cedge] (2.900,0.525)--(1.450,-0.210);
\draw[cedge] (2.900,0.315)--(1.450,0.420);
\draw[cedge] (2.900,0.315)--(1.450,0.210);
\draw[cedge] (2.900,0.315)--(1.450,-0.210);
\draw[cedge] (2.900,0.105)--(1.450,0.630);
\draw[cedge] (2.900,0.105)--(1.450,0.420);
\draw[cedge] (2.900,0.105)--(1.450,-0.420);
\draw[cedge] (2.900,-0.105)--(1.450,0.630);
\draw[cedge] (2.900,-0.105)--(1.450,0.420);
\draw[cedge] (2.900,-0.105)--(1.450,-0.420);
\draw[cedge] (2.900,-0.315)--(1.450,0.210);
\draw[cedge] (2.900,-0.315)--(1.450,-0.630);
\draw[cedge] (2.900,-0.315)--(1.450,-0.420);
\draw[cedge] (2.900,-1.365)--(1.450,0.210);
\draw[cedge] (2.900,-1.365)--(1.450,-0.630);
\draw[cedge] (2.900,-1.365)--(1.450,-0.420);
\draw[cedge] (2.900,-0.525)--(1.450,0.000);
\draw[cedge] (2.900,-0.525)--(1.450,-0.210);
\draw[cedge] (2.900,-0.525)--(1.450,-0.420);
\draw[cedge] (2.900,-0.735)--(1.450,0.000);
\draw[cedge] (2.900,-0.735)--(1.450,-0.210);
\draw[cedge] (2.900,-0.735)--(1.450,-0.420);
\draw[cedge] (1.450,0.630)--(0.000,0.000);
\draw[cedge] (1.450,0.420)--(0.000,0.000);
\draw[cedge] (1.450,0.210)--(0.000,0.000);
\draw[cedge] (1.450,-0.630)--(0.000,0.000);
\draw[cedge] (1.450,0.000)--(0.000,0.000);
\draw[cedge] (1.450,-0.210)--(0.000,0.000);
\draw[cedge] (1.450,-0.420)--(0.000,0.000);
\node[cperm] at (4.350,0.735) {};
\node[cperm] at (4.350,0.525) {};
\node[omg] at (4.350,-0.525) {};
\node[cperm] at (4.350,0.315) {};
\node[cperm] at (4.350,0.105) {};
\node[omg] at (4.350,-0.735) {};
\node[cperm] at (4.350,-0.105) {};
\node[cperm] at (4.350,-0.315) {};
\node[cperm] at (2.900,1.365) {};
\node[cperm] at (2.900,1.155) {};
\node[cperm] at (2.900,0.945) {};
\node[omg] at (2.900,-0.945) {};
\node[cperm] at (2.900,0.735) {};
\node[omg] at (2.900,-1.155) {};
\node[cperm] at (2.900,0.525) {};
\node[cperm] at (2.900,0.315) {};
\node[cperm] at (2.900,0.105) {};
\node[cperm] at (2.900,-0.105) {};
\node[cperm] at (2.900,-0.315) {};
\node[omg] at (2.900,-1.365) {};
\node[cperm] at (2.900,-0.525) {};
\node[cperm] at (2.900,-0.735) {};
\node[cperm] at (1.450,0.630) {};
\node[cperm] at (1.450,0.420) {};
\node[cperm] at (1.450,0.210) {};
\node[omg] at (1.450,-0.630) {};
\node[cperm] at (1.450,0.000) {};
\node[cperm] at (1.450,-0.210) {};
\node[cperm] at (1.450,-0.420) {};
\node[cperm] at (0.000,0.000) {};
\end{scope}
\foreach \x/\i/\w in {0/0/{d^4},1.2/1/{d^3},2.4/2/{d^2},3.6/3/{d}}{
  \node[anchor=base] at (\x,2.5) {$\w$};
  \node[anchor=base] at (\x,-2.95) {$\dist=\i$};
}
\node[cperm,fill=cnavy] at (0,0) {};
\node[anchor=east,inner sep=5pt] at (0,0) {$\Delta$};
\node[anchor=east,inner sep=2pt,cmauve!80!black] at (1.03,-1.008) {$R(T_4)$};
\draw[->,line width=1.1pt,black!70] (4.0,0)--(4.6,0);
% ---------------- (b) levels: spherical functions, hooks, eigenvalues and multiplicities
\node[anchor=base west] at (4.85,3.1) {$(b)$\ \ levels: dual $q$-Krawtchouk polynomials $\omega_j(\dist)$ and hooks};
\sphlevel{4}{5.85}{1.8}{0.6}{1,1,1,1}\sphaxis{4}{5.85}{1.8}
\sphlevel{4}{8.5}{1.8}{0.6}{1,0.2857,-0.0714,-0.25}
\sphlevel{4}{11.15}{1.8}{0.6}{1,-0.2857,-0.0714,0.25}
\sphlevel{4}{13.8}{1.8}{0.6}{1,-1,1,-1}
\ydiag{yor}{4.73}{0.9}{1/1/0,1/2/1,1/3/2,1/4/4}
\ydiag{yor}{7.66}{0.9}{1/1/0,1/2/1,1/3/2,2/1/-1}
\ydiag{yor}{10.59}{0.9}{1/1/0,1/2/1,2/1/-1,3/1/-2}
\ydiag{yor}{13.52}{0.9}{1/1/0,2/1/-1,3/1/-2,4/1/-4}
\foreach \x/\j/\gA/\gB/\m in {5.85/0/{d(d+1)}/{(d+2)(d+4)}/1,8.5/1/{d(d^2-1)}/{(d+2)}/14,11.15/2/{d(d^2-1)}/{(d-2)}/14,13.8/3/{d(d-1)}/{(d-2)(d-4)}/1}{
  \node[anchor=base,gray!70!black] at (\x,2.62) {$j=\j$};
  \node[anchor=base] at (\x,-1.85) {$\gA$};
  \node[anchor=base] at (\x,-2.35) {$\gB$};
  \node[anchor=base] at (\x,-2.95) {$\times\m$};
}
\end{tikzpicture}
\caption{\textit{Spectral decomposition of the Clifford Gram matrix via Gelfand pairs}. We consider a concrete example for qubits and $k=4$ copies (compare \cref{fig:ring}). (a) The $30$ stochastic Lagrangian subspaces (blue: permutations; mauve: the six non-permutation operators $R(T_4) R(\sigma)$, see \cref{sec:dual_polar}) form the dual polar graph $D_3(2)$, grouped by distance $\dist$ from the identity $\Delta$ (dark), with Gram entries $d^{\,k-\dist}$. (b) The four sectors $j=0,\dots,3$: stems show the dual $q$-Krawtchouk spherical functions $\omega_j(\dist)$ at $\dist=0,1,2,3$, and each hook diagram is filled with its $q$-contents ($0$ and $\pm 2^l$), giving the eigenvalue and multiplicity listed below (\cref{eq:qcontent-nutshell,eq:qhook-nutshell}). Here $(2,2)$ is the smallest Young tableau with no Clifford counterpart (\cref{fig:young}).}
\label{fig:overview}
\end{figure}

There is a simple graphical way to read off the eigenvalues and multiplicities of \cref{thm:gram-nutshell}, in direct parallel with the Young tableaux that organize the Gram matrix of the unitary group [\cref{fig:young}]. For the unitary group, each sector corresponds to a $k$-box Young tableau: its eigenvalue is the product of $d+c(\square)$ over all boxes $\square$, where $c(\square)=b-a$ is the content of the box in row $a$ and column $b$, and its multiplicity is the square of the number of standard fillings, given by the hook length formula. The eigenvalue rule carries over for the Clifford group, with two changes [\cref{fig:overview}(b)], whereas the multiplicity becomes a $q$-analogue of the number of standard fillings rather than of its square. First, only the \emph{hook diagrams} appear, i.e., L-shaped diagrams, including a single row or a single column. For $k$ copies there are $k$ hooks, one per sector: sector $j$ corresponds to the hook $(k-j,1^j)$, composed of a corner box, an \emph{arm} of $r-j$ boxes to its right, and a \emph{leg} of $j$ boxes below it. Second, the content $c(\square)$ is replaced by the \emph{$q$-content} $\kappa_q(c)=\sgn(c)\,q^{|c|-1}$ (with $\kappa_q(0)=0$), so the corner carries $0$, the arm carries $1,q,\dots,q^{r-j-1}$, and the leg carries $-1,-q,\dots,-q^{j-1}$.

\begin{proposition*}[$q$-content and $q$-hook length formulas; informal, see \cref{prp:hooks}]
For sector $j$ with hook $(k-j,1^j)$, the eigenvalue in \cref{eq:gj-nutshell} is dictated by the $q$-content,
\begin{equation}\label{eq:qcontent-nutshell}
g_j(d)=\prod_{\square\in(k-j,1^j)}\left(d+\kappa_q\left(c(\square)\right)\right),
\end{equation}
and the multiplicity in \cref{eq:Clif_multiplicity} is dictated by the hook lengths $h(\square)$ of the boxes in the arm and leg,
\begin{equation}\label{eq:qhook-nutshell}
m_j=\frac{q^{r-j}+q^j}{1+q^r}\;\frac{[r]_{q^2}!}{\prod_{\square\neq\mathrm{corner}}[h(\square)]_{q^2}},\qquad[h]_{q^2}\coloneqq1+q^2+\dots+q^{2(h-1)},
\end{equation}
where $[h]_{q^2}!=[1]_{q^2}[2]_{q^2}\cdots[h]_{q^2}$.
\end{proposition*}
This picture makes the kernel $j>n$ immediate, as the leg then contains $-q^n=-d$, annihilating $g_j(d)$.

\subsubsection{Real and quaternionic Clifford groups}\label{sec:overview-real-quat}
To complete the parallel with the classical compact groups, we also treat the Clifford counterparts of $\cO(d)$ and $\USp(d)$: the \emph{real Clifford group} $\cC^{\mathbb R}_n$, consisting of Clifford unitaries with real entries, commuting with complex conjugation $\mathsf{K}$, $\mathsf{K}^2=1$, and the \emph{quaternionic Clifford group} $\cC^{\mathbb H}_n$, consisting of Clifford unitaries commuting with the antiunitary operator $\Theta=iY_1\mathsf{K}$ ($\Theta^2=-1$). Here we restrict to qubits ($q=2$), since for odd $q$ the non-real phases $e^{2\pi i m/q}$ and odd Hilbert-space dimension $q^n$ obstruct a direct analogue of these antiunitary symmetries. Both groups are analyzed in \cref{sec:real_quater}. 

The commutant of $\cC^{\mathbb R}_n$ is spanned by operators $R(T)$ labelled by the set $\Sigma^{\mathbb R}_k$ of self-dual binary codes $T\subseteq\F_2^{2k}$~\cite{NebeRainsSloane2001}, which extend the stochastic Lagrangian subspaces to account for the additional symmetry $\mathsf{K}$. For $\cC^{\mathbb H}_n$, we construct spanning operators $R^{\mathbb H}(T)$ labelled by the same codes, differing from $R(T)$ by Pauli $Y_1$ operators on a subset of the copies to incorporate $\Theta$ (\cref{sec:real_quater}). In both cases, $\Sigma^{\mathbb R}_k$ carries a highly symmetric graph structure with the same relative distance $\dist(T,T')=k-\dim(T\cap T')$, so the same spectral method applies.

\begin{theorem}[Real and quaternionic Clifford groups]\label{thm:real-quat}
The Gram matrix of the real Clifford group is $G^{\mathbb R}_{T,T'}=d^{\,k-\dist(T,T')}$, with eigenvalues and multiplicities
\be\label{eq:real_eig_mult}
g^{\mathbb R}_j(d)=d\prod_{l=0}^{r-j-1}\left(d+2^{l+1}\right)\prod_{l=0}^{j-1}\left(d-2^l\right),\qquad
m^{\mathbb R}_j=2^j\,\tbin{r}{j}\,\frac{1+2^{\,r+1-2j}}{1+2^{\,r+1-j}}\prod_{i=1}^{j}\frac{1+2^{\,r+1-i}}{1+2^{\,i-1}},
\ee
for $j=0,\dots,r$, and $g^{\mathbb R}_j(d)=0$ for $j>n$. For the quaternionic Clifford group ($n\ge1$), the Gram matrix is $G^{\mathbb H}_{T,T'}=s_Ts_{T'}(-1)^{\dist(T,T')}d^{\,k-\dist(T,T')}$ with signs $s_T=\pm1$, i.e., that of the real group with $d\to -d$ up to signs; its eigenvalues and multiplicities are $g^{\mathbb H}_j(d)=(-1)^k\,g^{\mathbb R}_{r-j}(-d)$ and $m^{\mathbb H}_j=m^{\mathbb R}_{r-j}$, with $g^{\mathbb H}_j(d)=0$ for $j\ge n$.
\end{theorem}

Graphical hook rules analogous to \cref{eq:qcontent-nutshell} also apply to both cases, with the $q$-contents doubled along the arm for $\cC^{\mathbb R}_n$ and along the leg for $\cC^{\mathbb H}_n$, mirroring how $\cO(d)$ and $\USp(d)$ arise from $\cU(d)$ on a hook (\cref{tab:summary}; see \cref{sec:real_quater}). In particular, the $d\to -d$ relation implies that the kernel of $\cC^{\mathbb H}_n$ starts one sector earlier ($j\ge n$), just as $\USp(d)$ sectors vanish beyond $d/2$ rows rather than $d$. Finally, for $k\le3$ all self-dual codes reduce to pairings, recovering the spectra of $\cO(d)$ and $\USp(d)$ and the orthogonal and symplectic $3$-design properties of $\cC^{\mathbb R}_n$ and $\cC^{\mathbb H}_n$~\cite{NebeRainsSloane2001,HashagenFlammiaGrossWallman2018,GuralnickTiep2005,GrevinkEtAl2026}.

\begin{table}[t]
  \centering
  \footnotesize
  \renewcommand{\arraystretch}{1.45}\setlength{\tabcolsep}{2.5pt}
  \begin{tabular}{@{}|@{\hspace{7pt}}l|c|c|c|@{}}
    \hline
    \begin{tabular}[c]{@{}l@{}}\textbf{Compact groups}\\(state of the art)\end{tabular} & \textbf{Unitary} $\cU(d)$ & \textbf{Orthogonal} $\cO(d)$ & \textbf{Symplectic} $\USp(d)$ \\
    \hline
    Young diagrams & $\lambda\vdash k$ & $\lambda\vdash k$ & $\lambda\vdash k$ \\
    Gram eigenvalue & $\prod_{(a,b)\in\lambda}(d+b-a)$ & $\prod_{(a,b)\in\lambda}(d+2b-a-1)$ & $\prod_{(a,b)\in\lambda}(d-2a+b+1)$ \\
    Multiplicity & $(f^\lambda)^2$ & $f^{2\lambda}$ & $f^{\lambda\cup\lambda}$ \\
    \hline
\begin{tabular}[c]{@{}l@{}}\textcolor{cteal}{\textbf{Clifford groups}}\\\textcolor{cteal}{\textbf{(this work)}}\end{tabular} & \textbf{Complex} $\cC_n$, prime $q$ & \textbf{Real} $\cC^{\mathbb R}_n$, $q=2$ & \textbf{Quaternionic} $\cC^{\mathbb H}_n$, $q=2$ \\    \hline
    Hook diagrams & $h_j=(k-j,1^j)$ & $h_j=(k-j,1^j)$ & $h_j=(k-j,1^j)$ \\
    Gram eigenvalue & $\prod_{(a,b)\in h_j}\left(d+\kappa_q(b-a)\right)$ & $\prod_{(a,b)\in h_j}\left(d+2^{[b>a]}\kappa_2(b-a)\right)$ & $\prod_{(a,b)\in h_j}\left(d+2^{[a>b]}\kappa_2(b-a)\right)$ \\
    Multiplicity & $m_j$ & $m^{\mathbb R}_j$ & $m^{\mathbb R}_{r-j}$ \\
    \hline
  \end{tabular}
  \caption{\emph{Gram-matrix spectra of the classical compact and Clifford groups.} Top: classical compact groups (\cref{sec:compact_groups}). Bottom: Clifford groups on $n$ qudits with $d=q^n$ (\cref{thm:gram-nutshell,thm:real-quat}), for $k$ copies and $r=k-1$. Sectors are labelled by $k$-box Young tableaux $\lambda\vdash k$ or hooks $h_j=(k-j,1^j)$ ($0\le j\le r$), with box coordinates $(a,b)$ (row $a$, column $b$). Here $f^\lambda$ is the number of standard Young tableaux of shape $\lambda$, $2\lambda=(2\lambda_1,2\lambda_2,\dots)$, $\lambda\cup\lambda=(\lambda_1,\lambda_1,\lambda_2,\lambda_2,\dots)$, $\kappa_q(c)=\sgn(c)\,q^{|c|-1}$ with $\kappa_q(0)=0$, and $[P]\in\{0,1\}$ is the indicator of $P$ (doubling the arm for $\cC^{\mathbb R}_n$ and the leg for $\cC^{\mathbb H}_n$). The multiplicities $m_j$ and $m^{\mathbb R}_j$ are given in \cref{eq:Clif_multiplicity,eq:real_eig_mult}.}
  \label{tab:summary}
\end{table}

\subsection{Applications}\label{sec:overview-apps}
By reducing $k$-replica Clifford averages to sums over only $k$ sectors, the spectral decomposition enables calculations that were out of reach, or particularly challenging, with prior methods. In \cref{sec:applications}, we illustrate these simplifications through three applications spanning quantum information and many-body physics.

First, we analyze the formation of approximate unitary $k$-designs in \emph{$t$-doped Clifford circuits}, where random Clifford layers are interspersed with $t$ single-qudit non-Clifford gates (\cref{sec:doped}). Using the exact extreme Gram eigenvalues and the dual-polar distance metric, we obtain a $k$-independent spectral gap down to the linear regime $n\ge k$, yielding doping upper bounds $t=O(nk+\log\varepsilon^{-1})$ for relative designs and $t=O(k^2+\log\varepsilon^{-1})$ for additive designs in diamond norm across arbitrary discrete or continuous gates (such as the $\mathrm{T}$ gate), prime dimensions $q$, and the real and quaternionic Clifford groups. For continuous Haar doping on a subgroup with $h>0$ continuous parameters modulo phases, the exact spectrum down to $n=1$ further closes the logarithmic gap in prior bounds and establishes the sharp frame-potential cutoff $t_\varepsilon=(1+o(1))\frac{k^2}{2h\log_q k}$ uniformly for $n\ge k$, both for unitaries and for the induced state ensemble.

Second, we compute the anticoncentration of random \emph{matrix-product states} with periodic boundary conditions, namely the moments of their overlaps with computational basis states (\cref{sec:mps}). Whereas open boundary conditions retain only the uniform sector~\cite{LamiDeNardisTurkeshi2025,MagniChristopoulosDeLucaTurkeshi2025,MagniHeinrichLeoneTurkeshi2026}, periodic boundaries involve all sectors, each weighted by its multiplicity. Using the spectral decomposition, we obtain exact closed-form expressions for every copy number, system size, and bond dimension, as well as the scaling limit, where the moments reduce to the partition function of a particle hopping on the commutant graph.

Third, we solve the replica purification of a global model of monitored Clifford dynamics for any number of replicas, system size, and time (\cref{sec:purification}). Here the sectors correspond to the levels of a death process for the rank of the stabilizer state~\cite{MagniGerbinoTurkeshiDeLuca2026}, and the replica limit can be taken exactly. While the rank decays at different rates across the three Clifford groups, in the quaternionic case the state never fully purifies because of Kramers' degeneracy. For both many-body problems, we also provide the corresponding finite-$d$ results for the classical compact groups in the same framework~\cite{LamiDeNardisTurkeshi2025,DeLucaLiuNahumZhou2023,Gerbino2026}.

\section{Preliminaries}\label{sec:preliminaries}
In this section, we fix our notation and briefly derive the Weingarten formula (\cref{sec:weingarten}), before reviewing the known spectral decompositions of the classical compact groups (\cref{sec:compact_groups}) that serve as the benchmark for the Clifford groups in \cref{sec:Cliff_dec}.

\subsection{Weingarten calculus}\label{sec:weingarten}
Let $\mathcal{H}\cong\CC^d$ be a $d$-dimensional Hilbert space (in particular, $d=q^n$ for a system of $n$ $q$-dimensional qudits), and consider $k$ copies $\mathcal{H}^{\otimes k}$. Let $\mathcal{G}\subseteq\cU(d)$ be a compact subgroup of the unitary group, continuous or finite, equipped with its unique left- and right-invariant Haar probability measure $\mu_H$, which reduces to the uniform sum $|\mathcal{G}|^{-1}\sum_{U\in\mathcal{G}}$ when $\mathcal{G}$ is finite. 
Recall the $k$-fold twirling operator $\Phi^{(k)}_{\mathcal{G}}(\bullet)=\EE_{U\in\mathcal{G}}\left[U^{\otimes k}\,\bullet\,U^{\dagger\otimes k}\right]$ of \cref{eq:intro-twirl}, and the $k$-th order commutant
\be
\com_k(\mathcal{G})\coloneqq\left\{W:\left[W,U^{\otimes k}\right]=0\ \ \text{for all }U\in\mathcal{G}\right\}.
\ee
Haar invariance implies that $\Phi^{(k)}_{\mathcal{G}}$ is an orthogonal projector onto $\com_k(\mathcal{G})$. In particular, $\Phi^{(k)}_{\mathcal{G}}$ is self-adjoint and acts as the identity on $\com_k(\mathcal{G})$.

To write this projector explicitly~\cite{Collins2003,CollinsSniady2006,RobertsYoshida2017,Mele2024}, let $X$ be a finite set of labels indexing a family of operators $\{R(x)\}_{x\in X}$ that spans $\com_k(\mathcal{G})$, with Gram matrix $G_{x,y}\coloneqq\tr\left[R(x)^\dagger R(y)\right]$. 
Expanding $\Phi^{(k)}_{\mathcal{G}}(O)=\sum_{x\in X}c_x R(x)$ and taking the trace with $R(y)$ gives the linear system
\be
\sum_{x\in X}G_{y,x}\,c_x=\tr\left[R(y)^\dagger \Phi^{(k)}_{\mathcal{G}}(O)\right]=\tr\left[R(y)^\dagger O\right],
\ee
where the second equality uses self-adjointness and $\Phi^{(k)}_{\mathcal{G}}(R(y))=R(y)$. Because $\Phi^{(k)}_{\mathcal{G}}(O)$ lies in the span of $\{R(x)\}$, this system is consistent and all its solutions yield the same operator; choosing $c=\Wg\,b$, where $b_y=\tr\left[R(y)^\dagger O\right]$ and $\Wg\coloneqq G^{+}$ is the Moore-Penrose pseudoinverse (which equals $G^{-1}$ if and only if the $R(x)$ are linearly independent), yields the Weingarten formula of \cref{eq:intro-wg},
\be\label{eq:spanning}
\Phi^{(k)}_{\mathcal{G}}(\bullet)=\sum_{x,y\in X}\Wg_{x,y}\,\tr\left[R(y)^\dagger \bullet\right]\,R(x),\qquad\Wg\coloneqq G^{+}.
\ee

In principle, evaluating \cref{eq:spanning} only requires computing the Weingarten matrix. In practice, however, direct inversion quickly becomes intractable because the number of labels, $|X|$, grows rapidly with $k$ and $G$ becomes singular whenever the operators $R(x)$ are linearly dependent. 
Furthermore, by duality, a subgroup of $\mathcal{G}$ has a larger commutant: $\mathcal{G}'\subseteq\mathcal{G}$ implies $\com_k(\mathcal{G})\subseteq\com_k(\mathcal{G}')$. In other words, the more structured the group, the larger its commutant, making direct inversion even harder when moving from $\cU(d)$ to the Clifford groups. What makes the problem tractable is then the high symmetry of $X$: for all groups treated in this work, $G$ admits a spectral decomposition $G=\sum_\lambda g_\lambda E_\lambda$ with far fewer distinct eigenvalues than labels (one per integer partition of $k$ for the classical compact groups, and only $k$ for the Clifford groups) and $d$-independent projectors $E_\lambda$. This decomposition immediately gives $\Wg=\sum_{\lambda:\,g_\lambda\neq0}E_\lambda/g_\lambda$, automatically isolating the kernel $g_\lambda=0$. Equally important, in many-body applications such as random tensor networks and monitored circuits (\cref{sec:applications}), observables are built from products and traces of $G$ and $\Wg$: these often depend directly on the eigenvalues $g_\lambda$ and multiplicities $m_\lambda=\tr E_\lambda$, without even needing the explicit entries of the Weingarten matrix.

\subsection{Spectral decomposition of compact groups}\label{sec:compact_groups}
\subsubsection{The unitary group}
Let us review the spectral decomposition of the unitary group $\mathcal{G}=\cU(d)$, cf. Refs.~\cite{GoodmanWallach2009,CollinsMatsumotoNovak2022,Mele2024} for detailed treatments. 
By Schur-Weyl duality, $\com_k(\cU(d))$ is spanned by the permutation operators $R(\sigma)$ acting on $\mathcal{H}^{\otimes k}$ as $R(\sigma)\ket{i_1,\dots,i_k}=\ket{i_{\sigma^{-1}(1)},\dots,i_{\sigma^{-1}(k)}}$, so the label set is the symmetric group $X=\cS_k$. Using $R(\sigma)R(\tau)=R(\sigma\tau)$, $R(\sigma)^\dagger=R(\sigma^{-1})$, and $\tr R(\pi)=d^{\cyc{\pi}}$, with $\cyc{\pi}$ the number of cycles of $\pi$, the Gram matrix reads
\be\label{eq:unitary-gram}
G_{\sigma,\tau}=\tr\left[R(\sigma)^\dagger R(\tau)\right]=d^{\cyc{\sigma^{-1}\tau}}=d^{\,k-\dist(\sigma,\tau)},\qquad\dist(\sigma,\tau)\coloneqq k-\cyc{\sigma^{-1}\tau}.
\ee
The $k!$ permutations of $\cS_k$ form the vertices of a Cayley graph, with $\sigma$ and $\tau$ adjacent whenever $\sigma^{-1}\tau$ is a transposition, a swap of two elements, and $\dist(\sigma,\tau)$ is their graph distance.

While for $k\le3$ the relative position coincides with the graph distance $\dist(\sigma,\tau)$ as in \cref{sec:ring}, the unitary group example is instructive because for $k\ge4$ the orbits have a finer structure, which is why we kept the general notation $s(x,y)$ in \cref{sec:overview}. 
Indeed, the symmetry group acting on $X=\cS_k$ is $\mathfrak{G}=\cS_k\times \cS_k$, which acts by independently permuting the ket and bra copies, $R(\sigma)\mapsto R(\alpha)R(\sigma)R(\beta)^\dagger=R(\alpha\sigma\beta^{-1})$. Under this transformation, $\sigma^{-1}\tau$ is mapped to $\beta(\sigma^{-1}\tau)\beta^{-1}$, preserving the number of cycles and hence $G_{\sigma,\tau}$. More precisely, conjugation preserves each individual cycle length rather than only the total number of cycles, so $\mathfrak{G}$ does not mix permutations with different cycle lengths even when they sit at the same Cayley distance $\dist$.
Let us clarify this point with an example. Consider at $k=4$ the permutations $\pi = (12)(34)$ and $\sigma = (123)$: they sit at the same distance from the identity $\dist(e,\pi) = \dist(e,\sigma) = 2$ and the Gram matrix cannot distinguish them. However, another invariant quantity can: $\tr\left[R(\pi)^2\right] = \tr\left[R(e)\right] = d^4$ whereas $\tr\left[R(\sigma)^2\right]=\tr\left[R\left((132)\right)\right]=d^2$. Thus, the two permutations belong to different orbits.

Consequently, for $k\ge4$, the orbits of $\mathfrak{G}$ on pairs $(\sigma,\tau)$ are fixed not by $\dist(\sigma,\tau)$ alone, but by the \emph{cycle type}, the list of lengths of every single cycle of $\sigma^{-1}\tau$. It corresponds to the integer partitions $\mu\vdash k$, with $\mu = (\mu_1, {\dots}, \mu_{\ell(\mu)})$, where $\ell(\mu)=\cyc{\sigma^{-1}\tau}$ counts the number of parts.\footnote{In mathematical terminology, functions depending only on the cycle type are called \emph{class functions} (in particular, $G_{\sigma,\tau}$ is a class function of $\sigma^{-1}\tau$), and the resulting set of relations indexed by $\mu\vdash k$ is the \emph{conjugacy-class association scheme} of $\cS_k$~\cite{BannaiIto1984}.} Moreover, $\sigma$ and $\tau$ can always be exchanged by $\mathfrak{G}$, since $\sigma^{-1}\tau$ and $\tau^{-1}\sigma=(\sigma^{-1}\tau)^{-1}$ share the same cycle type. The commuting basis of \cref{sec:overview} therefore consists of the cycle-type matrices $A_\mu$, with $(A_\mu)_{\sigma,\tau}=1$ if $\sigma^{-1}\tau$ has cycle type $\mu$ and $0$ otherwise, in which $G=\sum_{\mu\vdash k}d^{\ell(\mu)}A_\mu$. Accordingly, there are as many sectors as partitions $\lambda\vdash k$, which label the irreducible representations $\rho_\lambda$ of $\cS_k$~\cite{Sagan2001}.

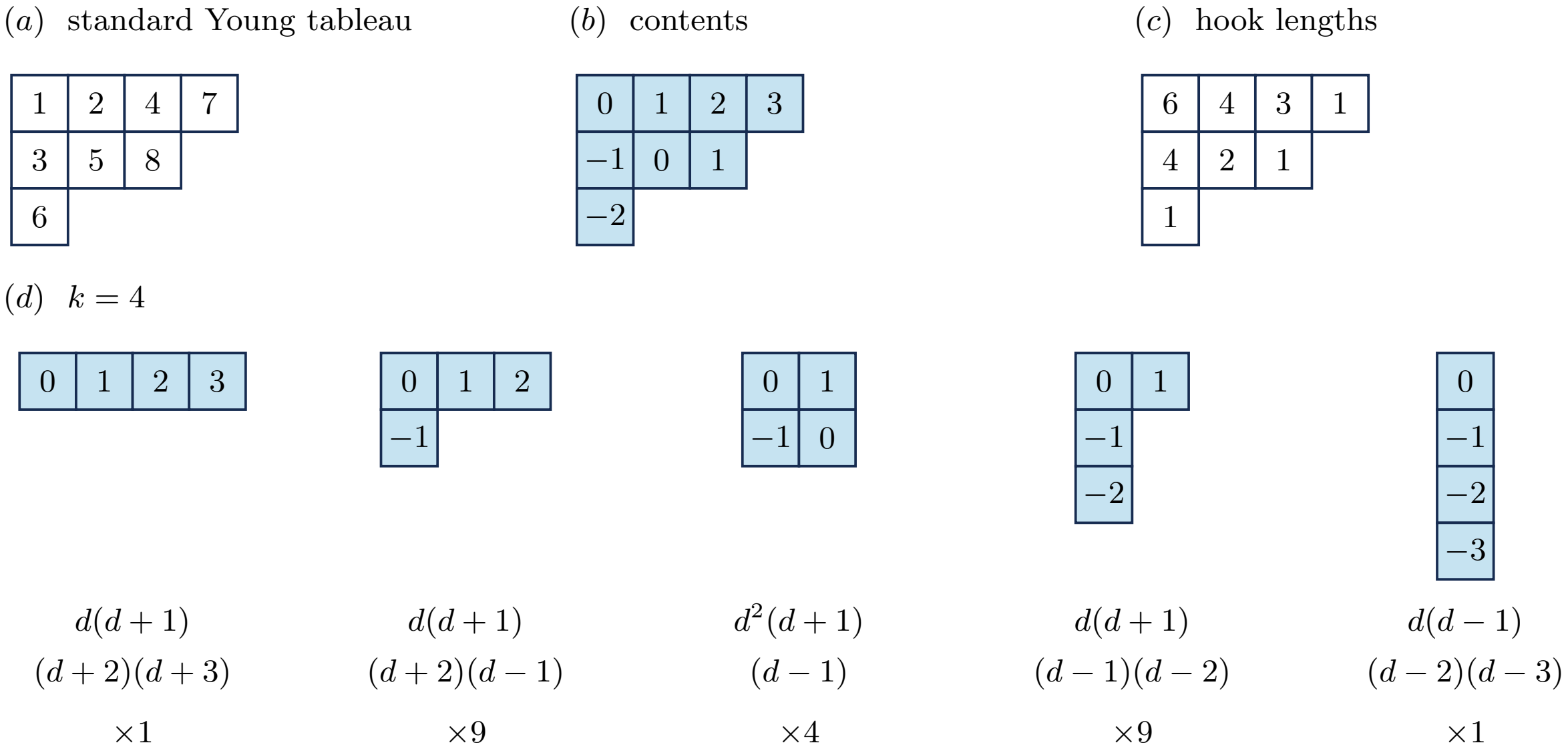
\begin{figure}[t]
\centering
\begin{tikzpicture}[font=\small]
% ---------------- (a) a standard Young tableau, (b) contents, (c) hook lengths of (4,3,1)
\node[anchor=base west] at (-0.2,5.05) {$(a)$\ \ standard Young tableau};
\ydiag{yplain}{0}{4.6}{1/1/1,1/2/2,1/3/4,1/4/7,2/1/3,2/2/5,2/3/8,3/1/6}
\node[anchor=base west] at (5.4,5.05) {$(b)$\ \ contents};
\ydiag{yin}{5.6}{4.6}{1/1/0,1/2/1,1/3/2,1/4/3,2/1/-1,2/2/0,2/3/1,3/1/-2}
\node[anchor=base west] at (11.0,5.05) {$(c)$\ \ hook lengths};
\ydiag{yplain}{11.2}{4.6}{1/1/6,1/2/4,1/3/3,1/4/1,2/1/4,2/2/2,2/3/1,3/1/1}
% ---------------- (d) all the Young diagrams with k=4 boxes, filled with the contents
\node[anchor=base west] at (-0.2,2.3) {$(d)$\ \ $k=4$};
\ydiag{yin}{0.08}{1.85}{1/1/0,1/2/1,1/3/2,1/4/3}
\ydiag{yin}{3.66}{1.85}{1/1/0,1/2/1,1/3/2,2/1/-1}
\ydiag{yin}{7.24}{1.85}{1/1/0,1/2/1,2/1/-1,2/2/0}
\ydiag{yin}{10.54}{1.85}{1/1/0,1/2/1,2/1/-1,3/1/-2}
\ydiag{yin}{14.12}{1.85}{1/1/0,2/1/-1,3/1/-2,4/1/-3}
\foreach \x/\gA/\gB/\m in {1.2/{d(d+1)}/{(d+2)(d+3)}/1,4.5/{d(d+1)}/{(d+2)(d-1)}/9,7.8/{d^2(d+1)}/{(d-1)}/4,11.1/{d(d+1)}/{(d-1)(d-2)}/9,14.4/{d(d-1)}/{(d-2)(d-3)}/1}{
  \node[anchor=base] at (\x,-0.9) {$\gA$};
  \node[anchor=base] at (\x,-1.4) {$\gB$};
  \node[anchor=base] at (\x,-2.0) {$\times\m$};
}
\end{tikzpicture}
\caption{\emph{Young diagrams and the unitary Gram spectrum.} (a) A standard Young tableau of shape $\lambda=(4,3,1)$. (b) Contents $c(\square)=b-a$, giving the Gram eigenvalue $\prod_{\square\in\lambda}\left(d+c(\square)\right)=d^2(d+1)^2(d+2)(d+3)(d-1)(d-2)$ (\cref{eq:glambda}). (c) Hook lengths $h(\square)$, from which the hook length formula gives the number $f^\lambda$ of standard Young tableaux. (d) All five diagrams for $k=4$, filled with their contents, together with their Gram eigenvalues and multiplicities $(f^\lambda)^2$ ({$f^\lambda=1,3,2,3,1$}), summing to $4!=24$.}
\label{fig:young}
\end{figure}

Graphically, each partition $\lambda=(\lambda_1,\dots,\lambda_\ell)\vdash k$ corresponds to a \emph{Young diagram} (or tableau) with $\lambda_a$ left-aligned boxes in row $a$, where a box in row $a$ and column $b$ is denoted by $\square=(a,b)$ [\cref{fig:young}]. A \emph{standard Young tableau} of shape $\lambda$ is a filling of these boxes with $1,\dots,k$ increasing along every row and down every column [\cref{fig:young}(a)]. To each box $\square=(a,b)$ we assign two numbers: its \emph{content} $c(\square)=b-a$, which vanishes on the main diagonal [\cref{fig:young}(b)], and its \emph{hook length} $h(\square)$, equal to one plus the number of boxes to its right and below it [\cref{fig:young}(c)]. The total number $f^\lambda$ of standard Young tableaux of shape $\lambda$ (which equals $\dim\rho_\lambda$) is then given by the hook length formula, $f^\lambda=k!/\prod_{\square\in\lambda} h(\square)$~\cite{Macdonald1995,Sagan2001}.

For the unitary group, the common eigenspaces $V_\lambda$ of the cycle-type matrices $A_\mu$ (labelled by $\lambda\vdash k$) have multiplicity $m_\lambda=(f^\lambda)^2$ and $d$-independent orthogonal projectors~\cite{Sagan2001}
\be\label{eq:unitary-E}
(E_\lambda)_{\sigma,\tau}=\frac{(f^\lambda)^2}{k!}\,\frac{\chi^\lambda(\sigma^{-1}\tau)}{f^\lambda},\qquad\rank E_\lambda=(f^\lambda)^2,
\ee
where $\chi^\lambda(\sigma)=\tr\rho_\lambda(\sigma)$ is the character of the irreducible representation $\rho_\lambda$ and $\omega_\lambda(\sigma^{-1}\tau)=\chi^\lambda(\sigma^{-1}\tau)/f^\lambda$ is the spherical function of \cref{eq:general-spec}. As shown in Refs.~\cite{Collins2003,CollinsSniady2006,Novak2010,MatsumotoNovak2013}, the Gram matrix is diagonal in these sectors for all $k\ge1$ and $d\ge1$, $G=\sum_{\lambda\vdash k}g_\lambda(d)\,E_\lambda$, with eigenvalues
\be\label{eq:glambda}
g_\lambda(d)=\prod_{\square\in\lambda}\left(d+c(\square)\right)
\ee
of multiplicity $(f^\lambda)^2$ [\cref{fig:young}(d)]. We note that, since the first column has contents $0,-1,\dots,-(\ell(\lambda)-1)$, $g_\lambda(d)$ is positive for $\ell(\lambda)\le d$ and vanishes for $\ell(\lambda)>d$. 

Inverting $G$ sector by sector via \cref{eq:spanning,eq:glambda} gives the unitary Weingarten matrix~\cite{Collins2003,CollinsSniady2006},
\be\label{eq:unitary-wg}
\Wg=G^{+}=\sum_{\lambda\vdash k,\ \ell(\lambda)\le d}\frac{E_\lambda}{g_\lambda(d)},\qquad
\Wg_{\sigma,\tau}=\frac{1}{k!}\sum_{\lambda\vdash k,\ \ell(\lambda)\le d}(f^\lambda)^2\,\frac{\chi^\lambda(\sigma^{-1}\tau)/f^\lambda}{\prod_{(a,b)\in\lambda}(d+b-a)}.
\ee
We anticipate that the same spectral structure of \cref{eq:unitary-wg} will reappear for the Clifford group in \cref{sec:Cliff_dec}. Yet, the additional elements of the Clifford commutant bring more symmetries, enlarging $\mathfrak{G}$ enough to make the relative position governed solely by the graph distance $\dist$: rather than growing as the number of integer partitions of $k$, which scales as $p(k)\sim\frac{1}{4k\sqrt{3}}\exp\!\left(\pi\sqrt{\frac{2k}{3}}\right)$ at large $k$, the number of sectors is simply $k$ (albeit with much larger multiplicities).

\subsubsection{Orthogonal and symplectic groups}\label{sec:OSp}
Consider now $d$ an even number. Then, the orthogonal group $\cO(d)$ and the compact symplectic group $\USp(d)$ follow the same steps. Below we recall the main results from Refs.~\cite{CollinsSniady2006,CollinsMatsumoto2009,ZinnJustin2010,Matsumoto2013,CollinsMatsumoto2017}.

The orthogonal group consists of the real unitaries. Besides permutations, its commutant contains operators that pair two copies on the same side, such as $\sum_{i,j}\ket{i,i}\!\bra{j,j}$ for $k=2$. In general, $\com_k(\cO(d))$ is spanned by the Brauer operators $R(p)$~\cite{Brauer1937}, labelled by the $(2k-1)!!$ pairings $p$ of $2k$ points ($k$ ket indices and $k$ bra indices). 
Concretely, the matrix element $\bra{i_1,\dots,i_k}R(p)\ket{i_{k+1},\dots,i_{2k}}$ equals $1$ whenever the two indices in each pair of $p$ coincide, and $0$ otherwise. 
In this notation, permutations are simply the pairings in which every pair connects a ket index to a bra index. 

Contracting the indices in $\tr\left[R(p)^\dagger R(p')\right]$ merges the pairs of $p$ and $p'$ into closed loops, each contributing a free index sum of factor $d$, so that
\be\label{eq:gram-O}
G^{\cO}_{p,p'}=d^{\,\mathrm{loops}(p,p')}=d^{\,k-\dist(p,p')},\qquad\dist(p,p')\coloneqq k-\mathrm{loops}(p,p'),
\ee
where $\dist$ is the graph distance when two pairings are adjacent if they differ on two pairs (reducing to the Cayley distance on permutations). For the compact symplectic group $\USp(d)$, consisting of the unitaries commuting with an antiunitary operator $\Theta=J\mathsf{K}$ ($\Theta^2=-1$, where $\mathsf{K}$ is complex conjugation and $J^\top=-J$, $J^2=-\id$), the spanning operators are labelled by the same pairings with $J$ inserted on pairs joining two indices on the same side. Because $J$ is antisymmetric, contracting the loops introduces signs $s_p=\pm1$ and replaces $d$ by $-d$ up to an overall factor $(-1)^k$:
\be\label{eq:gram-Sp}
G^{\USp}_{p,p'}=s_ps_{p'}\,(-1)^{\dist(p,p')}\,d^{\,k-\dist(p,p')}.
\ee

Here the symmetry group acting on the pairings is $\mathfrak{G}=\cS_{2k}$ (permuting the $2k$ points), whose orbits on pairs $(p,p')$ are fixed by the lengths of the closed loops they form. Since each loop alternates between $p$ and $p'$ and thus has even length $2\mu_a$, the relative position is again an integer partition $\mu\vdash k$ (finer than $\dist(p,p')$ for $k\ge4$). By the same Gelfand-pair mechanism as in \cref{sec:overview}, the sectors are therefore still labelled by partitions $\lambda\vdash k$, with $d$-independent projectors~\cite{Macdonald1995}. As shown in Refs.~\cite{CollinsSniady2006,CollinsMatsumoto2009,ZinnJustin2010,Matsumoto2013,CollinsMatsumoto2017}, the Gram matrices \cref{eq:gram-O,eq:gram-Sp} have eigenvalues
\be\label{eq:zonal}
g^{\cO}_\lambda(d)=\prod_{(a,b)\in\lambda}(d+2b-a-1),\qquad g^{\USp}_\lambda(d)=\prod_{(a,b)\in\lambda}(d-2a+b+1)=(-1)^k\,g^{\cO}_{\lambda'}(-d),
\ee
where $\lambda'$ is the transpose diagram of $\lambda$, with multiplicities $f^{2\lambda}$ and $f^{\lambda\cup\lambda}$, respectively, for $2\lambda=(2\lambda_1,2\lambda_2,\dots)$ and $\lambda\cup\lambda=(\lambda_1,\lambda_1,\lambda_2,\lambda_2,\dots)$.

Notice that \cref{eq:zonal} retains the graphical rule ``one factor $d+c$ per box'': $2b-a-1$ is the content of box $(a,2b-1)$ in $2\lambda$ (odd columns), and $b-2a+1$ is the content of box $(2a-1,b)$ in $\lambda\cup\lambda$ (odd rows). Moreover, $g^{\cO}_\lambda(d)$ vanishes if and only if $\ell(\lambda)>d$, whereas $g^{\USp}_\lambda(d)$ vanishes already for $\ell(\lambda)>d/2$, reflecting that the smallest non-trivial symplectic space has dimension two. Both the graphical rule and this shifted kernel will reappear for the real and quaternionic Clifford groups in \cref{sec:real_quater}.

\section{The spectral decomposition of the Gram matrix of Clifford groups}\label{sec:Cliff_dec}
We are now at the core of this work. In the next sections, we develop the spectral decomposition of the Gram matrix, first for the complex Clifford group and then for the real and quaternionic ones, which follow closely with minor modifications. The steps are the ones presented for the unitary group but the labels are no longer a group but a set of subspaces, the Cayley graph is replaced by a \emph{dual polar graph}, the cycle-type matrices $A_\mu$ by its distance-$\dist$ adjacency matrices, which span the associated \emph{Bose-Mesner algebra}, and the Young diagrams by $k$ sectors $j=0,\dots,k-1$. Along the way, we recall two results of the literature that we use: the operators that span the Clifford commutant, and the spectral theory of dual polar graphs.

Throughout these sections, we indicate by $\mathbb{F}_q$ the finite field of $q$ elements and we use various definitions of $q$-calculus, which we recall here.
We use the $q$-integers $\qi{a}=(q^a-1)/(q-1)$, the Gaussian binomial coefficients $\qbin{a}{b}=\prod_{i=1}^{b}(q^{a-b+i}-1)/(q^i-1)$, which count the $b$-dimensional subspaces of $\F_q^a$ and vanish for $b<0$ or $b>a$, and the $q$-Pochhammer symbol $\poch{z}{a}=\prod_{l=0}^{a-1}(1-q^lz)$. Finally, a tool that we use repeatedly is the $q$-binomial theorem~\cite{Stanley2012},
\be\label{eq:qbinomial}
\sum_{i=0}^{a}q^{\binom i2}\qbin{a}{i}\,z^i=\prod_{l=0}^{a-1}(1+q^lz)=\poch{-z}{a} .
\ee

\subsection{The complex Clifford group}\label{sec:complex_Clif}
We consider averages over $k$ replicas of $\mathcal{G} = \cC_n$, the complex Clifford group over $n$ qudits, with local Hilbert space dimension $q$ prime. 
Since $\cC_n\subset\cU(d)$, the commutant contains all the permutation operators, and it is in general strictly larger: the Clifford group is a unitary $2$-design, and a $3$-design for qubits, but not more~\cite{Zhu2017,Webb2016,KuengGross2015, ZhuKuengGrasslGross2016}.
Its commutant $\com_k(\cC_n)$ is no longer labelled by a group, but by the set $\Sig$ of \emph{stochastic Lagrangian subspaces} of $\F_q^{2k}$~\cite{GNW2021}.

To define $\Sig$, we write the elements of $\F_q^{2k}$ as $v=(x,y)$, with $x,y\in\F_q^k$ labelling the ket and bra sides of the $k$ copies, let $\one\equiv\one_{2k}\coloneqq(1,\dots,1)\in\F_q^{2k}$, and introduce the quadratic form $\qf:\F_q^{2k}\to\ZZ_D$ given by $\qf(v)=\sum_{i=1}^k(x_i^2-y_i^2)\in\ZZ_D$, where $D=q$ for odd $q$ and $D=4$ for qubits ($q=2$)---in which case $\qf(v)=|x|-|y|\bmod4$ with Hamming weight $|x|=\sum_{i=1}^k x_i \in \ZZ$. 

Concretely, a stochastic Lagrangian subspace $T\in\Sig$ is a subspace of $\F_q^{2k}$ satisfying: (i) $\dim T=k$, (ii) $\one\in T$, and (iii) $\qf(v)=0$ for all $v\in T$. 
Denoting the computational basis of $\mathcal{H}^{\otimes k}$ by $\ket{\bm{x}_1,\dots,\bm{x}_k}$, with $\bm{x}_a=(x_{a,1},\dots,x_{a,n})\in\F_q^n$ the basis string of the $a$-th copy, the operator associated to $T\in\Sig$ is
\be\label{eq:R-def}
R(T)\coloneqq\sum_{{\left\lbrace(x^{(\alpha)},y^{(\alpha)})\in T\right\rbrace_{1\le \alpha\le n}}}
\ket{\bm{x}_1,\dots,\bm{x}_k}\!\bra{\bm{y}_1,\dots,\bm{y}_k},
\ee
where $x^{(\alpha)}=(x_{1,\alpha},\dots,x_{k,\alpha})\in\F_q^k$ (and similarly $y^{(\alpha)}$) collects the values of the individual qudit $\alpha$ across the $k$ copies.\footnote{Equivalently, upon reordering the tensor factors between copies and qudits as $\mathcal{H}^{\otimes k}\cong\left((\CC^q)^{\otimes k}\right)^{\otimes n}$, $R(T)$ factorizes identically across the $n$ qudits as $r(T)^{\otimes n}$, where $r(T)\coloneqq\sum_{(x,y)\in T}\ket{x}\!\bra{y}$ acts on the $k$ copies of a single qudit.}

Note that permutations form a subset of $\Sig$: for every $\sigma\in\cS_k$, the graph of the permutation $T_\sigma=\{(\sigma x,x):x\in\F_q^k\}\in\Sig$ is a stochastic Lagrangian subspace, whose operator $R(T_\sigma)=R(\sigma)$ permutes the $k$ copies. Throughout, we denote the identity subspace by $\Delta\coloneqq T_e$. For qubits with $k\le3$, and for every prime $q$ with $k\le2$, $\Sig$ consists solely of permutations, recovering the design property. In general, there are $|\Sig|=\prod_{i=0}^{k-2}(q^i+1)$ stochastic Lagrangian subspaces, and the associated operators $R(T)$ span $\com_k(\cC_n)$ for every $n\ge0$~\cite{GNW2021,BannaiOuraZhao2021,NebeRainsSloane2006,NebeScheeren2024}.

From \cref{eq:R-def}, the Hilbert-Schmidt inner product of two spanning operators is governed by the dimension of their intersection, giving the Gram matrix
\be\label{eq:gram}
G_{T,T'}\coloneqq\tr\left[R(T)^\dagger R(T')\right]=d^{\dim(T\cap T')},\qquad T,T'\in\Sig ,
\ee
with $\tr R(T)=d^{\dim(T\cap\Delta)}$. Here $\dim(T\cap T')$ generalizes the cycle count of \cref{eq:unitary-gram}: for two permutations, $T_\sigma\cap T_\tau=\{(\sigma x,x):\tau^{-1}\sigma x=x\}$ consists of vectors constant on the cycles of $\tau^{-1}\sigma$, so $\dim(T_\sigma\cap T_\tau)=\cyc{\sigma^{-1}\tau}$. The key step towards diagonalizing $G$ is to recognize that the elements of $\Sig$ form the vertices of a highly regular graph, namely a dual polar graph.

\subsubsection{The dual polar graph}\label{sec:dual_polar}
Before returning to $\Sig$, we take a brief detour into finite geometry and algebraic graph theory to introduce dual polar graphs and set up the algebraic and spectral tools used below.

Let $W$ be a $2r$-dimensional vector space over $\F_q$ with a non-degenerate quadratic form $Q$, i.e., a function with $Q(av)=a^2Q(v)$ whose polar form $Q(v+w)-Q(v)-Q(w)$ is bilinear and non-degenerate. A subspace $L\subseteq W$ is called \emph{totally singular} if $Q(v)=0$ for all $v\in L$. Because $Q$ is non-degenerate on a $2r$-dimensional space, any totally singular subspace has dimension at most $r$. When this upper bound is attained, the space $(W,Q)$ is called \emph{hyperbolic} of rank $r$. In this case, the maximal totally singular subspaces, all of dimension $r$, are called \emph{generators}, and we denote their set by $\Gen(W)$.
\begin{definition}[Dual polar graph]\label{dfn:dual_polar}
The \emph{dual polar graph} of a hyperbolic space $(W,Q)$ of rank $r$ over $\F_q$, denoted by $D_r(q)$, has vertex set $\Gen(W)$, with two generators $L,L'\in\Gen(W)$ adjacent when they meet in a subspace of dimension $r-1$, i.e., when they share a hyperplane.
\end{definition}
We recall its structure from Refs.~\cite{Stanton1980,BCN1989}, where the proofs of the following statements can be found. 
For $(W,Q)$ hyperbolic of rank $r$ over $\F_q$, the graph distance of the dual polar graph is
\be\label{eq:dp-distance}
\dist(L,L')=r-\dim(L\cap L'),
\ee
and the orthogonal group $\cO(W,Q)$ of invertible linear maps preserving $Q$ plays the role of the symmetry group $\mathfrak{G}$ of \cref{sec:overview}, acting transitively on pairs of generators at each fixed distance. 
Consequently, $D_r(q)$ is \emph{distance-regular}: fixing any reference generator $L$, every vertex at distance $i$ from $L$ has $\intc_i=\qi i$ neighbours at distance $i-1$, none ($\inta_i=0$) at distance $i$, and $\intb_i=q^i\qi{r-i}$ at distance $i+1$. In total, there are $k_i=q^{\binom i2}\qbin ri$ generators at distance $i$ from $L$, summing to
\begin{equation}
    |\Gen(W)|=\prod_{i=0}^{r-1}(1+q^i)\;.
    \label{eq:gen-count}
\end{equation}
This counting of neighbours will reappear multiple times in the following.
Moreover, since no two vertices at the same distance from $L$ are adjacent, the graph is \textit{bipartite}, with two generators belonging to the same class if and only if their distance is even. 
The reader can already appreciate that the number of generators in {\cref{eq:gen-count}} matches $|\Sig|=\prod_{i=0}^{k-2}(q^i+1)$ for $r=k-1$. We now make this correspondence rigorous. 

Equip $\F_q^{2k}$ with the bilinear form $\beta(v,v')=x\cdot x'-y\cdot y'$, and denote orthogonality with respect to $\beta$ by $\perp$. First, since $\beta(\one,\one)=0$, the vector $\one$ lies in its orthogonal complement $\one^\perp=\{v\in\F_q^{2k}:\beta(v,\one)=0\}$, which has dimension $2k-1$. Every subspace $T\in\Sig$ contains the one-dimensional subspace $\langle\one\rangle\coloneqq\Span\{\one\}$ and lies inside $\one^\perp$. Factoring out this common direction yields the quotient space $W_k\coloneqq\one^\perp/\langle\one\rangle$, which has dimension $2k-2=2r$ (with $r=k-1$). Let $\pi:\one^\perp\to W_k$ denote the quotient map. On $W_k$, we define the quadratic form $Q(\pi v)\coloneqq\beta(v,v)$ for odd $q$, and $Q(\pi(x,y))\coloneqq\frac{1}{2}(|x|-|y|)\bmod2$ for $q=2$. Finally, we define the distance between subspaces as
\be\label{eq:kink}
\dist(T,T')\coloneqq k-\dim(T\cap T'),\qquad T,T'\in\Sig .
\ee
We can now state the correspondence between $\Sig$ and the dual polar graph.
\begin{proposition}[Dual polar structure]\label{prp:bijection}
The following facts hold.
\begin{enumerate}[label=(\roman*)]
\item $Q$ is a well-defined non-degenerate quadratic form on $W_k$, and $(W_k,Q)$ is hyperbolic of rank $r=k-1$.
\item The map $T\mapsto\pi(T)$ is a bijection from $\Sig$ onto $\Gen(W_k)$, and $\dim(T\cap T')=1+\dim(\pi T\cap\pi T')$. Hence the distance $\dist(T,T')$ is the distance of the dual polar graph of $W_k$.

\end{enumerate}
\end{proposition}
\begin{proof}
(i) The vectors in $\one^\perp$ that are orthogonal to all of $\one^\perp$ with respect to $\beta$ are precisely $\one^\perp\cap\langle\one\rangle=\langle\one\rangle$. Factoring out $\langle\one\rangle$ therefore yields a non-degenerate bilinear form $\bar\beta(\pi v,\pi v')=\beta(v,v')$ on $W_k=\one^\perp/\langle\one\rangle$.

We now check that $Q$ is well defined on $W_k$, i.e., independent of shifting $v\in\one^\perp$ by $a\one$, and that its polar form is non-degenerate. For odd $q$, we have $\beta(v+a\one,v+a\one)=\beta(v,v)+2a\beta(v,\one)+a^2\beta(\one,\one)=\beta(v,v)$ because $v,\one\in\one^\perp$. Hence $Q$ is well defined. Its polar form is $Q(\pi(v+v'))-Q(\pi v)-Q(\pi v')=2\bar\beta(\pi v,\pi v')$, which is non-degenerate since $2\neq0$ in $\F_q$.

For $q=2$, recall that $|x|=\sum_{i=1}^k x_i$ is the Hamming weight, computed as an integer. For $v=(x,y)\in\one^\perp$, the condition $\beta(v,\one)=0$ means that $|x|-|y|$ is even. Shifting $v\mapsto v+\one$ flips every bit, replacing $|x|$ by $k-|x|$ and $|y|$ by $k-|y|$. This only changes the sign of $|x|-|y|$, leaving $\frac{1}{2}(|x|-|y|)\bmod2$ unchanged, so $Q$ is well defined. Moreover, adding bits modulo $2$ satisfies $|x+x'|=|x|+|x'|-2\sum_{i=1}^k x_i x'_i$ as integers, and similarly for $y,y'$. Subtracting the two identities gives $Q(\pi(v+v'))-Q(\pi v)-Q(\pi v')=\beta(v,v')\bmod2=\bar\beta(\pi v,\pi v')$. Hence $Q$ is non-degenerate in both cases. Finally, the diagonal subspace $\Delta=\{(x,x):x\in\F_q^k\}$ lies in $\one^\perp$ and trivially satisfies $Q(\pi(x,x))=0$. Its image $\pi(\Delta)$ is therefore totally singular of dimension $k-1=r$, showing that $(W_k,Q)$ is hyperbolic of rank $r$.

(ii) We first verify that for any subspace $T\subseteq\F_q^{2k}$ containing $\one$, the condition $\qf(v)=0$ for all $v\in T$ is equivalent to requiring $T\subseteq\one^\perp$ and $\pi(T)$ to be totally singular. For odd $q$, we have $\qf(v)=\beta(v,v)$. If $\qf$ vanishes on $T$, then for any $v\in T$ we also have $v+\one\in T$, so $0=\qf(v+\one)-\qf(v)=2\beta(v,\one)$. This forces $T\subseteq\one^\perp$, on which $\qf(v)=Q(\pi v)$. For $q=2$, $\qf(v)=|x|-|y|\bmod4$ vanishes if and only if $|x|-|y|$ is divisible by $4$. Equivalently, $|x|-|y|$ must be even (meaning $v\in\one^\perp$) and $\frac{1}{2}(|x|-|y|)$ must be even (meaning $Q(\pi v)=0$).

Since $\ker\pi=\langle\one\rangle\subseteq T$, it follows that $T\in\Sig$ if and only if $\pi(T)$ is totally singular of dimension $k-1=r$. The maps $T\mapsto\pi(T)$ and $L\mapsto\pi^{-1}(L)$ are therefore mutually inverse bijections between $\Sig$ and $\Gen(W_k)$. For any $T,T'\in\Sig$, the identity $\pi(T\cap T')=\pi(T)\cap\pi(T')$ implies $\dim(T\cap T')=1+\dim(\pi T\cap\pi T')$. The last statement then follows directly from \cref{eq:dp-distance}.

\end{proof}

To give proper credit, the quotient $\one^\perp/\langle\one\rangle$ and the transitive action of its orthogonal group on the self-dual codes $T$ were noted in Ref.~\cite{NebeScheeren2024}, and the distance between subspaces is the metric of the statistical-mechanics model of Clifford circuits of Ref.~\cite{LiVasseurFisherLudwig2024}. \Cref{prp:bijection} puts the two together: the replica labels of the Clifford group are the vertices of the dual polar graph $D_{k-1}(q)$, and $\dist(T,T')$ is its graph distance [\cref{fig:overview}(a)]. The Cayley graph of \cref{sec:compact_groups} is the subgraph formed by the permutations, with $\dist(T_\sigma,T_\tau)$ reducing to the Cayley distance on it. From now on we identify $\Sig$ with $\Gen(W_k)$, and we use the facts recalled above with $r=k-1$. With $A_i$ the distance-$i$ adjacency matrix of the graph, $(A_i)_{T,T'}=1$ if $\dist(T,T')=i$ and $0$ otherwise, \cref{eq:gram} reads
\be\label{eq:gram-kernel}
G_{T,T'}=d^{\,k-\dist(T,T')},\qquad G=\sum_{i=0}^{r}d^{\,k-i}A_i ,
\ee
as anticipated in~\cref{sec:overview}. We conclude this subsection noting that the graph is bipartite; thus, we denote by $\varepsilon(T)\coloneqq(-1)^{\dist(T,\Delta)}$ the sign of the class of $T$. This function will play a role in the symmetries of the hook diagrams.

\paragraph{Examples.} It is instructive to look at the first non-trivial example, $k =4$ for qubits ($q=2$), cf.~\cref{fig:overview}(a). 
Together with the $24$ vertices of the permutations, we have the six subspaces obtained by permuting the copies of~\cite{GNW2021}
\be\label{eq:T4}
T_4\coloneqq\{(x,y)\in\F_2^8:\ |x|\ \text{even},\ y=x\ \text{or}\ y=x+\one_4\}.
\ee
The associated operator has a simple representation in terms of Pauli strings $\mathbb{P}_n$~\cite{BittelEtAl2025}
\be
R(T_4)=\frac{1}{d}\sum_{P\in\mathbb{P}_n}P^{\otimes4}.
\ee
The other operators that are not permutations are $R(T_4)R(\sigma)$, with $\sigma=(12)$, $(13)$, $(14)$, $(123)$, and $(132)$~\cite{BittelEtAl2025}.
In the graph, $T_4$ is a neighbour of the identity: $T_4\cap\Delta=\{(x,x):|x|\ \text{even}\}$ has dimension three, so that $\dist(T_4,\Delta)=1$ and $\tr R(T_4)=d^3$. From the identity, the other $5$ operators are at distances $2$, if $\sigma$ is a transposition, and $3$ for the other cases [\cref{fig:overview}(a)]. The identity has $\intb_0=7$ neighbours, the six transpositions and $T_4$, growing up to $14$ and then to $8$ elements at distances $2$ and $3$, respectively. In general, a label has $\intb_0=\qi{k-1}$ neighbours.

\subsubsection{The Bose-Mesner algebra}\label{sec:bose-mesner}

Having defined the association between $\Sig$ and the dual polar graph, we now introduce its associated algebra, known as the Bose-Mesner algebra~\cite{BoseMesner1959,BannaiIto1984,BCN1989}. This construction will allow us to define the sectors in which we diagonalize the Gram matrix.

By \cref{prp:bijection}, $\Sig$ is the vertex set of $D_{k-1}(q)$, with distance matrices $A_0,\dots,A_{k-1}$ defined above. More explicitly, the entry $(A_iA_j)_{TT'}$ counts the $T''\in\Sig$ with $\dist(T,T'')=i$ and $\dist(T'',T')=j$. By distance-regularity, this number depends only on $l=\dist(T,T')$, so that
\be\label{eq:scheme}
A_iA_j=\sum_{l=0}^{k-1}p_{ij}^l\,A_l ,
\ee
i.e., the distance relations form a symmetric association scheme.
More explicitly, counting the neighbours gives
$AA_i=\intb_{i-1}A_{i-1}+{\intc_{i+1}}A_{i+1}$. We note that in this relation there is no $A_i$ term, since the graph
is bipartite; thus, $A_i$ is a polynomial of degree $i$ in $A = A_1$.

The \emph{Bose-Mesner algebra} is 
\be
\BM=\Span\{A_0,\dots,A_{k-1}\}=\CC[A],
\ee
it has dimension $k$ and, by \cref{eq:scheme}, it is closed under the matrix product, and under the entrywise product, since $A_i\circ A_j=\delta_{ij}A_i$. It is commutative and consists of symmetric matrices. Hence, it has a second basis of mutually orthogonal projectors $E_0,\dots,E_{k-1}$, with $\sum_jE_j=\id$. The change of basis $A_i=\sum_jP_i(j)\,E_j$ defines the eigenvalues $P_i(j)$ of the scheme, and every matrix $M=\sum_if(i)A_i$ of the algebra, such as the Gram matrix, is then diagonal, $M=\sum_j\left(\sum_if(i)P_i(j)\right)E_j$. We call the common eigenspaces $V_j=E_j\CC^{\Sig}$ the \emph{sectors}. In the next section, we will see how $V_j$ fixes the multiplicity, the eigenvalue and the spherical function.

\subsubsection{Spectral decomposition of the Gram matrix}\label{sec:gram}
We are now in the position to diagonalize the Gram matrix.
We first recall the spectral decomposition of the dual polar graph from Ref.~\cite{Stanton1980}, see also Ref.~\cite{BCN1989} for complete proofs. For $(W,Q)$ hyperbolic of rank $r$ over $\F_q$, the distance matrices satisfy $A_iE_j=P_i(j)E_j$, with the generating function
\be\label{eq:Phi}
\mathcal{K}_j(z) \coloneqq \sum_{i=0}^rP_i(j)\,z^i = \poch{-z}{r-j}\,\poch{z}{j}=\prod_{l=0}^{r-j-1}(1+q^lz)\prod_{l=0}^{j-1}(1-q^lz).
\ee
In particular, the adjacency matrix $A_1$ has the eigenvalues $\theta_j=\qi{r-j}-\qi j$, $j=0,\dots,r$. The sectors $V_j$ have dimensions
\be
\label{eq:mult}
m_j=\rank E_j=\frac{q^j+q^{r-j}}{1+q^r}\qqbin rj=q^j\qqbin{r-1}{j}+q^{r-j}\qqbin{r-1}{j-1},
\ee
where the last expression holds for $r\ge1$, and the projectors have the entries
\be\label{eq:Ej}
(E_j)_{L,L'}=\frac{m_j}{|\Gen(W)|}\,\omega_j\left(\dist(L,L')\right),
\ee
where the \emph{spherical functions} $\omega_j(i)=P_i(j)/k_i$ are dual $q$-Krawtchouk polynomials\footnote{For the mathematically interested reader, the general expression for the dual $q$-Krawtchouk polynomials is $\omega_j(i)={}_3\phi_2\left(\begin{smallmatrix}q^{-i},\, q^{-j},\, -q^{j-r}\\ q^{-r},\, 0\end{smallmatrix};\,q,\,q\right)$, where ${}_3\phi_2\left(\begin{smallmatrix}a_1,a_2,a_3\\ b_1,b_2\end{smallmatrix};q,z\right)=\sum_{s\ge0}\frac{\poch{a_1}{s}\poch{a_2}{s}\poch{a_3}{s}}{\poch{b_1}{s}\poch{b_2}{s}\poch{q}{s}}\,z^s$ is the basic hypergeometric series, which in our case terminates at $s=\min(i,j)$.}, whose explicit expression is
\be\label{eq:omega}
\omega_j(i)={\sum_{s=0}^{\min(i,j)}\frac{(q^{-i};q)_s\,(q^{-j};q)_s\,(-q^{j-r};q)_s}{(q^{-r};q)_s\,(q;q)_s}\,q^s} .
\ee
The product form \cref{eq:Phi} is the generating function of the dual $q$-Krawtchouk polynomials~\cite{KoekoekSwarttouw1998,KoekoekLeskySwarttouw2010}, and is the eigenvalue on $V_j$ of the matrix
$\left(z^{\dist(L,L')}\right)_{L,L'}=\sum_iz^iA_i$ on distance-regular graphs with classical parameters obtained in Ref.~\cite{KoohestaniObataTanaka2021}.
In the extreme sectors, $V_0$ is spanned by the all-ones vector, on which every $A_i$ acts as its row sum $k_i$: thus $P_i(0)=k_i$, and \cref{eq:Phi} gives back the $q$-binomial theorem~\cref{eq:qbinomial}. Similarly, $V_r$ is spanned by the bipartite sign vector $\varepsilon$, with $P_i(r)=(-1)^i k_i$. It follows that $\omega_0(i)=1$, $\omega_r(i)=(-1)^i$, and $m_0=m_r=1$.

We can now state the main result of this work.
\begin{theorem}[Spectral decomposition of the Gram matrix]\label{thm:gram}
Let $q$ be prime, $k\ge1$, $n\ge0$, and set $d=q^n$ and $r=k-1$. The Gram
matrix is diagonal in the sectors of the dual polar graph on $\Sig$,
\be\label{eq:gj}
G=\sum_{j=0}^{r}g_j(d)\,E_j,\qquad
g_j(d)=d\prod_{l=0}^{r-j-1}(d+q^l)\prod_{l=0}^{j-1}(d-q^l),
\ee
where the projectors $E_j$, with entries
$(E_j)_{T,T'}=\frac{m_j}{|\Sig|}\,\omega_j\left(\dist(T,T')\right)$ and ranks
$m_j$ given by \cref{eq:mult,eq:omega}, do not depend on $n$. The eigenvalues
satisfy $g_0(d)>g_1(d)>\dots>g_{\min(n,r)}(d)>0$ and $g_j(d)=0$ for $j>n$, so
that $\rank G=\sum_{j\le\min(n,r)}m_j$ and
$\det G=\prod_{j=0}^rg_j(d)^{m_j}$. Consequently, the map
$v\mapsto\sum_Tv_TR(T)$ from $\CC^{\Sig}$ onto the commutant has kernel
$\bigoplus_{j>n}V_j$, and on each remaining sector it is an isometry up to the
factor $g_j(d)$: for $v,v'\in V_j$ and $v''\in V_{j'}$ with $j'\neq j$,
\be \label{eq:HSproduct}
\tr\left[\left(\sum_Tv_TR(T)\right)^{\!\dagger}\sum_Tv'_TR(T)\right]=g_j(d)\,v^\dagger v',
\qquad
\tr\left[\left(\sum_Tv_TR(T)\right)^{\!\dagger}\sum_Tv''_TR(T)\right]=0 .
\ee
Hence, writing $\com_k^{(j)}(\cC_n)$ for the image of $V_j$, the commutant decomposes into
Hilbert-Schmidt orthogonal sectors,
\be
\com_k(\cC_n)=\bigoplus_{j=0}^{\min(n,r)}\com_k^{(j)}(\cC_n),\qquad\dim\com_k^{(j)}(\cC_n)=m_j,
\ee
and the operators $R(T)$ are linearly independent if and only if $n\ge k-1$.
\end{theorem}

\begin{proof}
By \cref{prp:bijection}, $G_{T,T'}=d^{\dim(T\cap T')}=d^{\,k-\dist(T,T')}$,
so that $G=\sum_{i=0}^{r}d^{\,k-i}A_i$ lies in $\BM$. By \cref{eq:Phi}, it acts on $V_j$ as
$\sum_id^{\,k-i}P_i(j)=d^k\mathcal{K}_j(1/d)$. Since $\mathcal{K}_j$ is a product of $r$ factors
and $k-r=1$, this equals
$d\prod_{l<r-j}(d+q^l)\prod_{l<j}(d-q^l)=g_j(d)$, which proves the
decomposition~\cref{eq:gj}; the projectors are those of \cref{eq:Ej}
and do not depend on $n$. 

 For $j\le\min(n,r)$, every factor of $g_j(d)$ is positive, since $l<j\le n$
gives $q^l<q^n=d$; for $j>n$, the factor with $l=n$ vanishes. For
$j<\min(n,r)$, the ratio $g_{j+1}(d)/g_j(d)=(d-q^j)/(d+q^{r-j-1})$ is smaller
than one, so the non-zero eigenvalues are strictly decreasing. The rank and the
determinant follow directly.

For $v,v'\in\CC^{\Sig}$, the Hilbert-Schmidt inner product of
$\sum_Tv_TR(T)$ and $\sum_Tv'_TR(T)$ is
\be
v^\dagger Gv'=\sum_{j}g_j(d)\,v^\dagger E_jv' .
\ee
For $v'\in V_{j'}$ this is $g_{j'}(d)\,v^\dagger v'$, which gives the
isometry relation within a sector and the orthogonality between different
sectors in \cref{eq:HSproduct}, since the $V_j$ are mutually orthogonal. Taking $v'=v$, the norm
$\sum_jg_j(d)\|E_jv\|^2$ vanishes if and only if $E_jv=0$ for all $j$ with
$g_j(d)>0$, i.e., if and only if $v\in\bigoplus_{j>n}V_j$. Since the operators $R(T)$ span the commutant for every $n$~\cite{NebeRainsSloane2006,NebeScheeren2024}, the map $v\mapsto\sum_Tv_TR(T)$ is onto the commutant, so
the commutant is the orthogonal sum of the images $\com_k^{(j)}(\cC_n)$ with
$j\le\min(n,r)$; the map is injective on each such $V_j$, hence
$\dim\com_k^{(j)}(\cC_n)=m_j$. Finally, since $m_j>0$ for all $j$ by \cref{eq:mult}, the
kernel vanishes if and only if $n\ge r=k-1$, which is the linear independence
of the $R(T)$.
\end{proof}

The spectrum has a duality between the sectors $j$ and $r-j$, which will be useful below for the parity of the Clifford-Weingarten functions in \cref{thm:rational}. Recall that {$\varepsilon(T)=(-1)^{\dist(T,\Delta)}$}.

\begin{corollary}[Duality]\label{cor:duality}
Let $D_\varepsilon=\mathrm{diag}(\varepsilon)$. For every $j$, $E_{r-j}=D_\varepsilon E_jD_\varepsilon$, $m_{r-j}=m_j$, $\theta_{r-j}=-\theta_j$, and
\be
g_{r-j}(d)=(-1)^k\,g_j(-d).
\ee
\end{corollary}

\begin{proof}
From~\cref{eq:Phi}, $\mathcal{K}_{r-j}(z)=\mathcal{K}_j(-z)$, so that $P_i(r-j)=(-1)^iP_i(j)$ and $\omega_{r-j}(i)=(-1)^i\omega_j(i)$. The first two statements follow from \cref{eq:Ej} and $\varepsilon(T)\varepsilon(T')=(-1)^{\dist(T,T')}$, and the last one from $g_j(d)=d^k\mathcal{K}_j(1/d)$.
\end{proof}

This is the Clifford version of the transposition of Young diagrams under which the contents change sign; in the language of \cref{prp:hooks}, it is the transposition of the hook. The sector $j=0$, spanned by the uniform vector, plays the role of the symmetric representation, and the sector $j=r$ that of the antisymmetric one.

The decomposition in \cref{eq:gj} is the Clifford counterpart of the one in \cref{eq:glambda}: the eigenvalue $\prod_{(a,b)\in\lambda}(d+b-a)$ of the sector of the partition $\lambda\vdash k$, of dimension $(f^\lambda)^2$, is replaced by $g_j(d)$, with multiplicity $m_j$. 
The eigenvalues in \cref{thm:gram} make the stable range $n\ge k-1$ of
Ref.~\cite{GNW2021} manifest. For $n\ge r$, all the $g_j(d)$ are positive and
all the sectors survive. Below this range, the sectors disappear one by one: when $n$ decreases by one,
the eigenvalue $g_{n+1}(d)$ becomes zero, and the sector $j=n+1$ is lost, so
that only the sectors $j=0,\dots,n$ survive. This observation clarifies several pieces of empirical evidence in the literature; for example, this is precisely why replica tensor-network methods for single-qubit Clifford gates ($q=2$, $n=1$) at $k=4$ have a local replica-space dimension of $\dim\com_4(\cC_1)=m_0+m_1=15$ rather than $|\Sigma_4(2)|=30$~\cite{MagniTurkeshi2025, Turkeshi2026LectureNotes}.

The decomposition of the commutant in \cref{thm:gram} gives its dimension as a
sum of multiplicities,
$\dim\com_k(\cC_n)=\sum_{j\le\min(n,r)}m_j$. This calculation was also performed in a different way in Ref.~\cite{BittelEtAl2025}.
Let us conclude by giving credit to previous results:
partial spectral information (including the eigenvalue $g_n(d)$) also appears in Ref.~\cite{BouganisMarzecBallesteros2025}, while distinct spectral problems, namely the irreducible decomposition of $\cC_n^{\otimes k}$ and the diagonalization of $\sum_T R(T)$, were studied in Refs.~\cite{MontealegreMoraGross2021,MontealegreMoraGross2022} and Ref.~\cite{HayashiLu2026}, respectively. The addition of this paper is the presentation of the spectral decomposition for every $n$ and $k$, linking $\Sig$ to the dual polar graph.

\paragraph{Examples.} For $k=3$, we can appreciate the difference made by the local dimension $q$. In fact, in this case the graphs of the unitary and Clifford groups are both complete bipartite; they are commonly denoted $K_{m,m}$, with $m=3$ for the unitary group and $m=q+1$ for the Clifford group, and the spectrum can be found by hand. The adjacency matrix has the eigenvalues $m$ on the uniform vector, $-m$ on the sign vector, and $0$ with multiplicity $2m-2$. The distance-two matrix joins the distinct vertices of the same class, so that $A^2=m(\id+A_2)$. Hence $G=d^3\id+d^2A+dA_2$ acts as $d^3+d^2\theta+d(\theta^2/m-1)$ with $\theta\in\{m,0,-m\}$, i.e., as
\be\label{eq:k3}
d(d+1)(d+m-1),\qquad d(d^2-1),\qquad d(d-1)(d-m+1),
\ee
with multiplicities $1$, $2m-2$, and $1$. For $m=3$, this is \cref{eq:glambda} for $k=3$; for $m=q+1$, it gives $d(d+1)(d+q)$, $d(d^2-1)$, and $d(d-1)(d-q)$, with multiplicities $1$, $2q$, and $1$, i.e., \cref{thm:gram} at $k=3$. For qubits, these are the unitary sectors of $\lambda=(3),(2,1),(1,1,1)$; for odd $q$, this is the diagonalization of Ref.~\cite{ZhuMaoYi2024}. The spherical functions are read off from $P_1(j)=\theta_j$ and $P_2(j)=\theta_j^2/m-1$, with $k_1=q+1$ and $k_2=q$,
\be\label{eq:omega-k3}
\omega_0=(1,1,1),\qquad\omega_1=(1,0,-1/q),\qquad\omega_2=(1,-1,1),
\ee
where the entries are the values at $i=0,1,2$. For qubits and $k=4$, the eigenvalues are $d(d+1)(d+2)(d+4)$, $d(d^2-1)(d+2)$, $d(d^2-1)(d-2)$, and $d(d-1)(d-2)(d-4)$, with multiplicities $1,14,14,1$. Comparing with \cref{fig:young}, the eigenvalues of $j=1,2$ coincide with those of $\lambda=(3,1)$ and $(2,1,1)$, the diagram $(2,2)$ has no counterpart, and those of $j=0,3$ differ from the ones of $(4)$ and $(1,1,1,1)$ by the replacement of $d\pm3$ with $d\pm4$ [\cref{fig:overview}(b)].

\subsubsection{Hooks and \texorpdfstring{$q$}{q}-contents}\label{sec:hooks}
The last example shows how the eigenvalues and the multiplicities of \cref{thm:gram} have also a simple pictorial description similar to the Young diagrams. 

We call them the \emph{hook diagrams}, cf.~\cref{fig:overview}. These are Young diagrams of the form $(k-j,1^j)$, where we have a corner, an \emph{arm} of $k-j-1$ boxes to its right, and a \emph{leg} of $j$ boxes below it. Their contents are $0$ in the corner, $1,\dots,r-j$ along the arm, and $-1,\dots,-j$ down the leg. We now extend the concept of content $c$, defining the \emph{$q$-content}
\be\label{eq:qcontent}
\kappa_q(c)\coloneqq\sgn(c)\,q^{|c|-1}\quad(c\neq0),\qquad\kappa_q(0)\coloneqq0 .
\ee
In terms of it, we can rephrase~\cref{eq:gj,eq:mult}.
\begin{proposition}[Hooks and $q$-contents]\label{prp:hooks}
For every $k\ge1$ and $0\le j\le r$, the Gram eigenvalue of the sector $j$ is the product over the boxes of the hook $(k-j,1^j)$, with $c=b-a$ the content of the box in row $a$ and column $b$,
\be\label{eq:hook-eigenvalue}
g_j(d)=\prod_{(a,b)\in(k-j,1^j)}\left(d+\kappa_q(c)\right).
\ee
Moreover, the multiplicity is a weighted count of the standard Young tableaux $\mathsf{T}$ of the same hook,
\be\label{eq:hook-mult}
m_j=\sum_{\mathsf{T}}q^{L({\mathsf{T}})+2N({\mathsf{T}})},
\ee
where $L({\mathsf{T}})$ is the length of the branch, arm or leg, that does not contain the entry $k$, and $N({\mathsf{T}})$ is the number of pairs of entries $s<t$ of ${\mathsf{T}}$, both different from $k$, with $s$ in the arm and $t$ in the leg.
\end{proposition}

\begin{figure}[t]
\centering
\begin{tikzpicture}[font=\small,>=Stealth]
% ---------------- (a) the three tableaux of (3,1)
\node[anchor=base west] at (-0.35,1.3) {$(a)$};
\ydiag{yplain}{0}{0.8}{1/1/1,1/2/3,2/1/2}\ydiag{ysh}{0}{0.8}{1/3/4}
\ydiag{yplain}{2.9}{0.8}{1/1/1,1/2/2,2/1/3}\ydiag{ysh}{2.9}{0.8}{1/3/4}
\ydiag{yplain}{5.8}{0.8}{1/1/1,1/2/2,1/3/3}\ydiag{ysh}{5.8}{0.8}{2/1/4}
\node[anchor=base west] at (-0.1,-0.85) {$L=1,\ N=0$};
\node[anchor=base west] at (2.8,-0.85) {$L=1,\ N=1$};
\node[anchor=base west] at (5.7,-0.85) {$L=2,\ N=0$};
\node[anchor=base west] at (-0.1,-1.4) {weight $q$};
\node[anchor=base west] at (2.8,-1.4) {weight $q^3$};
\node[anchor=base west] at (5.7,-1.4) {weight $q^2$};
% ---------------- (b) area of a lattice path
\begin{scope}[xshift=9.6cm]
\node[anchor=base west] at (-0.35,1.3) {$(b)$};
\ydiag{yplain}{0}{0.8}{1/1/1,1/2/2,2/1/3,3/1/4}\ydiag{ysh}{0}{0.8}{1/3/5}
\draw[->,line width=1.1pt,black!70] (1.95,0.15)--(2.6,0.15);
\fill[csky!55] (3.0,-0.75) rectangle (3.7,0.65);
\draw[gray!60,line width=0.4pt] (3.0,-0.75) rectangle (3.7,0.65) (3.0,-0.05)--(3.7,-0.05);
\draw[cnavy,line width=1.6pt] (3.0,-0.75)--(3.7,-0.75)--(3.7,0.65);
\node[anchor=north,inner sep=2pt] at (3.35,-0.78) {$2$};
\node[anchor=west,inner sep=2pt] at (3.72,-0.4) {$3$};
\node[anchor=west,inner sep=2pt] at (3.72,0.3) {$4$};
\node[anchor=base west] at (2.8,-1.4) {$N=2$};
\end{scope}
\end{tikzpicture}
\caption{\emph{Multiplicities from hook tableaux (\cref{prp:hooks}).} (a) The three standard Young tableaux of the hook $(3,1)$, with the box of $k=4$ shaded. For the unitary group, the sector of this diagram has multiplicity $3^2=9$, the number of pairs of tableaux. For the Clifford group, each tableau of the sector $j=1$ has the weight $q^{L+2N}$, and $m_1=q+q^3+q^2$, i.e., $14$ for qubits and $39$ for $q=3$. (b) The number $N$ as an area, for a tableau of the hook $(3,1,1)$ with $k=5$: after erasing $5$, the entries $2,3,4$ are read in increasing order, with a step to the right for an entry of the arm and a step up for an entry of the leg. Here $N=2$ and $L=2$, and the weight is $q^6$.}
\label{fig:hooks}
\end{figure}
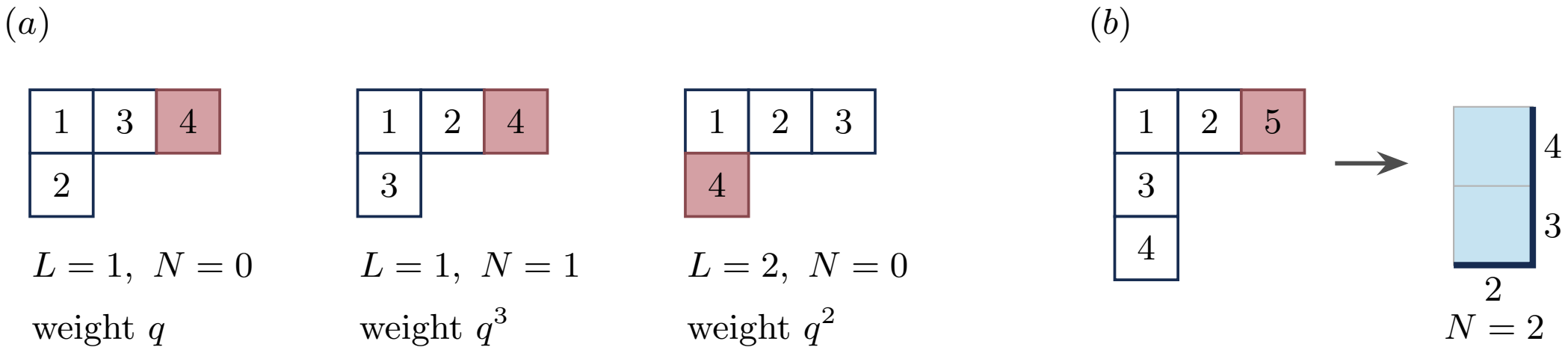

\begin{proof}
It is easy to see, by \cref{eq:gj}, that the corner gives the factor $d$, the arm the factors $d+q^l$ with $l<r-j$, and the leg the factors $d-q^l$ with $l<j$. 
For the multiplicity, consider that a standard tableau {$\mathsf{T}$} of the hook has $1$ in the corner, and it is determined by the set of the $j$ entries of the leg. As in a standard Young tableau, the entries are placed in increasing order along the leg and the arm. One can read the numbers $2,\dots,k-1$ in increasing order and associate a lattice path to them, with a step to the right for each entry of the arm and a step up for each entry of the leg. Each step up sees the horizontal steps made before it, so that $N({\mathsf{T}})$ is the area, in number of boxes, between the path and the vertical axis to its left [\cref{fig:hooks}(b)]. The Gaussian binomial coefficient is the generating function of this area over the lattice paths in a box~\cite{Stanley2012}. If $k$ ends the arm, the path has $j$ steps up among $r-1$ and $L({\mathsf{T}})=j$, and the sum over these tableaux is $q^j\qqbin{r-1}{j}$; if $k$ ends the leg, the path has $j-1$ steps up and $L({\mathsf{T}})=r-j$, and the sum is $q^{r-j}\qqbin{r-1}{j-1}$. Together, they give the second expression in \cref{eq:mult}.
\end{proof}

Thus, the rule ``one factor $d+c$ for each box'' of \cref{eq:glambda}, valid for the compact groups, holds for the Clifford group too, with the integer contents replaced by signed powers of $q$, and with hooks only. For $q=2$, $\kappa_2(c)=c$ for $|c|\le2$, which explains the coincidence with the unitary spectrum for $k\le3$ and, for $k=4$, for the sectors $j=1,2$. The multiplicities follow a different pattern. For the unitary group, the multiplicity counts the pairs of tableaux, one for each side of the unitary sector; for the Clifford group, it is a sum of weights over single tableaux. If one formally sets $q=1$, every weight is one and $m_j$ becomes $\binom rj$, the number of standard tableaux of the hook. Instead, at finite $q$ each tableau contributes with a power of $q$. For example, the six tableaux of the hook $(3,1,1)$ give $m_2=2q^2+2q^4+2q^6$ for $k=5$, i.e., $168$ for qubits, and for $k=6$ one finds $m_1=q+q^3+q^4+q^5+q^7$, i.e., $186$ for qubits.

\subsection{Clifford-Weingarten functions for the complex Clifford group}\label{sec:cw_func}
From the spectral decomposition, we can compute the Clifford-Weingarten functions, i.e., the entries of the Clifford-Weingarten matrix $\Wg\coloneqq G^{+}$, the Moore-Penrose pseudoinverse of the Gram matrix~\cite{BittelEtAl2025,LeoneOlivieroZhouHamma2021,HinscheEtAl2025}, for any number of qudits. 
\begin{theorem}[Clifford-Weingarten functions]\label{thm:wg}
For every $n\ge0$ and $k\ge1$, $\Wg=\sum_{j\le\min(n,r)}E_j/g_j(d)$. Hence, $\Wg_{T,T'}=w_{\dist(T,T')}$ depends only on the distance, with
\be\label{eq:wi}
w_i=\frac{1}{|\Sig|}\sum_{j=0}^{\min(n,r)}\frac{m_j\,\omega_j(i)}{g_j(d)} .
\ee
Moreover, the twirl operator $\Phi^{(k)}_{\cC_n}=\sum_{j\le\min(n,r)}\Phi_j$, where
\be\label{eq:Phij}
\Phi_j(O)=\frac{m_j}{|\Sig|\,g_j(d)}\sum_{T,T'\in\Sig}\omega_j\left(\dist(T,T')\right)\,\tr[R(T')^\dagger O]\,R(T)
\ee
is the orthogonal projection onto the sector $\com_k^{(j)}(\cC_n)$ of the commutant, of rank $m_j$.
\end{theorem}

\begin{proof}
\Cref{eq:wi} follows directly from \cref{thm:gram} and inserting it in the expression for the twirl~\cref{eq:spanning} gives~\cref{eq:Phij}. Let $\mathsf{V}:\CC^{\Sig}\to\com_k(\cC_n)$, $e_T\mapsto R(T)$, so that $\mathsf{V}^\dagger\mathsf{V}=G$ and $\Phi_j=g_j(d)^{-1}\mathsf{V}E_j\mathsf{V}^\dagger$. Then $\Phi_j\Phi_{j'}=g_j^{-1}g_{j'}^{-1}\mathsf{V}E_jGE_{j'}\mathsf{V}^\dagger=\delta_{j,j'}\Phi_j$, the image of $\Phi_j$ is $\mathsf{V}V_j=\com_k^{(j)}(\cC_n)$, and $\tr\Phi_j=g_j^{-1}\tr(E_jG)=m_j$.
\end{proof}

In the stable range, $n\geq k-1$, the Clifford-Weingarten functions are rational functions of $d$ with a simple structure. Defining
\be
D_k(d)\coloneqq d\prod_{l=0}^{k-2}\left(d^2-q^{2l}\right)=\frac{g_0(d)\,g_r(d)}{d},
\ee
we can characterize this structure.

\begin{theorem}[Structure of the Clifford-Weingarten functions]\label{thm:rational}
Let $n\ge k-1$. For $i=0,\dots,r$,
\be
w_i=\frac{N_i(d)}{D_k(d)},
\ee
where $N_i$ is a polynomial of degree $r-i$ with leading coefficient $(-1)^iq^{\binom i2}$ and parity $(-1)^{r-i}$, which does not depend on $n$. In particular,
\be\label{eq:w-asym}
w_i=(-1)^i\,q^{\binom i2}\,d^{-k-i}\left(1+O(d^{-2})\right),
\ee
and the two Clifford-Weingarten functions at the largest distances are
\be\label{eq:w-top}
w_r=\frac{(-1)^r\,q^{\binom r2}}{D_k(d)},\qquad w_{r-1}=\frac{(-1)^{r-1}\,q^{\binom{r-1}2}\,d}{D_k(d)}\quad(k\ge2).
\ee
Moreover, $D_k$ is the least common denominator of the functions $w_i$, and all the poles of the matrix $G(d)^{-1}$, located at $d=0$ and at $d=\pm q^l$ with $0\le l\le k-2$, are simple.
\end{theorem}

The coefficient $(-1)^iq^{\binom i2}$ is the M\"obius function of the lattice of subspaces of $\F_q^i$~\cite{Rota1964,Stanley2012}. For $k=2$, $w_0=d/D_2$ and $w_1=-1/D_2$, the unitary values. For $k=3$ and $k=4$, the theorem and~\cref{eq:wi} give, for every prime $q$,
\begin{align}
k=3:&\quad w_0=\frac{d^2-q^2+q}{D_3(d)},\quad w_1=\frac{-d}{D_3(d)},\quad w_2=\frac{q}{D_3(d)},\\
k=4:&\quad w_0=\frac{d\,(d^2-q^4+q)}{D_4(d)},\quad w_1=-\frac{d^2-q^4+q^3}{D_4(d)},\quad w_2=\frac{q\,d}{D_4(d)},\quad w_3=\frac{-q^3}{D_4(d)},
\end{align}
with $D_3=d(d^2-1)(d^2-q^2)$ and $D_4=d(d^2-1)(d^2-q^2)(d^2-q^4)$. For qubits, the case $k=3$ is the unitary Weingarten function, while for $k=4$ values start to differ. \Cref{eq:w-top} is the counterpart of the formula $\Wg(c_k)=(-1)^{k-1}\mathrm{Cat}_{k-1}/\prod_{j=1-k}^{k-1}(d+j)$ for the full cycle~\cite{Collins2003}, with the Catalan number, the M\"obius function of the lattice of non-crossing partitions, replaced by $q^{\binom r2}$. Below the stable range, $w_i$ is given by~\cref{eq:wi} with the sum restricted to $j\le n$, and it is no longer of this form.

The proof of \cref{thm:rational} follows the one for the unitary group~\cite{Collins2003}, in three steps. First, $D_k(d)\,w_i(d)$ is a polynomial, because each $1/g_j(d)$ has simple poles at $d=0$ and $d=\pm q^l$ only. Second, its degree and its leading coefficient come from the expansion at large $d$, where products of Gram matrices are dominated by the configurations of minimal total length, i.e., by the geodesics: the signed count of the geodesic chains between two labels is the M\"obius function of their interval, which \cref{lem:geodesic} identifies with the lattice of subspaces of $\F_q^i$. Third, the parity follows from the duality $j\leftrightarrow r-j$ of \cref{cor:duality}. Here, we need geodesic intervals of the dual polar graph. For generators $L,L'$ at distance $i$, we define the interval $[L,L']=\{M:\dist(L,M)+\dist(M,L')=i\}$, ordered by $M\preceq M'$ if $\dist(L,M)+\dist(M,M')=\dist(L,M')$.

\begin{lemma}[Geodesic intervals]\label{lem:geodesic}
Let $L,L'$ be generators at distance $i$, and $I=L\cap L'$. The map $S\mapsto M_S=S+(S^\perp\cap L')$ is an order-reversing bijection from the subspaces $I\subseteq S\subseteq L$, ordered by inclusion, onto $[L,L']$. Hence $[L,L']$ is isomorphic to the lattice of subspaces of $\F_q^i$.
\end{lemma}

\begin{proof}
The form pairs $L/I$ and $L'/I$ perfectly, because $L^\perp=L$ and $L'^\perp=L'$. Let $s=\dim S$. Then $(S^\perp\cap L')/I$ is the annihilator of $S/I$ in $L'/I$, so that $\dim(S^\perp\cap L')=2r-i-s$. The subspace $M_S$ is totally singular, $S\cap(S^\perp\cap L')=I$, and $\dim M_S=r$; hence $M_S$ is a generator with $\dist(L,M_S)\le r-s$ and $\dist(M_S,L')\le s+i-r$. By the triangle inequality, both are equalities, $M_S\in[L,L']$, and $M_S\cap L=S$. Conversely, let $M\in[L,L']$ and $S=M\cap L$. The geodesic condition reads $\dim(M\cap L)+\dim(M\cap L')=r+\dim I$, and since $(M\cap L)+(M\cap L')\subseteq M$ has dimension $r+\dim I-\dim(M\cap I)\le r$, we get $I\subseteq M$, hence $I\subseteq S$. Then $M\subseteq S^\perp$, so that $M\cap L'\subseteq S^\perp\cap L'$, and both have dimension $2r-i-s$; hence $M\supseteq M_S$, i.e., $M=M_S$. For $S'\subseteq S$, $M_S\cap M_{S'}\supseteq S'+(S^\perp\cap L')$, of dimension $r-(s-s')$, so that $\dist(M_S,M_{S'})\le\dist(L,M_{S'})-\dist(L,M_S)$; by the triangle inequality this is an equality, and $M_S\preceq M_{S'}$. Conversely, if $M_S\preceq M_{S'}$, then $M_S$ lies in the interval between $L$ and $M_{S'}$, whose intersection is $S'$, and the first part of the proof gives $S=M_S\cap L\supseteq S'$. Hence $[L,L']$ is isomorphic to the subspaces between $I$ and $L$ under reverse inclusion, i.e., to the dual of the lattice of subspaces of $L/I\simeq\F_q^i$, which is isomorphic to the lattice itself.
\end{proof}

\begin{proof}[Proof of \cref{thm:rational}]
We regard $d$ as a real variable. By \cref{eq:Phi}, $G(d)\coloneqq\sum_id^{k-i}A_i=\sum_jg_j(d)E_j$ holds identically in $d$, so that the rational functions $w_i(d)$ defined by~\cref{eq:wi} with $\min(n,r)$ replaced by $r$ are the entries of $G(d)^{-1}$ whenever $g_j(d)\neq0$ for all $j$. Each $1/g_j(d)$ has only simple poles, located at $d=0$, at $d=-q^l$ with $l<r-j$, and at $d=q^l$ with $l<j$. Hence $N_i(d)=D_k(d)\,w_i(d)$ is a polynomial.

To find its degree, we expand at large $d$. We have $G(d)=d^k(\id+B)$ with $B=\sum_{i\ge1}d^{-i}A_i$, and $G(d)^{-1}=d^{-k}\sum_{s\ge0}(-B)^s$. The $(T,T')$ entry of $A_{i_1}\cdots A_{i_s}$ counts the sequences $T=T_0,T_1,\dots,T_s=T'$ with $\dist(T_{l-1},T_l)=i_l$. By the triangle inequality, only $i_1+\dots+i_s\ge\dist(T,T')=i$ contributes, and the terms with $i_1+\dots+i_s=i$ are the strict chains $T=T_0\prec T_1\prec\dots\prec T_s=T'$ in $[T,T']$. Therefore, the coefficient of $d^{-k-i}$ is $\sum_s(-1)^s\#\{\text{chains of length }s\}$, which by Philip Hall's theorem~\cite{Rota1964,Stanley2012} is the M\"obius function of $[T,T']$, equal to $(-1)^iq^{\binom i2}$ by \cref{lem:geodesic}. The entries of a product of $s$ matrices $A_{i_l}$ are at most $|\Sig|^{s-1}$, and there are $2^{N-1}$ tuples of positive integers with sum $N$, so that the terms with $i_1+\dots+i_s=N$ contribute at most $(2|\Sig|)^Nd^{-k-N}$, and those with $N>i$ sum to $O(d^{-k-i-1})$. Since $D_k$ has degree $2r+1=k+r$, $N_i$ has degree $r-i$ and leading coefficient $(-1)^iq^{\binom i2}$.

Finally, by \cref{cor:duality}, $g_j(-d)=(-1)^kg_{r-j}(d)$, $m_{r-j}=m_j$, and $\omega_{r-j}(i)=(-1)^i\omega_j(i)$, so that $w_i(-d)=(-1)^{k+i}w_i(d)$. Since $D_k$ is odd, $N_i(-d)=(-1)^{r-i}N_i(d)$. This gives~\cref{eq:w-asym}, and~\cref{eq:w-top} follows because a polynomial of degree at most one with the parity of its degree is a monomial. Finally, the poles of $G(d)^{-1}=\sum_jE_j/g_j(d)$ are simple because those of each $1/g_j(d)$ are, and no factor of $D_k$ cancels in $w_r$, whose numerator is a non-zero constant.
\end{proof}

\Cref{thm:rational} refines the asymptotics of Ref.~\cite{BittelEtAl2025}, which bound the off-diagonal Clifford-Weingarten functions by $O(|\Sig|^2d^{-k-1})$ for $n\ge k^2-3k+13$, by giving the exact leading term at each distance, with relative corrections of order $d^{-2}$. In the unitary case, the leading coefficients of the Weingarten function are signed Catalan numbers~\cite{Collins2003,CollinsSniady2006}; here, they are the M\"obius function of a subspace lattice, which is the lattice of the geodesics between two stochastic Lagrangian subspaces.

\subsection{Real and quaternionic Clifford groups}\label{sec:real_quater}
We conclude this presentation of the spectral decomposition highlighting how an analogous construction holds, for qubits ($q=2$), for the real and quaternionic Clifford groups --- the counterparts of the orthogonal and symplectic Lie groups. 
In this case $d=2^n$.

For qubits, the Pauli group modulo phases is $\F_2^{2n}$, and it can be lifted to a group of matrices in three ways~\cite{BoltRoomWall1961,CalderbankCameronKantorSeidel1997,NebeRainsSloane2001,NebeRainsSloane2006}. The first is the complex Pauli group, whose normalizer in $\cU(2^n)$ is the Clifford group $\cC_n$. The second is the group generated by the real matrices $X_i$ and $Z_i$, whose elements $X^aZ^b$ square to $(-1)^{Q^+(a,b)}$ with $Q^+(a,b)=a\cdot b$. Its normalizer in the orthogonal group $\cO(2^n)$ is the \emph{real Clifford group} $\cC^{\mathbb R}_n=\cC_n\cap \cO(2^n)$, generated by the Hadamard, $Z$, and controlled-NOT gates, with quotient the full orthogonal group $\cO^+_{2n}(2)$ of the quadratic form $Q^+$. The third is the group generated by $iX_1$, $iZ_1$, and by $X_i$, $Z_i$ for $i\ge2$, whose elements square to $(-1)^{Q^-(a,b)}$ with $Q^-(a,b)=a\cdot b+a_1+b_1$. It commutes with the antiunitary operator $\Theta=J\mathsf{K}$, where $J=iY_1$ and $\mathsf{K}$ is the complex conjugation, which satisfies $\Theta^2=-1$. Its normalizer in the compact symplectic group $\USp(2^n)=\{U\in\cU(2^n):U^{\top}JU=J\}$ is the \emph{quaternionic Clifford group} $\cC^{\mathbb H}_n$, i.e., the group of the Clifford unitaries that commute with $\Theta$, with quotient the full orthogonal group $\cO^-_{2n}(2)$ of the quadratic form $Q^-$.

Thus, the three groups consist of the Clifford unitaries that commute with no antiunitary operator, with the complex conjugation $\mathsf{K}$, for which $\mathsf{K}^2=1$, and with $\Theta$, for which $\Theta^2=-1$, as in Dyson's threefold way~\cite{Dyson1962}. They are the Clifford counterparts of the compact groups $\cU(d)$, $\cO(d)$, and $\USp(d)$ with their Haar measures~\cite{Mezzadri2007}, reviewed in \cref{sec:OSp}.
We stress, however, that this Dyson picture holds only when $d$ is even, meaning it does not hold for generic qudits of odd prime dimension $q>2$. In this regime, other discrete symmetries occur, and their commutant and spectral characterizations are left for further studies.

We also note that the condition $\Theta U\Theta^{-1}=U$ is imposed on the gates, and it is different from the time-reversal symmetry $\Theta U\Theta^{-1}=U^\dagger$ of an evolution operator, which defines the circular ensembles. The real Clifford group is an orthogonal $3$-design but not a $4$-design~\cite{NebeRainsSloane2001,HashagenFlammiaGrossWallman2018}, and the quaternionic one is a symplectic $3$-design~\cite{GuralnickTiep2005,GrevinkEtAl2026}. The quaternionic structures associated with the quadratic refinements of the symplectic form of the Pauli group, and the symplectic $2$-design property of the corresponding subgroups of the Clifford group, were recently studied in Ref.~\cite{Frembs2026}; see also Refs.~\cite{KalsiRomitoSchomerus2022,WestMeleLaroccaCerezo2025,GarciaMartinBracciaCerezo2025,KhannaKumarVasseurLudwig2026, TanBrouwer2026a} for the orthogonal and the symplectic group in quantum information.

\subsubsection{Real Clifford group}
The commutant of the real Clifford group is spanned by the operators $R(T)$ of \cref{eq:R-def}, where now $T$ runs over the set $\Sigma^{\mathbb R}_k$ of all the \emph{self-dual binary codes} of length {$2k$}~\cite{Runge1996,NebeRainsSloane2001,NebeRainsSloane2006,NebeScheeren2024,Bachoc2005}, i.e., the $k$-dimensional subspaces $T\subseteq\F_2^{2k}$ satisfying $T=T^\perp$ with respect to the standard inner product on $\F_2^{2k}$ (equivalently, $v\cdot v'=0\bmod 2$ for all $v,v'\in T$, dropping the modulo-four condition that defines $\Sig$ for qubits). The number of such codes is $|\Sigma^{\mathbb R}_k|=\prod_{i=1}^{k-1}(1+2^i)$~\cite{MagniHeinrichLeoneTurkeshi2026}, to be compared with the $(2k-1)!!$ pairings that label the commutant of the orthogonal group. As for $\Sig$, the Gram matrix is $G^{\mathbb R}_{T,T'}=d^{\dim(T\cap T')}$.

Every $T\in\Sigma^{\mathbb R}_k$ contains $\one$, since $v\cdot\one=|v|\bmod2=v\cdot v=0$ for $v\in T$, so that $\one\in T^\perp=T$ and $T\subseteq\one^\perp$. On $\one^\perp$, the standard inner product is alternating, with radical $\langle\one\rangle$, so that it induces a non-degenerate alternating form on $W_k=\one^\perp/\langle\one\rangle$, and $T\mapsto T/\langle\one\rangle$ is a bijection from $\Sigma^{\mathbb R}_k$ onto the Lagrangian subspaces of this symplectic space of dimension $2r$. Hence the graph in which $T\sim T'$ when $\dim(T\cap T')=k-1$ is the \emph{symplectic dual polar graph} $C_r(2)$, with distance~\cite{BCN1989}
\be\label{eq:real-distance}
\dist(T,T')=k-\dim(T\cap T')\;.
\ee
In coding theory, two self-dual codes that share a subcode of codimension one are called neighbours~\cite{BrualdiPless1991}, and $C_r(2)$ is the neighbour graph of the binary self-dual codes~\cite{Dougherty2022}.

We recall the spectral theory of the symplectic dual polar graph from Refs.~\cite{Stanton1980,BCN1989,Worawannotai2013}. $C_r(2)$ is distance-regular, but it is not bipartite; thus it has {$\intc_i=2^i-1$} neighbours at distance $i-1$, {$\inta_i=2^i-1$} at distance $i$, and {$\intb_i=2^{r+1}-2^{i+1}$} at distance $i+1$, and, with the notation of \cref{eq:Phi}, the eigenvalues {$P^{\mathbb R}_i(j)$} of its distance matrices {$A^{\mathbb R}_i$} have the generating function $\sum_i{P^{\mathbb R}_i(j)}z^i=\poch{-2z}{r-j}\poch{z}{j}$ with $q=2$, i.e., the factors $1+q^lz$ of~\cref{eq:Phi} are replaced by $1+q^{l+1}z$. In particular, $\theta^{\mathbb R}_j=2^{r-j+1}-2^j-1$~\cite{Nebe2006,Nebe2009}, and the multiplicities are 
\be\label{eq:mult-real}
m^{\mathbb R}_j=2^j\,\tbin{r}{j}\,\frac{1+2^{\,r+1-2j}}{1+2^{\,r+1-j}}\prod_{i=1}^{j}\frac{1+2^{\,r+1-i}}{1+2^{\,i-1}} .
\ee
As in \cref{eq:Ej}, its projectors have entries $(E^{\mathbb R}_j)_{T,T'}=\frac{m^{\mathbb R}_j}{|\Sigma^{\mathbb R}_k|}\,\omega^{\mathbb R}_j\left(\dist(T,T')\right)$, where the spherical functions are $\omega^{\mathbb R}_j(i)\coloneqq P^{\mathbb R}_i(j)/k^{\mathbb R}_i$, with $k^{\mathbb R}_i=P^{\mathbb R}_i(0)=2^{\binom{i+1}{2}}\tbin{r}{i}$ the number of vertices at distance $i$.
The proof of \cref{thm:gram} then goes through without changes: as in the complex case, the Gram matrix is the classical kernel $z^{\dist}$ of the graph~\cite{KoohestaniObataTanaka2021}, evaluated at $z=1/d$.

\begin{theorem}[Spectral decomposition for the real Clifford group]\label{thm:real}
For every $k\ge1$ and $n\ge0$, with $d=2^n$,
\be\label{eq:g-real}
G^{\mathbb R}=\sum_{j=0}^{r}g^{\mathbb R}_j(d)\,E^{\mathbb R}_j,\qquad g^{\mathbb R}_j(d)=d\prod_{l=0}^{r-j-1}\left(d+2^{l+1}\right)\prod_{l=0}^{j-1}\left(d-2^l\right),
\ee
where $E^{\mathbb R}_j$ are the projectors of the symplectic dual polar graph $C_r(2)$, of rank $m^{\mathbb R}_j$. The eigenvalues with $j\le\min(n,r)$ are positive and distinct, and $g^{\mathbb R}_j(d)=0$ for $j>n$. Hence
\be
\dim\com_k(\cC^{\mathbb R}_n)=\sum_{j=0}^{\min(n,r)}m^{\mathbb R}_j,
\ee
the operators $R(T)$, $T\in\Sigma^{\mathbb R}_k$, are linearly independent if and only if $n\ge k-1$, and the Weingarten functions of the real Clifford group are
\be
w^{\mathbb R}_i=\frac{1}{|\Sigma^{\mathbb R}_k|}\sum_{j=0}^{\min(n,r)}\frac{m^{\mathbb R}_j\,\omega^{\mathbb R}_j(i)}{g^{\mathbb R}_j(d)}=(-1)^i\,2^{\binom i2}\,d^{-k-i}\left(1+O(d^{-1})\right).
\ee
\end{theorem}

\begin{proof}
By \cref{eq:real-distance}, $G^{\mathbb R}=\sum_id^{k-i}{A^{\mathbb R}_i}$ belongs to the Bose-Mesner algebra of $C_r(2)$, and it acts on the sector $j$ as $d^k\poch{-2/d}{r-j}\poch{1/d}{j}$, which is~\cref{eq:g-real}. The remaining statements follow as in \cref{thm:gram,thm:wg,thm:rational}; \cref{lem:geodesic} and the expansion at large $d$ only use the fact that the vertices are the maximal totally isotropic subspaces of a polar space, so that the leading coefficient is again the M\"obius function of the subspace lattice.
\end{proof}

For $k\le3$, all the self-dual codes are pairings, and~\cref{eq:g-real} is the spectrum of the Gram matrix of the orthogonal group, $\prod_{(a,b)\in\lambda}(d+2b-a-1)$ with multiplicity $f^{2\lambda}$~\cite{CollinsMatsumoto2009}. For $k=4$, the $30$ additional codes are the extended Hamming codes, and the spectrum is $d(d+2)(d+4)(d+8)$, $d(d-1)(d+2)(d+4)$, $d(d-1)(d-2)(d+2)$, $d(d-1)(d-2)(d-4)$, with multiplicities $1,35,84,15$. There are two differences with the complex case. First, the symplectic dual polar graph is not bipartite, and there is no analogue of \cref{cor:duality}; accordingly, the corrections to the leading term of the Weingarten functions are of relative order $1/d$, as for the orthogonal group~\cite{CollinsSniady2006}. Second, changing the sign of $d$ does not exchange the sectors of the real Clifford group: it leads instead to the quaternionic one, as we now show.

\begin{figure}[t]
\centering
\begin{tikzpicture}[font=\small]
\node[anchor=base] at (1.12,1.25) {unitary};
\node[anchor=base] at (5.62,1.25) {orthogonal};
\node[anchor=base] at (10.12,1.25) {symplectic};
\node[anchor=east] at (-0.45,-0.04) {Haar};
\ydiag{yin}{0}{0.8}{1/1/0,1/2/1,1/3/2,1/4/3,2/1/-1,3/1/-2}
\ydiag{yin}{4.5}{0.8}{1/1/0,1/2/2,1/3/4,1/4/6,2/1/-1,3/1/-2}
\ydiag{yin}{9.0}{0.8}{1/1/0,1/2/1,1/3/2,1/4/3,2/1/-2,3/1/-4}
\begin{scope}[yshift=-3.0cm]
\node[anchor=base] at (1.12,1.25) {complex};
\node[anchor=base] at (5.62,1.25) {real};
\node[anchor=base] at (10.12,1.25) {quaternionic};
\node[anchor=east] at (-0.45,-0.04) {Clifford};
\ydiag{yor}{0}{0.8}{1/1/0,1/2/1,1/3/2,1/4/4,2/1/-1,3/1/-2}
\ydiag{yor}{4.5}{0.8}{1/1/0,1/2/2,1/3/4,1/4/8,2/1/-1,3/1/-2}
\ydiag{yor}{9.0}{0.8}{1/1/0,1/2/1,1/3/2,1/4/4,2/1/-2,3/1/-4}
\end{scope}
\end{tikzpicture}
\caption{{\emph{Hooks for the three symmetry classes, for $k=6$ copies and $j=2$.}} Top: the numbers that enter the Gram eigenvalues of the unitary, orthogonal, and symplectic group for the hook $(4,1,1)$, i.e., the contents $c$, with the arm doubled for $\cO(d)$ and the leg doubled for $\USp(d)$ (\cref{eq:zonal}). Bottom: the complex, real, and quaternionic Clifford groups of qubits, obtained by replacing each integer $c$ with $\sgn(c)\,2^{|c|-1}$ before doubling. In all the six cases, the eigenvalue is the product over the boxes of $d$ plus the number in the box; for instance, $g^{\mathbb R}_2(d)=d(d+2)(d+4)(d+8)(d-1)(d-2)$.}
\label{fig:threehooks}
\end{figure}
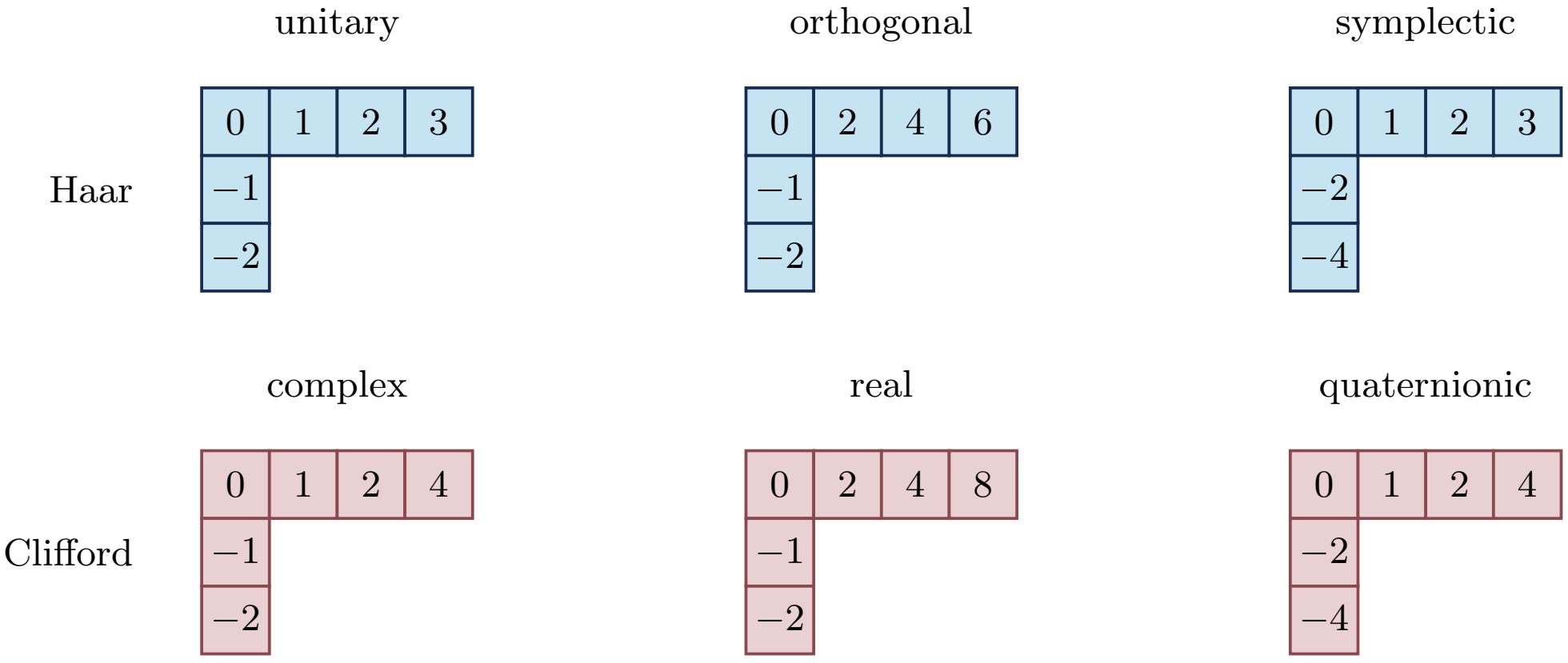

\subsubsection{Quaternionic Clifford group}
For the Haar measures, the symplectic group is obtained from the orthogonal one by the change $d\to-d$: the Gram matrix and the Weingarten function of the Brauer basis of $\USp(d)$ are those of $\cO(d)$ at $-d$, up to signs (see \cref{sec:OSp} and Refs.~\cite{Matsumoto2013,CollinsMatsumoto2017}). Here we argue that the same relation holds between the quaternionic and the real Clifford groups.

The construction of the commutant follows that of the real Clifford group. Only the first qubit needs a change, because the antiunitary $\Theta=(iY_1)\mathsf K$ that defines $\cC^{\mathbb H}_n$ acts on it. The labels are again the self-dual codes $T\in\Sigma^{\mathbb R}_k$; what changes is their operator form. 
For every $T\in\Sigma^{\mathbb R}_k$, the quadratic form $Q\circ\pi$ is linear on $T$, so that there is a vector $h_T\in\F_2^k$ with $Q(\pi v)=h_T\cdot(x+y)$ for $v=(x,y)\in T$, and $h_T$ can be chosen to vanish if and only if $Q\circ\pi$ vanishes on $T$, i.e., $T\in\Sig$. 
The vector $h_T$ selects some of the $k$ tensor copies, those $c\in\{1,\dots,k\}$ with $(h_T)_c=1$, and it measures how far $T$ is from being a stochastic Lagrangian subspace (i.e., from belonging to $\Sig$): transposing the selected copies maps $T$ to a stochastic Lagrangian subspace $T^\Gamma\in\Sig$. Since $R(T^\Gamma)$ commutes with $C^{\otimes k}$ for every Clifford unitary $C$, undoing the transposition shows that $R(T)$ commutes with the operator obtained from $C^{\otimes k}$ by replacing $C$ with its complex conjugate $\bar C$ on the selected copies.
For the real Clifford group, $\bar C=C$, so that every $R(T)$ is already in the commutant. For the quaternionic Clifford group, the commutation with $\Theta$ means $\bar C=Y_1CY_1$ so that $\bar C$ differs from $C$ only by this conjugation. Compensating it on each selected copy gives the operators
\be\label{eq:RH}
R^{\mathbb H}(T)\coloneqq Y_1^{h_T}\,R(T)\,Y_1^{h_T}
\ee
where $Y_1^{h_T}$ is the product of the operators $Y_1$ acting on the selected copies; they commute with $C^{\otimes k}$ for every $C\in\cC^{\mathbb H}_n$, and $R^{\mathbb H}(T)=R(T)$ for $T\in\Sig$. In the same way, for $\USp(d)$ the transposed legs of a Brauer pairing carry the symplectic form $J$, whose role is played here by $iY_1$.

The operators $R^{\mathbb H}(T)$ span $\com_k(\cC^{\mathbb H}_n)$, and their Gram matrix is
\be\label{eq:gram-quat}
G^{\mathbb H}_{T,T'}\coloneqq\tr\left[R^{\mathbb H}(T)^\dagger R^{\mathbb H}(T')\right]=s_Ts_{T'}\,(-1)^{\dist(T,T')}\,d^{\dim(T\cap T')},\qquad s_T\coloneqq(-1)^{\dist(T,\Delta)},
\ee
with $d=2^n$. Since $\dim(T\cap T')=k-\dist(T,T')$, the matrix $(-1)^{\dist(T,T')}d^{\dim(T\cap T')}$ is $(-1)^k$ times the Gram matrix $d^{\dim(T\cap T')}$ of the real Clifford group evaluated at $-d$. 
A formal treatment of this commutant will appear in another publication~\cite{master}. 

\begin{theorem}[Spectral decomposition for the quaternionic Clifford group]\label{thm:quat}
Let $k\ge1$, $n\ge1$, and $d=2^n$. The Gram matrix~\cref{eq:gram-quat} decomposes as $G^{\mathbb H}=\sum_{j=0}^rg^{\mathbb H}_j(d)\,E^{\mathbb H}_j$, with the eigenvalues
\be\label{eq:g-quat}
g^{\mathbb H}_j(d)\coloneqq(-1)^k\,g^{\mathbb R}_{r-j}(-d)=d\prod_{l=0}^{r-j-1}\left(d+2^{l}\right)\prod_{l=0}^{j-1}\left(d-2^{l+1}\right),
\ee
where $g^{\mathbb R}_j$ is given by~\cref{eq:g-real}, and where $E^{\mathbb H}_j=D_sE^{\mathbb R}_{r-j}D_s$, with $D_s=\mathrm{diag}(s_T)$, are orthogonal projectors of rank {$m^{\mathbb H}_j\coloneqq m^{\mathbb R}_{r-j}$}. The eigenvalues with $j\le\min(n-1,r)$ are positive and distinct, and $g^{\mathbb H}_j(d)=0$ for $j\ge n$. 
Hence the operators $R^{\mathbb H}(T)$ are linearly independent if and only if $n\ge k$, and the Weingarten matrix is $(\Wg^{\mathbb H})_{T,T'}=s_Ts_{T'}\,w^{\mathbb H}_{\dist(T,T')}$, with
\be
w^{\mathbb H}_i=\frac{1}{|\Sigma^{\mathbb R}_k|}\sum_{j=0}^{\min(n-1,r)}\frac{m^{\mathbb H}_j\,\omega^{\mathbb R}_{r-j}(i)}{g^{\mathbb H}_j(d)} .
\ee
For $n\ge k$, $w^{\mathbb H}_i(d)=(-1)^k\,w^{\mathbb R}_i(-d)$, where $w^{\mathbb R}_i(d)$ is the rational function of \cref{thm:real} in the stable range.
\end{theorem}

\begin{proof}
By~\cref{eq:gram-quat}, $G^{\mathbb H}=D_s\,\widehat{G}\,D_s$ with $\widehat{G}=\sum_i(-1)^id^{k-i}A^{\mathbb R}_i$, where $A^{\mathbb R}_i$ are the distance matrices of $C_r(2)$. As in the proof of \cref{thm:real}, $\widehat{G}$ acts on the sector $j$ of $C_r(2)$ as $d^k\poch{2/d}{r-j}\poch{-1/d}{j}$ with $q=2$, which is $g^{\mathbb H}_{r-j}(d)$. For $d=2^n$, the ratio $g^{\mathbb H}_{j+1}(d)/g^{\mathbb H}_j(d)=(d-2^{j+1})/(d+2^{r-j-1})$ lies in $(0,1)$ for $j+1<n$ and vanishes for $j+1=n$, which gives the statements on the eigenvalues, the rank of the Gram matrix, and its pseudoinverse. In the stable range, $\widehat{G}^{-1}$ has the entries $|\Sigma^{\mathbb R}_k|^{-1}\sum_jm^{\mathbb R}_j\,\omega^{\mathbb R}_j(i)/[(-1)^kg^{\mathbb R}_j(-d)]=(-1)^kw^{\mathbb R}_i(-d)$.
\end{proof}

It also follows that the dimension of the commutant is 
\be\label{eq:dim-quat}
\dim\com_k(\cC^{\mathbb H}_n)=\sum_{j=0}^{\min(n-1,r)}m^{\mathbb H}_j.
\ee

Thus, as for the orthogonal and the symplectic group~\cite{Matsumoto2013,CollinsMatsumoto2017}, the Gram matrix and the Weingarten functions of the quaternionic Clifford group are those of the real one at $-d$, up to the signs $s_T$ and the overall factor $(-1)^k$. In particular, $w^{\mathbb H}_i=2^{\binom i2}d^{-k-i}(1+O(d^{-1}))$. Note that $g^{\mathbb H}_j(2^n)=0$ if and only if $j\ge n$: the kernel starts one sector earlier than for the real and complex groups, as for the symplectic group compared with the orthogonal one. More precisely, by \cref{thm:real,eq:dim-quat} and $m^{\mathbb H}_j=m^{\mathbb R}_{r-j}$, the kernel of the Gram matrix on $n$ qubits has the dimension of the commutant of the real Clifford group on $k-1-n$ qubits. For $1\le n\le k-1$, $\dim\com_k(\cC^{\mathbb H}_n)+\dim\com_k(\cC^{\mathbb R}_{k-1-n})=|\Sigma^{\mathbb R}_k|$. For $k\le3$, all the codes are pairings, the operators $R^{\mathbb H}(T)$ are, up to signs, the Brauer operators of $\USp(d)$, and \cref{thm:quat} reduces to the known result for the symplectic group~\cite{Matsumoto2013}, in agreement with the fact that $\cC^{\mathbb H}_n$ is a symplectic $3$-design.

\subsubsection{Hooks for the three classes} 
In the language of \cref{prp:hooks}, the eigenvalues $g^{\mathbb R}_j(d)$ are again products over the boxes of the hook $(k-j,1^j)$, with the $q$-contents of the arm doubled: the arm carries the numbers $2\kappa_2(c)=2,4,8,\dots$ and the leg the numbers $\kappa_2(c)=-1,-2,-4,\dots$. This is the same modification that leads from the unitary to the orthogonal group in \cref{eq:zonal}: for a hook, the orthogonal numbers $2b-a-1$ are $2c$ on the arm and $c$ on the leg, and the symplectic numbers $b-2a+1$ are $c$ on the arm and $2c$ on the leg. Similarly, for the quaternionic Clifford group, the hooks giving $g^{\mathbb H}_j(d)$ have the contents of the leg doubled. The three Clifford groups of qubits are thus obtained from the three classical groups by the same rule, with the replacement of an integer $c$ by $\kappa_2(c)=\sgn(c)\,2^{|c|-1}$ (\cref{fig:threehooks}).

\section{Applications}\label{sec:applications}
With the spectral decomposition at hand, we now turn to three applications. In quantum information, we study the convergence of $t$-doped Clifford circuits to approximate unitary $k$-designs (\cref{sec:doped}). In many-body physics, we compute the anticoncentration of random matrix-product states with periodic boundary conditions (\cref{sec:mps}) and solve the purification dynamics of a global model of monitored Clifford circuits (\cref{sec:purification}).

\subsection{Unitary designs with doped Clifford circuits}\label{sec:doped}

\subsubsection{Setup and prior work}

We consider the generation of approximate unitary $k$-designs, that is, ensembles of unitaries whose $k$-fold twirl approximates the Haar average over $\cU(d)$. Since the Clifford group $\cC_n$ is only a unitary $2$-design (and a $3$-design for qubits), reaching higher orders ($k\ge 3$, or $k\ge 4$ for qubits) requires non-Clifford gates. A standard construction is the \emph{$t$-doped Clifford circuit} on $n$ qudits of prime local dimension $q$ ($d=q^n$),
\be\label{eq:doped-circuit}
U_t = C_t K_t C_{t-1} \cdots C_1 K_1 C_0 ,
\ee
where $C_0,\dots,C_t$ are drawn independently and uniformly from $\cC_n$, and $K_1,\dots,K_t$ are independent single-qudit unitaries acting on the first qudit, sampled from a probability distribution (measure) $\mu$ on $\cU(q)$. We mainly consider \emph{Haar doping} on a compact subgroup $H\subseteq\cU(q)$ not contained in $\cC_1$, where $\mu$ is the normalized Haar measure on $H$. Write $\bar H\coloneqq H/(H\cap\{e^{i\theta}\id_q\})$ for the image of $H$ modulo global phases, and let $h\coloneqq\dim_{\mathbb R}\bar H$ be the number of continuous real parameters needed to specify a gate in $H$ up to a phase. For qubits, Haar-random single-qubit gates ($H=\cU(2)$) have $h=3$, since up to a phase any gate can be written in Euler angles as $K=e^{i\alpha Z}e^{i\beta Y}e^{i\gamma Z}$. Uniform diagonal phase gates ($H=\cU(1)$) have $h=1$, as they take the form $K=e^{i\theta Z}$ with $\theta\in[0,2\pi)$. Finally, the discrete group generated by the $\mathrm{T}$ gate, $H=\langle\mathrm{T}\rangle=\{\mathrm{T}^m\}_{m=0}^7$ with $\mathrm{T}=\operatorname{diag}(1,e^{i\pi/4})$, requires no continuous parameters and has $h=0$. In \cref{prp:doped-gap} below, $\mu$ can in fact be any probability measure on $\cU(q)$, not necessarily supported on a subgroup, such as a fixed $\mathrm{T}$ gate.

Using the trace norm $\|X\|_1\coloneqq\tr\sqrt{X^\dagger X}$ and Hilbert-Schmidt norm $\|X\|_2\coloneqq\sqrt{\tr(X^\dagger X)}$ for operators, together with the superoperator norms $\|\mathcal{L}\|_2\coloneqq\sqrt{\Tr(\mathcal{L}^\dagger\mathcal{L})}$ and $\|\mathcal{L}\|_{2\to 2}\coloneqq\sup_{\|X\|_2\le 1}\|\mathcal{L}(X)\|_2$, we quantify the convergence of the $k$-fold twirl $\Phi_t^{(k)}(\bullet)=\EE[U_t^{\otimes k}\,\bullet\,U_t^{\dagger\otimes k}]$ to the Haar twirl $\Phi_{\cU(d)}^{(k)}$ through three standard diagnostics:
\begin{enumerate}[leftmargin=1.8em,itemsep=2pt,topsep=3pt]
\item \emph{Relative $\varepsilon$-approximate $k$-design:}
\bbb
(1-\varepsilon)\Phi_{\cU(d)}^{(k)} \preceq \Phi_t^{(k)} \preceq (1+\varepsilon)\Phi_{\cU(d)}^{(k)},
\eee
where $\mathcal{A}\preceq\mathcal{B}$ means that the difference map $\mathcal{B}-\mathcal{A}$ is completely positive (mapping every positive operator, even on an extended system, to a positive operator).
\item \emph{Additive $\varepsilon$-approximate $k$-design in diamond norm:}
\bbb
\big\|\Phi_t^{(k)}-\Phi_{\cU(d)}^{(k)}\big\|_\diamond \le \varepsilon,\qquad
\|\mathcal{L}\|_\diamond \coloneqq \sup_{\|X\|_1\le 1}\big\|(\mathcal{L}\otimes\id)(X)\big\|_1,
\eee
where $\id$ is the identity channel on an auxiliary system of the same dimension $d^k$; the diamond norm governs the optimal single-shot distinguishability between the two $k$-copy channels.
\item \emph{Frame-potential convergence (squared Hilbert-Schmidt distance):} for two independent realizations $U_t,U_t'$, the unitary frame potential $F_t\coloneqq\EE\big|\tr(U_t^\dagger U_t')\big|^{2k}$ takes its minimum value $k!$ on $\cU(d)$ for $d\ge k$. The difference from this Haar value equals the squared Hilbert-Schmidt distance between the two twirls,
\bbb
\mathcal{F}_t \coloneqq F_t - k! = \big\|\Phi_t^{(k)} - \Phi_{\cU(d)}^{(k)}\big\|_2^2 ,
\eee
so $\mathcal{F}_t=0$ if and only if $U_t$ is an exact unitary $k$-design. Likewise, for the $k$-copy state ensemble $\Psi_t\coloneqq\EE\big[(U_t\ket{0}\!\bra{0}U_t^\dagger)^{\otimes k}\big]$ and its Haar counterpart $\Psi_{\cU(d)}\coloneqq\Pi_{\mathrm{sym}}/d_{\mathrm{sym}}$ (with $\Pi_{\mathrm{sym}}$ the projector onto the symmetric subspace of dimension $d_{\mathrm{sym}}\coloneqq\binom{d+k-1}{k}$, so that $\|\Psi_{\cU(d)}\|_2^2=d_{\mathrm{sym}}^{-1}$), we consider the relative squared Hilbert-Schmidt distance
\bbb
\mathcal{R}_t \coloneqq \frac{\|\Psi_t-\Psi_{\cU(d)}\|_2^2}{\|\Psi_{\cU(d)}\|_2^2} = d_{\mathrm{sym}}\,\|\Psi_t-\Psi_{\cU(d)}\|_2^2 = d_{\mathrm{sym}}\tr(\Psi_t^2) - 1 .
\eee
\end{enumerate}

Determining how many non-Clifford insertions $t$ are necessary and sufficient as a function of $n$ and $k$ has been the subject of intense recent work, yet prior Clifford-Weingarten approaches faced two major bottlenecks:
\begin{itemize}[leftmargin=1.5em,itemsep=2pt,topsep=3pt]
\item \emph{Quadratic system-size barrier ($n=\Omega(k^2)$):} Because earlier analyses lacked the spectrum of $G(d)$ and relied on rough matrix estimates scaled by the full commutant size $|\Sig|\sim q^{k^2/2}$, Haferkamp \emph{et al.}~\cite{HaferkampEtAl2023} obtained additive diamond-norm designs in $t=O(\log^2 k\,(k^4+k\log\varepsilon^{-1}))$ and relative designs in $t=O(\log^2 k\,(nk+\log\varepsilon^{-1}))$ for qubit circuits with discrete doping $\{\id,K,K^\dagger\}$ only in the quadratic regime $n=\Omega(k^2)$ (dropping the $\log^2 k$ factors for Haar-random $\cU(2)$ gates).
\item \emph{$t$-dependent threshold and logarithmic frame-potential gap:} Building on asymptotic Clifford-Weingarten estimates~\cite{BittelEtAl2025}, Leone \emph{et al.}~\cite{LeoneOlivieroHammaEisertBittel2026} proved matching lower bounds $t=\Omega(nk)$ (up to logarithmic factors) for relative designs up to $k=O(n)$, while leaving the upper bound above $k=O(\sqrt{n})$ open. Moreover, their convergence bounds for $\mathcal{F}_t$ and state designs (for diagonal phases, $h=1$) required a $t$-dependent system size $n\ge\frac{7}{4}k^2-6k+19+3t+\log_2 t+t\log_2 k$, which prevents taking the large-$t$ limit at fixed $n$, and left a factor-of-$\log k$ gap between their lower bound $\Omega(k^2/\log k)$ and upper bound $O(k^2)$ on the mixing threshold $t_\varepsilon$.
\end{itemize}
Consequently, three central questions remained open in the Clifford-Weingarten literature: (i) whether the quadratic system-size restriction $n=\Omega(k^2)$ and the $t$-dependent threshold $n\ge\frac{7}{4}k^2-6k+19+3t+\log_2 t+t\log_2 k$ can be reduced down to the linear regime $n\ge k$; (ii) whether the logarithmic gap between $\Omega(k^2/\log k)$ and $O(k^2)$ in the frame-potential convergence time closes to a sharp threshold; and (iii) whether a $k$-independent spectral gap and $n$-independent diamond-norm convergence hold uniformly for arbitrary discrete or continuous gates, odd prime local dimensions $q$, and the real and quaternionic Clifford groups.

\subsubsection{Main results}

Using the dual-polar spectral decomposition of \cref{sec:Cliff_dec}, we resolve all three questions and improve the bounds across the whole linear regime $n\ge k$, as summarized in \cref{tab:doped-summary}. Setting $r=k-1$ and writing $G(d)$ and $\Wg(d)$ to keep track of $d=q^n$, three spectral properties of the Gram matrix enter directly in the proofs:
\begin{enumerate}[leftmargin=1.8em,itemsep=2pt,topsep=3pt]
\item \emph{Uniform conditioning down to $n=k$:} by \cref{thm:gram}, the extreme eigenvalues $g_0(d)$ and $g_r(d)$ of $G(d)$ keep all eigenvalues of $G(d)/d^k$ between the $k$-independent constants $\prod_{m=2}^{\infty}(1-q^{-m})$ and $\prod_{m=2}^{\infty}(1+q^{-m})$ for every $n\ge k$, which is just one qudit above the stability threshold $n=k-1$. This removes the $n=\Omega(k^2)$ restriction coming from $|\Sig|\sim q^{k^2/2}$.
\item \emph{Dual-polar metric and uniform sector ($j=0$):} for any weight $\alpha\ge 1$, the $q$-binomial identity of the $j=0$ sector (\cref{eq:qbinomial}), $\sum_{i=1}^r k_i(\alpha/d)^i=\prod_{l=0}^{r-1}(1+q^l\alpha/d)-1$, controls $\Wg(d)=G(d)^{-1}$ weighted by the distance $\dist(T,T')$ down to $n=k$. This cancels all factors of $d$ when passing to the diamond norm.
\item \emph{Spectrum at $n=1$:} even below the stability threshold, at $n=1$ where $G(q)$ has a large kernel, \cref{thm:gram} gives its two non-zero eigenvalues $g_0(q)>g_1(q)>0$. This yields the frame-potential lower bound directly, without any large-$n$ expansion or $t$-dependent threshold on $n$~\cite{LeoneOlivieroHammaEisertBittel2026}.
\end{enumerate}

\begin{table}[t]
  \centering
  \footnotesize
  \renewcommand{\arraystretch}{1.35}\setlength{\tabcolsep}{4pt}
  \begin{tabular}{@{}|@{\hspace{5pt}}l|l|l|l|@{}}
    \hline
    \textbf{Quantity} & \textbf{Prior best}~\cite{HaferkampEtAl2023,LeoneOlivieroHammaEisertBittel2026} & \textcolor{cteal}{\textbf{This work}} (\cref{prp:doped-gap,prp:doped-threshold}) & \textbf{Spectral ingredient} \\
    \hline
    Valid size $n(k,t)$ & \begin{tabular}[c]{@{}l@{}}$n=\Omega(k^2)$;\\$n=\Omega(k^2+t\log k)$ ($\mathcal{F}_t,\mathcal{R}_t$)\end{tabular} & \begin{tabular}[c]{@{}l@{}}Uniform in $n\ge k$\\(all $t\ge 1$)\end{tabular} & \begin{tabular}[c]{@{}l@{}}Exact $g_0(d),g_r(d)$\\(\cref{thm:gram,thm:real,thm:quat})\end{tabular} \\
    \hline
    Cutoff $t_\varepsilon$ ($h>0$) & \begin{tabular}[c]{@{}l@{}}$\Omega(k^2/\log k)\le t_\varepsilon\le O(k^2)$\\($h=1$)\end{tabular} & \begin{tabular}[c]{@{}l@{}}Exact $(1+o(1))\frac{k^2}{2h\log_q k}$\\(both $\mathcal{F}_t$ and $\mathcal{R}_t$)\end{tabular} & \begin{tabular}[c]{@{}l@{}}Extreme $g_0,g_r$ +\\$g_1(q)$ at $n=1$\end{tabular} \\
    \hline
    Relative $k$-design & \begin{tabular}[c]{@{}l@{}}$t=O(\log^2 k\,(nk+\log\varepsilon^{-1}))$,\\$n=\Omega(k^2)$\end{tabular} & \begin{tabular}[c]{@{}l@{}}$t=O(nk+\log\varepsilon^{-1})$,\\$n\ge k$\end{tabular} & Ratio $q^k g_r(d/q)/g_0(d)$ \\
    \hline
    Diamond $k$-design & \begin{tabular}[c]{@{}l@{}}$t=O(\log^2 k\,(k^4+k\log\varepsilon^{-1}))$,\\$n=\Omega(k^2)$\end{tabular} & \begin{tabular}[c]{@{}l@{}}$t=O(k^2+\log\varepsilon^{-1})$,\\$n\ge k$\end{tabular} & \begin{tabular}[c]{@{}l@{}}Metric $\dist$ +\\$j=0$ $q$-binomial\end{tabular} \\
    \hline
  \end{tabular}
  \caption{\emph{Doped Clifford unitary $k$-designs from the dual-polar spectral decomposition.} Comparison between prior Clifford-Weingarten bounds~\cite{HaferkampEtAl2023,LeoneOlivieroHammaEisertBittel2026} and \cref{prp:doped-gap,prp:doped-threshold}, valid uniformly in $n\ge k$ at fixed prime $q$ and fixed doping measure $\mu$ ($0<\varepsilon<1$). The relative and diamond-norm rows give sufficient doping counts for any $\mu$ with positive weight outside $\cC_1$, and extend to $\cC^{\mathbb R}_n$ ($n\ge k$) and $\cC^{\mathbb H}_n$ ($n\ge k+1$) for local $\cO(2)$ doping (on a qubit other than the first for $\cC^{\mathbb H}_n$). The cutoff row holds for $\cC_n$ under Haar doping on a compact subgroup with $h>0$.}
  \label{tab:doped-summary}
\end{table}

We now state these results precisely. Recall from \cref{sec:complex_Clif} that, upon regrouping the $k$ copies per qudit, each spanning operator factorizes identically across the $n$ qudits as $R(T)=r(T)^{\otimes n}$, where $r(T)\coloneqq\sum_{(x,y)\in T}\ket{x}\!\bra{y}$ acts on the $k$ copies of a single qudit. For a single-qudit doping measure $\mu$ on $\cU(q)$, let $\Phi_\mu^{(k)}(\bullet)\coloneqq\EE_{K\sim\mu}[K^{\otimes k}\,\bullet\,K^{\dagger\otimes k}]$ be the $k$-copy doping channel on $\mathcal{H}^{\otimes k}$ (with $K$ acting on the first qudit), denote its single-qudit restriction by $\phi_\mu$, and define the single-qudit doped Gram matrix~\cite{MagniTurkeshi2025} and normalized diagonal overlaps
\be\label{eq:doped-gram}
\widetilde{G}_{T,T'} \coloneqq \tr\!\big[r(T)^\dagger \phi_\mu\big(r(T')\big)\big],\qquad
\delta_T \coloneqq q^{-k}\,\widetilde{G}_{T,T},\qquad
\delta_* \coloneqq \max_{T\notin\cS_k}|\delta_T| .
\ee
When $\Sig=\cS_k$ (i.e., $k\le 2$, or $k=3$ for qubits), the circuit is already an exact $k$-design at $t=0$ and we set $\delta_*=0$.
Whenever $\mu$ assigns positive weight to gates outside $\cC_1$, one has $\delta_*<1$ uniformly in $k$ (Appendix~\ref{app:doped-local}). For qubits ($q=2$) and every $k\ge 4$, $\delta_*$ is determined directly by the gate nonstabilizerness~\cite{LeoneOlivieroHamma2022,BittelEtAl2025,BittelLeone2026}:
\be\label{eq:doped-sre}
\delta_* = \EE_{K\sim\mu}\!\left[2^{-M_2(K)}\right],\qquad
2^{-M_2(K)} \coloneqq \frac{1}{4}\sum_{P,P'\in\{\id,X,Y,Z\}}\left|\frac{1}{2}\tr(PKP'K^\dagger)\right|^4 ,
\ee
where $M_2(K)\ge 0$ is the $2$-R\'enyi stabilizer entropy of the single-qubit gate $K$ (which vanishes if and only if $K\in\cC_1$). Evaluating \cref{eq:doped-sre} yields $\delta_*=3/4$ for the $\mathrm{T}$ gate, $\delta_*=7/8$ for uniform diagonal phases ($h=1$), and $\delta_*=7/10$ for Haar-random single-qubit gates ($h=3$).

\begin{proposition}[Contraction by a doped qudit]\label{prp:doped-gap}
Let $M\coloneqq\Phi_{\cC_n}^{(k)}\Phi_\mu^{(k)}\Phi_{\cC_n}^{(k)}$ be the single-step twirl operator of the circuit~\cref{eq:doped-circuit}. For every prime $q$, every $n\ge k\ge 2$, and every probability measure $\mu$ on $\cU(q)$,
\be\label{eq:doped-gap}
\big\|M-\Phi_{\cU(d)}^{(k)}\big\|_{2\to 2} \le b \coloneqq 1-(1-\delta_*)\,\gamma_-,\qquad
\gamma_- \coloneqq \frac{q^k\,g_r(d/q)}{g_0(d)} = \prod_{l=0}^{k-2}\frac{d-q^{l+1}}{d+q^l} .
\ee
Since $\gamma_-\ge\prod_{m\ge 1}(1-q^{-m})/\prod_{m\ge 2}(1+q^{-m})>0$ uniformly in $n\ge k$, any measure $\mu$ with positive weight outside $\cC_1$ satisfies $b\le 1-c_{q,\mu}$ with a constant $c_{q,\mu}>0$ depending only on $q$ and $\mu$ (independent of $n$ and $k$). Consequently, for every $n\ge k$:
\begin{itemize}[leftmargin=1.5em,itemsep=1pt,topsep=2pt]
\item $U_t$ is a relative $\varepsilon$-approximate unitary $k$-design for $t=O(nk+\log\varepsilon^{-1})$;
\item $U_t$ is an additive $\varepsilon$-approximate unitary $k$-design in diamond norm for $t=O(k^2+\log\varepsilon^{-1})$, independent of $n$,
\end{itemize}
where the implicit constants depend only on $q$ and $\mu$. The same contraction bound and design scalings hold for the real and quaternionic Clifford groups $\cC^{\mathbb R}_n$ ($n\ge k$) and $\cC^{\mathbb H}_n$ ($n\ge k+1$) with targets $\cO(d)$ and $\USp(d)$, local $\cO(2)$ doping (on a qubit other than the first for $\cC^{\mathbb H}_n$), $(2k-1)!!$ Brauer pairings in place of $\cS_k$, and the extreme Gram eigenvalues of \cref{thm:real,thm:quat}.
\end{proposition}

In \cref{eq:doped-gap}, $1-\delta_*$ measures the magic injected by a single gate (for qubits and $k\ge 4$, the average linear stabilizer entropy $\EE_{K\sim\mu}[1-2^{-M_2(K)}]$), while $\gamma_-=q^k g_r(d/q)/g_0(d)$ is the ratio of the extreme Gram eigenvalues of \cref{thm:gram}. This factor is the price paid because the operators $R(T)$ are not orthogonal, and it stays bounded away from zero down to $n=k$ ($\gamma_-\ge 0.18$ for qubits). With respect to Refs.~\cite{HaferkampEtAl2023,LeoneOlivieroHammaEisertBittel2026}, \cref{prp:doped-gap} reduces the system-size condition from $n=\Omega(k^2)$ to $n\ge k$, drops the $\log^2 k$ factors (including for a deterministic $\mathrm{T}$ gate), and brings the additive diamond-norm cost from $O(k^4\log^2 k)$ down to $O(k^2)$, while holding for any prime $q$ as well as for $\cC^{\mathbb R}_n$ and $\cC^{\mathbb H}_n$. 

While the spectral gap $1-b$ already implies $\mathcal{F}_t\le|\Sig|\,b^{2t}$ and hence $t_\varepsilon=O(k^2)$, it misses the sub-quadratic logarithmic speedup driven by the \emph{typical} decay of $\delta_T$ for continuous doping ($h>0$). Our second result establishes the exact asymptotic threshold of both frame-potential excesses.

\begin{proposition}[Sharp frame-potential threshold]\label{prp:doped-threshold}
Fix a prime $q$, Haar doping on a compact subgroup $H\subseteq\cU(q)$ ($H\not\subseteq\cC_1$) with $h>0$ continuous real parameters, and $\varepsilon>0$. Let $t_\varepsilon$ be the smallest $t$ such that $\mathcal{F}_t\le\varepsilon$. Uniformly in $n\ge k$,
\be\label{eq:doped-threshold}
t_\varepsilon = \big(1+o(1)\big)\,\frac{k^2}{2h\log_q k},\qquad k\to\infty .
\ee
The same threshold holds for the state frame-potential excess $\mathcal{R}_t=d_{\mathrm{sym}}\|\Psi_t-\Psi_{\cU(d)}\|_2^2$. When $H$ is a finite non-Clifford subgroup ($h=0$, for instance powers of the $\mathrm{T}$ gate), both thresholds are $\Theta(k^2)$.
\end{proposition}

Thus, for continuous doping ($h>0$), both frame potentials display a sharp cutoff uniformly in $n\ge k$. This removes the $t$-dependent condition $n\ge\frac{7}{4}k^2-6k+19+3t+\log_2 t+t\log_2 k$ of Ref.~\cite{LeoneOlivieroHammaEisertBittel2026}, closes the multiplicative $\log k$ gap between their upper and lower bounds, and fixes the leading constant $1/(2h)$. Therefore, for qubits, Haar-random single-qubit gates ($h=3$) require three times fewer insertions than uniform diagonal phases ($h=1$), while powers of the $\mathrm{T}$ gate ($h=0$) remain on the quadratic scale $\Theta(k^2)$.

\subsubsection{Proof outline}

The proofs of \cref{prp:doped-gap,prp:doped-threshold} combine the qudit factorization of the circuit with the spectral decomposition of $G(d)$. Since the Clifford layers are independent and $(\Phi_{\cC_n}^{(k)})^2=\Phi_{\cC_n}^{(k)}$, for $t\ge 1$ the $t$-step twirl is $\Phi_t^{(k)}=M^t$ (while $\Phi_0^{(k)}=\Phi_{\cC_n}^{(k)}$). Because $R(T)=r(T)^{\otimes n}$ factorizes across qudits while $\Phi_\mu^{(k)}$ acts on a single qudit, the overlap matrix splits into an entrywise (Hadamard) product, $(X\circ Y)_{T,T'}\coloneqq X_{T,T'}Y_{T,T'}$, namely
\be\label{eq:doped-hadamard}
\tr\!\big[R(T)^\dagger\Phi_\mu^{(k)}\big(R(T')\big)\big] = G_{T,T'}(d/q)\,\widetilde{G}_{T,T'} \eqqcolon (G_\mu)_{T,T'} .
\ee
In the spanning set $\{R(T)\}$, $M$ is represented by the transfer matrix $\mathcal{T}_\mu=\Wg(d)\,G_\mu=\Wg(d)[G(d/q)\circ\widetilde{G}]$, so the doped qudit enters exclusively through the single-site matrix $\widetilde{G}$. Permutations $T\in\cS_k$ commute with $K^{\otimes k}$ and contribute $k!$ unit eigenvalues to $\mathcal{T}_\mu$. When $\mu$ is invariant under inversion ($K\mapsto K^\dagger$), $M$ is self-adjoint and, for $n\ge k$,
\be\label{eq:doped-fp-eig}
\mathcal{F}_t = \sum_{i=1}^{|\Sig|-k!}\lambda_i^{2t} ,
\ee
where $\lambda_i$ are the remaining eigenvalues of $\mathcal{T}_\mu$ outside the Haar sector.

The key step is that, for every $n\ge k$, \cref{thm:gram} gives the two-sided bound $g_r(d/q)\,\id\preceq G(d/q)\preceq g_0(d/q)\,\id$, where both $g_0(d/q)$ and $g_r(d/q)$ are of order $(d/q)^k$ up to $k$-independent constants. Together with the Schur product theorem (which preserves positive semidefinite order under entrywise multiplication), this allows us to isolate the single doped qudit in $G_\mu=G(d/q)\circ\widetilde{G}$:
\begin{enumerate}[leftmargin=1.8em,itemsep=2pt,topsep=3pt]
\item \emph{Contraction bound (\cref{prp:doped-gap}):} Pairing $G(d)$ and $G_\mu$ into a $2\times 2$ positive block matrix immediately yields $\|M-\Phi_{\cU(d)}^{(k)}\|_{2\to 2}\le 1-\gamma_-(1-\delta_*)$ for every measure $\mu$. In parallel, controlling $\Wg(d)=G(d)^{-1}$ in a norm weighted by $\alpha^{\dist(T,T')}$ via the $j=0$ generating function $\prod_{l=0}^{r-1}(1+q^l\alpha/d)-1$ cancels the $d^{\dist(T,T')}$ growth of the operator norms of $R(T)$ and yields the $n$-independent diamond-norm bound $t=O(k^2+\log\varepsilon^{-1})$.
\item \emph{Eigenvalue comparison (\cref{prp:doped-threshold}):} For Haar doping on $H$ (where $\widetilde{G}\succeq 0$), the Schur product theorem sandwiches $G_\mu$ between multiples of the diagonal matrix $\operatorname{diag}(\delta_T)$. Ostrowski's theorem then bounds every eigenvalue of $\mathcal{T}_\mu$ outside the Haar sector directly by the corresponding single-qudit overlap when both are sorted in decreasing order ($\lambda_1\ge\lambda_2\ge\dots$ and $\delta_{(1)}\ge\delta_{(2)}\ge\dots$ over $T\notin\cS_k$):
\be\label{eq:doped-ostrowski}
\gamma_-\,\delta_{(i)} \le \lambda_i \le \gamma_+\,\delta_{(i)},\qquad
\gamma_+ \coloneqq \frac{q^k g_0(d/q)}{g_r(d)} ,
\ee
where $\gamma_\pm$ remain uniformly bounded in $n\ge k$ ($\gamma_-\ge 0.18$, $\gamma_+\le 4.2$ for qubits). Substituting \cref{eq:doped-ostrowski} into \cref{eq:doped-fp-eig} gives
\be\label{eq:doped-compare}
\gamma_-^{2t}\sum_{T\notin\cS_k}\delta_T^{2t} \le \mathcal{F}_t \le \gamma_+^{2t}\sum_{T\notin\cS_k}\delta_T^{2t} ,
\ee
showing that the non-orthogonality of $\{R(T)\}$ costs at most an exponential factor $e^{O(t)}$, which is strictly subleading compared to the threshold below.
\end{enumerate}

\Cref{eq:doped-compare} reduces the frame-potential transition to a competition between the commutant size $|\Sig|=\prod_{i=0}^{k-2}(q^i+1)\simeq q^{k^2/2}$ and the decay of a typical single-qudit overlap $\delta_T$. A gate $K\in H$ at distance $z$ from the identity (modulo phases) reduces the overlap on each of the $k$ copies by $1-O(z^2)$, producing a Gaussian profile $e^{-ckz^2}$ (for a constant $c>0$) of width $k^{-1/2}$ around the identity. Because $H$ modulo phases has $h$ continuous parameters, a ball of radius $z$ carries Haar measure $\sim z^h$, so evaluating the integral around the identity gives
\be\label{eq:doped-laplace}
\delta_T \simeq \int_H e^{-ck z(K)^2}\,dK \sim \int_0^\infty z^{h-1} e^{-ckz^2}\,dz \sim k^{-h/2} .
\ee
The contribution of typical labels to the sum in \cref{eq:doped-compare} therefore scales as
\be\label{eq:doped-heuristic}
\sum_{T\text{ typical}}\delta_T^{2t} \simeq |\Sig|\big(k^{-h/2}\big)^{2t} \simeq \exp\!\Big[\tfrac{1}{2}k^2\ln q - t h\ln k\Big],
\ee
which crosses from exponentially large to exponentially small at $t\simeq\frac{k^2\ln q}{2h\ln k}=\frac{k^2}{2h\log_q k}$. Rigorously, the lower bound follows from Jensen's inequality on \cref{eq:doped-compare}, using the exact eigenvalue $g_1(q)$ of \cref{thm:gram} at $n=1$ to bound the mean overlap $\bar\delta\coloneqq|\Sig|^{-1}\sum_{T\in\Sig}\delta_T\gtrsim k^{-h/2}$. For the upper bound, we show that every \emph{non-exceptional} subspace $T$ (not spanned by too many low-weight vectors) satisfies $\delta_T\le C\,k^{-h/2}(\ln k)^{4h}=k^{-h/2+o(1)}$, while at most $E=\exp[O(k^2/\ln^2 k)]$ exceptional labels exist. By \cref{eq:doped-ostrowski}, at most $E$ non-Haar eigenvalues exceed $\gamma_+ k^{-h/2+o(1)}$, and bounding them by the contraction factor $b$ of \cref{prp:doped-gap} gives $\mathcal{F}_t\le|\Sig|(\gamma_+ k^{-h/2+o(1)})^{2t}+E\,b^{2t}$. Above the threshold, the slower decay of exceptional modes dominates the total excess, but both terms vanish immediately past \cref{eq:doped-threshold}, so the leading cutoff location is unchanged.
Complete proofs are given in Appendix~\ref{app:doped}.

We note in closing that related constant spectral gaps have also recently been obtained for continuous qubit Pauli rotations ($h=1$ in $\cC_n$ and $\mathrm{SO}(2)$ in $\cC^{\mathbb R}_n$) via representation-theoretic methods~\cite{BaerHaah2026,DongFan2026}. Here, the Gram-matrix analysis covers arbitrary discrete or continuous gates (including a fixed $\mathrm{T}$ gate) and any prime $q$, as well as the quaternionic group, diamond-norm upper bounds, and the frame-potential cutoff.

\subsection{Anticoncentration of random matrix-product states}\label{sec:mps}

Anticoncentration quantifies how much a state $\ket{\psi}$, in a $d$-dimensional Hilbert space, spreads over the computational basis states $\ket{b}$~\cite{Hangleiter2018anticoncentration,dalzell2022random}, through the characterization of the statistics of the overlaps $w=d|\langle b|\psi\rangle|^2$~\cite{LamiDeNardisTurkeshi2025, MagniChristopoulosDeLucaTurkeshi2025,TurkeshiSierant2024,Aditya2026resources,Aditya2026coherence,aditya2026higherordersymmetricquantummpemba, TirritoTurkeshiSierant2025, SauliereEtAl2026}. It has many applications in quantum information~\cite{heinrich2025anticoncentrationalmostneed} and random quantum circuit sampling~\cite{Boixo2018, Arute2019, Hangleiter2018anticoncentration,Bouland2019,WareEtAl2023,HangleiterEisert2023}. 
For a Haar-random state, $\EE\left[w^k\right]\to k!$ at large $d$, the moments of the Porter-Thomas distribution~\cite{PorterThomas1956}, while for a random stabilizer state $\EE\left[w^k\right]\to|\Sig|$, the moments of its Clifford counterpart~\cite{MagniChristopoulosDeLucaTurkeshi2025}. For random tensor networks and circuits of $n$ qudits~\cite{Garnerone2010, HaydenEtAl2016, LancienPerezGarcia2021, HaagBaccariStyliaris2023}, the moments of $w$ are partition functions of a replica model on a line, in which each tensor contributes a transfer matrix~\cite{LamiDeNardisTurkeshi2025,ChristopoulosChanDeLuca2025,sauliere2025universalityanticoncentrationchaoticquantum,MagniChristopoulosDeLucaTurkeshi2025, LamiDeLucaTurkeshiDeNardis2025, PuriTarabungaSierant2026}. For random matrix-product states with open boundary conditions, the boundary vectors give one for every replica label, so that only the uniform sector contributes. In this way, the moments were obtained for Haar-random~\cite{LamiDeNardisTurkeshi2025}, Clifford~\cite{MagniChristopoulosDeLucaTurkeshi2025}, and real Clifford gates~\cite{MagniHeinrichLeoneTurkeshi2026}. With periodic boundary conditions, instead, the trace over the bond collects all the sectors, each with its multiplicity, and the full spectral decomposition is needed. For Haar-random unitary gates, the result was given in Ref.~\cite{LamiDeNardisTurkeshi2025}. Here we obtain it for the six groups of \cref{tab:summary}.

Consider a chain of $n$ sites with periodic boundary conditions, each with a physical qudit of dimension $q$, and a bond register of dimension $\chi$, with $\chi=q^{n_\chi}$ for the Clifford groups. The tensor of the site $i$ is $A^{(i)}_b=\bra{b}U_i\ket{0}$, where $U_i$ is an independent, uniformly random element of one of the six groups of \cref{tab:summary}, acting on the bond register and on the physical qudit, and $\ket0$, $\bra b$ refer to the physical qudit. For the symplectic and the quaternionic groups, the antiunitary symmetry $\Theta$ acts on a qubit of the bond register, the same for all the sites. The resulting vector is
\be\label{eq:mps-psi}
\ket\psi=\sum_{b}\tr\left[A^{(n)}_{b_n}\cdots A^{(1)}_{b_1}\right]\,\ket{b_1\dots b_n},
\ee
with $d=q^n$. Following Ref.~\cite{LamiDeNardisTurkeshi2025}, we note that the state is normalized only on average, $\EE\left[\langle\psi|\psi\rangle\right]=1$, but not for a single realization: its norm fluctuates, and it can vanish. The following proposition concerns the amplitudes of this unnormalized vector. We denote by $X$ the set of the replica labels of the group, as in \cref{eq:spanning}, by $k_1$ the number of labels at distance one from a given label, and by $\theta_\lambda$ the sum of the numbers in the boxes of the diagram of the sector $\lambda$, listed in \cref{tab:summary}.

\begin{proposition}[Amplitude moments with periodic boundary conditions]\label{prp:mps-ring}
For each of the six groups of \cref{tab:summary}, every $k\ge1$, $n\ge1$, and every basis state $\ket b$,
\be\label{eq:mps-ring}
\EE\left[|\langle b|\psi\rangle|^{2k}\right]=\tr\left[\left(\Wg(q\chi)\,G(\chi)\right)^n\right]=\sum_{\lambda}m_\lambda\,\tau_\lambda^n,\qquad\tau_\lambda=\frac{g_\lambda(\chi)}{g_\lambda(q\chi)},
\ee
where the sum runs over the sectors with $g_\lambda(\chi)\neq0$. In the scaling limit $n,\chi\to\infty$ with $x=n/\chi$ fixed,
\be\label{eq:mps-scaling}
\EE\left[w^k\right]\to\sum_{\lambda}m_\lambda\,e^{(1-1/q)\,\theta_\lambda x}.
\ee
\end{proposition}

\begin{proof}
We have $|\langle b|\psi\rangle|^{2k}=\tr\left\lbrace\prod_i\left[(A^{(i)}_{b_i})^{\otimes k}\otimes(\bar A^{(i)}_{b_i})^{\otimes k}\right]\right\rbrace$, and the sites are independent. {For each group, the operators that span the commutant factorize over the bond register and the physical qudit as $R(\alpha)=R_\chi(\alpha)\otimes r(\alpha)$ with $\alpha\in X$, where for the symplectic and the quaternionic groups $r(\alpha)$ is the operator of the orthogonal and of the real Clifford group, respectively, since $\Theta$ acts on the bond register. Moreover, $\bra{b}^{\otimes k}r(\alpha)\ket{b}^{\otimes k}=1$ for every label $\alpha\in X$ and every basis state $\ket{b}$: every Kronecker delta in a permutation or pairing evaluates to $1$ on identical indices, and the vector $b\,\one_{2k}$ belongs to every stochastic Lagrangian subspace and to every self-dual code. By \cref{eq:spanning}, averaging over $U_i$ yields on the $k$-copy bond register the site channel $\mathcal{E}(O)=\sum_{\alpha,\beta\in X}\Wg(q\chi)_{\alpha,\beta}\,\tr\left[R_\chi(\beta)^\dagger O\right]\,R_\chi(\alpha)$, where the physical qudit contributes unity on both the output ($\bra{b_i}$) and input ($\ket{0}$) sides. Introducing the linear map $\mathsf{V}_\chi:\CC^X\to\mathcal{L}((\CC^\chi)^{\otimes k})$ defined by $\mathsf{V}_\chi e_\alpha=R_\chi(\alpha)$, we have $\mathsf{V}_\chi^\dagger\mathsf{V}_\chi=G(\chi)$ and $\mathcal{E}=\mathsf{V}_\chi\,\Wg(q\chi)\,\mathsf{V}_\chi^\dagger$; by cyclicity of the trace, $\EE\left[|\langle b|\psi\rangle|^{2k}\right]=\tr(\mathcal{E}^n)=\tr\left[\left(\Wg(q\chi)\,G(\chi)\right)^n\right]$} (for the symplectic and the quaternionic groups, the signs $s_\alpha$ of the Gram matrices cancel in the trace). Since $G(\chi)$ and $\Wg(q\chi)$ are diagonal in the same sectors, the trace is the sum over the sectors, and $g_\lambda(\chi)=0$ whenever $g_\lambda(q\chi)=0$. Finally, $g_\lambda(d)=d^k\left[1+\theta_\lambda/d+O(d^{-2})\right]$ gives $q^k\tau_\lambda=1+(1-1/q)\,\theta_\lambda/\chi+O(\chi^{-2})$, and hence $q^{kn}\tau_\lambda^n\to e^{(1-1/q)\theta_\lambda x}$.
\end{proof}

For the unitary group, \cref{eq:mps-ring} is the formula of Ref.~\cite{LamiDeNardisTurkeshi2025}, with $\tau_\lambda=\prod_{(a,b)\in\lambda}(\chi+b-a)/(q\chi+b-a)$. For the Clifford group, the products telescope,
\be\label{eq:mps-tau}
\tau_j=q^{-k}\,\frac{(\chi+q^{r-j-1})(\chi-q^{j-1})}{\chi^2-q^{-2}}=\frac{q^{-k}}{\chi^2-q^{-2}}\left(\chi^2-q^{k-3}+\frac{q-1}{q}\,\chi\,\theta_j\right),
\ee
which is an affine function of the eigenvalue $\theta_j=\qi{r-j}-\qi{j}$ of the adjacency matrix $A$ of the dual polar graph (\cref{eq:Phi}), with coefficients that do not depend on $j$. Hence, for $n_\chi\ge k-2$, the transfer matrix of a site is an affine function of $A$,
\be\label{eq:mps-transfer}
\Wg(q\chi)\,G(\chi)=\frac{q^{-k}}{\chi^2-q^{-2}}\left[\left(\chi^2-q^{k-3}\right)\id+\frac{q-1}{q}\,\chi\,A\right],
\ee
and the moments $\tr\left[\left(\Wg(q\chi)G(\chi)\right)^n\right]$ are a weighted count of the closed walks on the dual polar graph, in which each site moves the replica label by at most one step. 

\begin{figure}[t]
\centering
\begin{tikzpicture}
\begin{groupplot}[
  group style={group size=2 by 1,horizontal sep=0.8cm,ylabels at=edge left,yticklabels at=edge left},
  nb,width=0.445\textwidth,height=0.27\textwidth,xmode=log,ymode=log,ytop=0.92,
  ymin=2e-9,ymax=3e5,ytick={1e-8,1e-4,1},ylabel={$\Delta_4$}]
\nextgroupplot[xlabel={$\chi$},xmin=20,xmax=1.1e5,xtick={1e2,1e3,1e4},
  legend columns=2,legend style={at={(0.98,0.97)},anchor=north east}]
\addplot[lom,b2] table[x=chi,y=d8]{data/mps_chi.dat};
\addplot[lom,b3] table[x=chi,y=d16]{data/mps_chi.dat};
\addplot[lom,b4] table[x=chi,y=d32]{data/mps_chi.dat};
\addplot[lom,b5] table[x=chi,y=d64]{data/mps_chi.dat};
\addplot[lom,b6] table[x=chi,y=d128]{data/mps_chi.dat};
\addplot[thk,domain=1500:1e5,samples=2] {1e5*x^(-2)};
\legend{{$n=8$},{$n=16$},{$n=32$},{$n=64$},{$n=128$},$\chi^{-2}$}
\plab{0.03}{0.04}{south west}{$(a)$}
\nextgroupplot[xlabel={$x$},xmin=5e-5,xmax=8,xtick={1e-4,1e-2,1},
  legend style={at={(0.03,0.97)},anchor=north west}]
\addplot[thk] table[x=x,y=pbc]{data/mps_lim.dat};
\addplot[black,line width=0.95pt,densely dotted] table[x=x,y=obc]{data/mps_lim.dat};
\addplot[lom,b2,only marks,forget plot] table[x=x8,y=d8]{data/mps_chi.dat};
\addplot[lom,b3,only marks,forget plot] table[x=x16,y=d16]{data/mps_chi.dat};
\addplot[lom,b4,only marks,forget plot] table[x=x32,y=d32]{data/mps_chi.dat};
\addplot[lom,b5,only marks,forget plot] table[x=x64,y=d64]{data/mps_chi.dat};
\addplot[lom,b6,only marks,forget plot] table[x=x128,y=d128]{data/mps_chi.dat};
\legend{periodic,open}
\plab{0.97}{0.04}{south east}{$(b)$}
\end{groupplot}
\end{tikzpicture}
\caption{{\emph{Random matrix-product states of qubits with periodic boundary conditions, for the complex Clifford group and $k=4$ copies.}} (a) Deviation $\Delta_4=\EE\left[w^4\right]/|X|-1$ of the fourth moment of the overlaps from its value $|X|=|\Sigma_4(2)|=30$ at $x\to0$, as a function of the bond dimension $\chi$, for $n=8,16,32,64,128$ sites (light to dark). The dashed line is proportional to $\chi^{-2}$. (b) The same data as a function of $x=n/\chi$, compared with the scaling limit~\cref{eq:mps-scaling}, $[2\cosh(7x/2)+28\cosh x]/30-1$ (dashed line), and with the scaling limit for open boundary conditions, $e^{7x/2}-1$ (dotted line), from Ref.~\cite{MagniChristopoulosDeLucaTurkeshi2025}. The markers are the exact values of~\cref{eq:mps-ring}; lines in (a) are guides to the eye.}
\label{fig:mps-chi}
\end{figure}
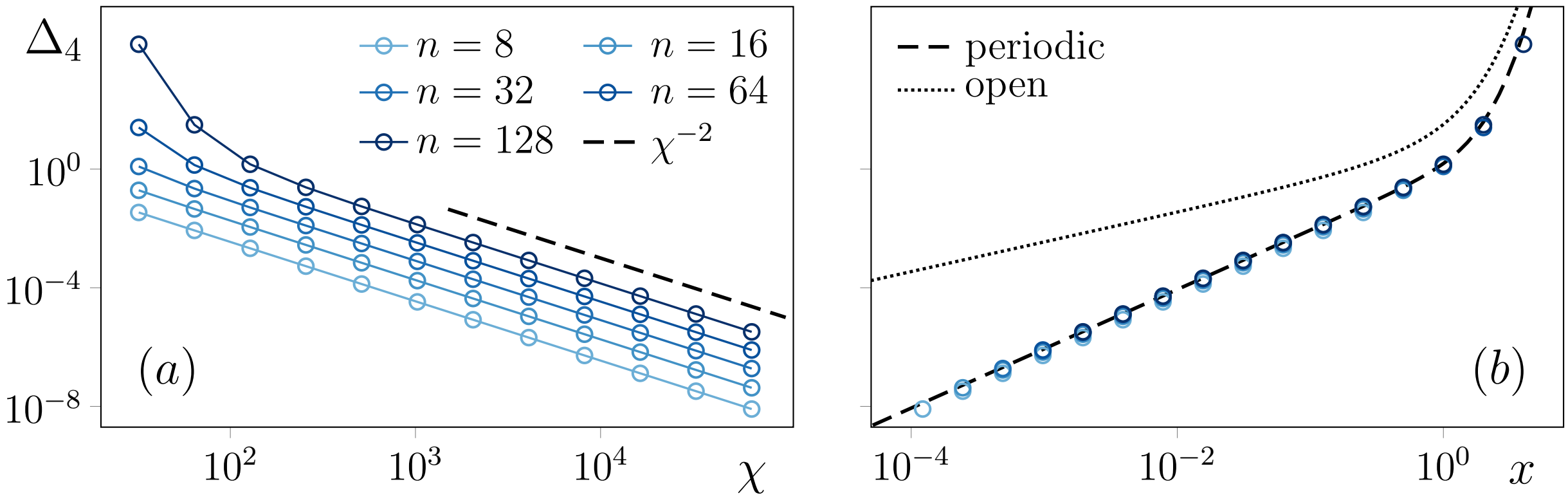

The scaling limit has a simple meaning. For the four groups without $\Theta$-symmetry (unitary, orthogonal, complex Clifford, and real Clifford), $\theta_\lambda$ is the eigenvalue of the adjacency matrix $A$ of the graph of the labels on the sector $\lambda$. 
Hence, \cref{eq:mps-scaling} reads
\be\label{eq:mps-heat}
\EE\left[w^k\right]\to\tr\,e^{(1-1/q)\,x\,A},
\ee
i.e., it is the partition function, at the inverse temperature $(1-1/q)x$, of a particle that hops between neighbouring labels, as the particle in a ring of \cref{sec:ring}. For the symplectic and the quaternionic groups, $\theta_\lambda$ is minus the eigenvalue of $A$, and the sign of the hopping is reversed. Since the graphs of the pairings and of the self-dual codes are not bipartite, the spectrum of $-A$ differs from that of $A$, and the moments of these two groups differ from those of the orthogonal and of the real Clifford group. Since $\tr A=0$ and $\tr A^2=|X|\,k_1$, at small $x$
\be\label{eq:mps-small}
\frac{\EE\left[w^k\right]}{|X|}=1+\frac{(1-1/q)^2}{2}\,k_1\,x^2+O(x^3).
\ee
With periodic boundary conditions, the moments thus approach their value at $x=0$ quadratically in $x$. For the four groups without $\Theta$-symmetry, with open boundary conditions, only the uniform sector contributes, with $\theta=k_1$, and in the scaling limit $\EE\left[w^k\right]\to|X|\,e^{(1-1/q)k_1x}$~\cite{LamiDeNardisTurkeshi2025,MagniChristopoulosDeLucaTurkeshi2025}, whose deviation is linear in $x$. Accordingly, at fixed, sufficiently large $n$ the moments of the periodic chain approach $|X|$ as $\chi^{-2}$, while those of the open chain approach the random-state value as $\chi^{-1}$~\cite{LamiDeNardisTurkeshi2025}.

\begin{figure}[t]
\centering
\begin{tikzpicture}
\begin{groupplot}[
  group style={group size=2 by 1,horizontal sep=0.2cm,ylabels at=edge left,yticklabels at=edge left},
  nb,width=0.405\textwidth,height=0.27\textwidth,ymode=log,
  xlabel={$x$},every axis x label/.append style={yshift=3.2pt},
  ytop=0.92,xmin=0,xmax=1.62,xtick={0,0.5,1},
  ymin=0.7,ymax=1000,ytick={1,10,100},
  ylabel={$\EE[w^4]/|X|$},legend style={at={(0.03,0.98)},anchor=north west},
  mkU/.style={only marks,mark=o,mark size=2.2pt,mark options={solid,line width=0.75pt,fill=none}},
  mkO/.style={only marks,mark=square,mark size=1.9pt,mark options={solid,line width=0.75pt,fill=none}},
  mkS/.style={only marks,mark=triangle,mark size=2.5pt,mark options={solid,line width=0.75pt,fill=none}}]
\nextgroupplot
\addplot[thk] table[x=x,y=U]{data/mps_groups_lim.dat};
\addplot[thk,forget plot] table[x=x,y=O]{data/mps_groups_lim.dat};
\addplot[thk,forget plot] table[x=x,y=S]{data/mps_groups_lim.dat};
\addplot[mkU,b2,forget plot] table[x=x,y=U]{data/mps_groups_chi64.dat};
\addplot[mkO,o1,forget plot] table[x=x,y=O]{data/mps_groups_chi64.dat};
\addplot[mkS,cteal!50,forget plot] table[x=x,y=S]{data/mps_groups_chi64.dat};
\addplot[mkU,b5] table[x=x,y=U]{data/mps_groups_chi1024.dat};
\addplot[mkO,o4] table[x=x,y=O]{data/mps_groups_chi1024.dat};
\addplot[mkS,cteal] table[x=x,y=S]{data/mps_groups_chi1024.dat};
\legend{scaling limit,unitary,orthogonal,symplectic}
\plab{0.985}{0.025}{south east}{$(a)$}
\nextgroupplot
\addplot[thk] table[x=x,y=C]{data/mps_groups_lim.dat};
\addplot[thk,forget plot] table[x=x,y=R]{data/mps_groups_lim.dat};
\addplot[thk,forget plot] table[x=x,y=H]{data/mps_groups_lim.dat};
\addplot[mkU,b2,forget plot] table[x=x,y=C]{data/mps_groups_chi64.dat};
\addplot[mkO,o1,forget plot] table[x=x,y=R]{data/mps_groups_chi64.dat};
\addplot[mkS,cteal!50,forget plot] table[x=x,y=H]{data/mps_groups_chi64.dat};
\addplot[mkU,b5] table[x=x,y=C]{data/mps_groups_chi1024.dat};
\addplot[mkO,o4] table[x=x,y=R]{data/mps_groups_chi1024.dat};
\addplot[mkS,cteal] table[x=x,y=H]{data/mps_groups_chi1024.dat};
\legend{scaling limit,complex,real,quaternionic}
\plab{0.985}{0.025}{south east}{$(b)$}
\end{groupplot}
\end{tikzpicture}
\caption{\emph{Random matrix-product states of qubits with periodic boundary conditions, $k=4$ copies.} Fourth moment of the overlaps, divided by its value $|X|$ at $x\to0$, as a function of {$x=n/\chi$}, for (a) the unitary, orthogonal, and symplectic groups, and (b) the complex, real, and quaternionic Clifford groups. The markers are the exact formula~\cref{eq:mps-ring} at $\chi=64$ (light) and $\chi=1024$ (dark), and the dashed lines are the scaling limit~\cref{eq:mps-scaling}. The approach to the scaling limit is slowest for the real Clifford group.}
\label{fig:mps-groups}
\end{figure}
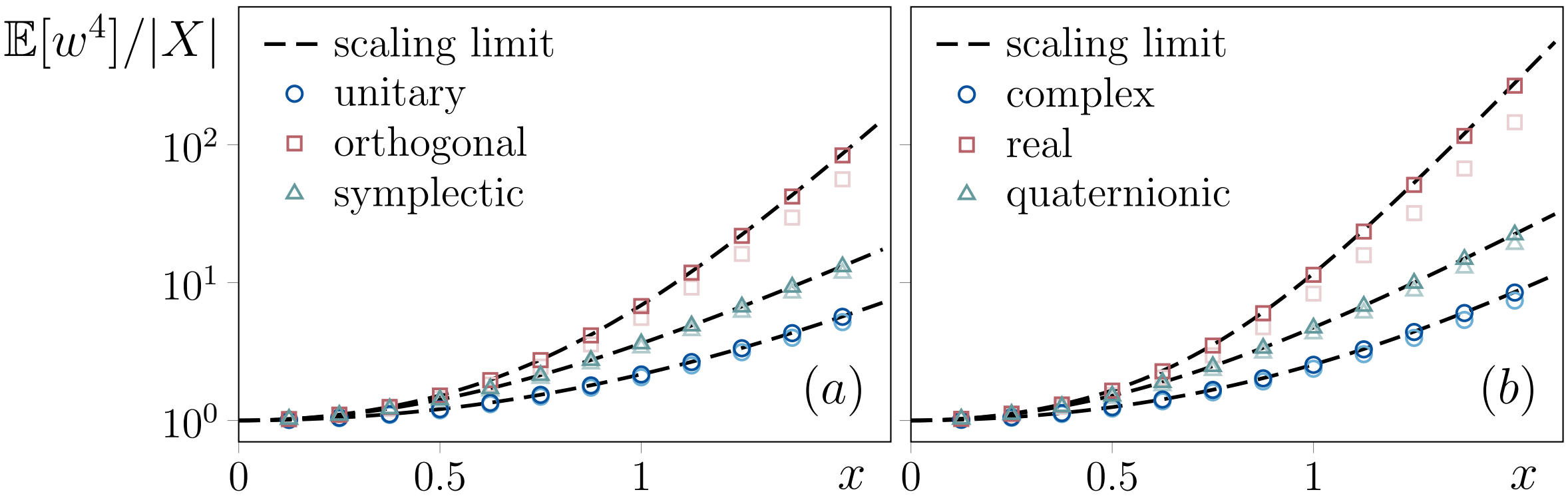

\Cref{fig:mps-chi} shows these features for qubits and $k=4$, the smallest number of copies at which the Clifford group of qubits differs from the unitary group. At fixed $n$, the deviation from $|X|$ decays as $\chi^{-2}$, and as a function of $x$ the curves for different $n$ approach the scaling limit~\cref{eq:mps-scaling}, which at small $x$ lies far below its counterpart for open boundary conditions. \Cref{fig:mps-groups} compares the six groups. At finite $\chi$, the corrections to the scaling limit are of relative order $x/\chi$, with a coefficient set by the sum of the squares of the numbers in the boxes; they are largest for the real Clifford group, whose numbers on the arm are doubled.

\subsection{Purification in monitored random circuits}\label{sec:purification}

Let us briefly explain the problem of purification in monitored dynamics~\cite{LiChenFisher2018,SkinnerRuhmanNahum2019,GullansHuse2020,FisherKhemaniNahumVijay2023}. In the general setup, a system of $n\ge1$ qudits is initialized in the maximally mixed (infinite-temperature) state $\rho_0=\id/d$, which carries extensive von Neumann entropy $S(\rho_0)=-\tr(\rho_0\ln\rho_0)=n\ln q$ and minimal purity $\tr(\rho_0^2)=1/d$, and is left to evolve by interspersing unitary operations with local projective measurements. The measurements extract information from the system, purifying the state: on average over measurement outcomes $m$, a projective measurement mapping $\rho\mapsto\rho'_m$ increases the purity, $\EE_m\left[\tr(\rho'^2_m)\right]\ge\tr(\rho^2)$, and lowers the entropy, $\EE_m\left[S(\rho'_m)\right]\le S(\rho)$. Conversely, unitary operations preserve both purity and entropy, counteracting the measurements by hiding the residual information across the Hilbert space. Concretely, we consider the global model of Refs.~\cite{DeLucaLiuNahumZhou2023,MagniGerbinoTurkeshiDeLuca2026}: at each time step, a global random unitary $U_t$ is applied, followed by a projective measurement of the first qudit in the computational basis, with Kraus operators $P_m=\ket{m}\!\bra{m}\otimes\id^{\otimes(n-1)}$, $m\in\F_q$. For unitaries $U_1,\dots,U_t$ and outcomes $m_1,\dots,m_t$, let $\check\rho_t=K\rho_0K^\dagger$, with $K=P_{m_t}U_t\cdots P_{m_1}U_1$, be the unnormalized state. Its trace $p=\tr\check\rho_t$ is the Born probability of the outcomes, and $\rho_t=\check\rho_t/p$ is the state of the system. We denote by $\langle F\rangle=\EE\sum_{m_1,\dots,m_t}p\,F$ the Born-rule average, and by $\mathcal{M}(Y)=\sum_mP_m^{\otimes k}YP_m^{\otimes k}$ the action of the measurement projection (collapse) on $k$ replicas.

By the third law of thermodynamics, when only a few qudits are measured per time step, purifying a many-body system requires a time that diverges with its size, known as the purification time. At low measurement rates, as in the global model above, this purification time is exponentially long in the system size~\cite{GullansHuse2020,FidkowskiHaahHastings2021,BentsenSahuSwingle2021}. Surprisingly, recent work showed that, once time is rescaled appropriately, the dynamics becomes universal~\cite{BulchandaniSondhiChalker2024,DeLucaLiuNahumZhou2023,GiachettiDeLuca2023, GerbinoLeDoussalGiachettiDeLuca2024}. To quantify purification, one computes Born-rule averages of nonlinear functionals of the normalized state $\rho_t$, such as the purity $\langle\tr\rho_t^2\rangle$ or higher moments $\langle\tr\rho_t^s\rangle$ (which determine the annealed R\'enyi and average von Neumann entropies). Since $\rho_t=\check\rho_t/p$ carries the random Born probability $p$ in the denominator, one cannot average over the unitaries directly. As usual in monitored dynamics, we introduce $k$ replicas and work with the unnormalized tensor power $\check\rho_t^{\otimes k}=p^k\rho_t^{\otimes k}$, which adds a weight $p^{k-1}$ inside the Born-rule average and gives back the physical observables in the replica limit $k\to1$~\cite{BaoChoiAltman2020, JianYouVasseurLudwig2020, AltlandBuchholdDiehlMicklitz2022, FavaPiroliSwannBernardNahum2023}.

For Haar-random unitary~\cite{DeLucaLiuNahumZhou2023} and orthogonal~\cite{Gerbino2026} circuits, the universal scaling functions were obtained from the sector decomposition of the corresponding commutants together with this analytic continuation $k\to1$. Specifically, Ref.~\cite{DeLucaLiuNahumZhou2023} solved the global Haar-unitary model by introducing the replica partition functions
\be\label{eq:unitary-Zdef}
Z_k(\tau;t)\coloneqq\EE\sum_{m_1,\dots,m_t}\tr\left[R(\tau)^\dagger\check\rho_t^{\otimes k}\right]=\left\langle p^{k-1}\prod_{c}\tr\rho_t^{\,|c|}\right\rangle ,\qquad\tau\in \cS_k,
\ee
where the product runs over the cycles $c$ of $\tau$ of length $|c|$. In particular, taking $\tau$ to be a single $s$-cycle yields $\langle p^{k-1}\tr\rho_t^s\rangle$, which reduces to $\langle\tr\rho_t^s\rangle$ as $k\to1$. Because a permutation operator acts trivially on $\ket{m}^{\otimes k}$, we have $\tr\left[R(\tau)^\dagger\mathcal{M}(R(\sigma))\right]=q\,G_{\tau,\sigma}(d/q)$, meaning that on the replicas a measured qudit acts as $q$ times a removed qudit. Together with~\cref{eq:intro-wg}, this gives $Z_k(\cdot\,;t)=\mathcal{T}Z_k(\cdot\,;t-1)$ with the transfer matrix $\mathcal{T}=q\,G(d/q)\,\Wg(d)$, which acts as $\Lambda_\lambda = \frac{q\,g_\lambda(d/q)}{g_\lambda(d)}$ on the sectors $\ell(\lambda)\leq d$. Since $Z_k(\tau;0)=d^{-k}G_{\tau,e}$, we obtain
\be\label{eq:unitary-Z}
Z_k(\tau;t)=\frac{1}{d^k\,k!}\sum_{\substack{\lambda\vdash k\\ \ell(\lambda)\le d}}f^\lambda\,\chi^\lambda(\tau)\,g_\lambda(d)\,\Lambda_\lambda^{\,t} ,
\ee
and at $\tau=e$ this is the collision probability $\EE\sum_{m_1,\dots,m_t}p^k$ of the measurement record. In the scaling limit $n \rightarrow \infty$ with $x = t/d$ and $k$ fixed, only the contribution of the adjacency matrix $A$ of the Cayley graph survives,
\be\label{eq:unitary-scaling}
q^{(k-1)t}Z_k(\tau;t)\to\left[e^{(q-1)xA}\right]_{\tau,e}=\frac{1}{k!}\sum_{\lambda\vdash k}f^\lambda\,\chi^\lambda(\tau)\,e^{(q-1)x{\theta_\lambda}},
\ee
with $\theta_\lambda=\sum_{\square\in\lambda}c(\square)$ the sum of the contents. The expansion of the exponential is a sum over the walks on the Cayley graph, where each step multiplies the replica state by a transposition; analytically continuing to $k\to1$ gives the universal purification scaling functions~\cite{DeLucaLiuNahumZhou2023}. The same steps apply to Haar-random orthogonal~\cite{Gerbino2026} and symplectic unitaries (see also Refs.~\cite{KalsiRomitoSchomerus2022,XiaoKawabata2026} for symmetry classes in monitored dynamics), replacing the permutations by the Brauer operators of \cref{sec:OSp} (provided, in the symplectic case, the measurement commutes with the antiunitary symmetry $\Theta=J\mathsf{K}$ of \cref{sec:OSp}, where the signs $s_p$ modify the sector sum as in the quaternionic Clifford case below).

For Clifford circuits, although a replica resolution was not previously possible, Ref.~\cite{MagniGerbinoTurkeshiDeLuca2026} showed that the Born-rule dynamics is a death process of the stabilizer rank, and that the statistics of the measurement record is that of a conditionally Poissonian counter. Below, we show how the spectral decomposition developed in this work enables us to solve the corresponding replica theory exactly, for every number of replicas, system size, and time, recovering these results for the complex Clifford group and extending them to the real and quaternionic Clifford groups.

\subsubsection{Complex Clifford group}

For uniformly random Clifford unitaries $C_1,\dots,C_t$, the measurement of the first qudit is equivalent to the measurement of a uniformly random Pauli string, and the state $\rho_t$ is proportional to the projector onto a stabilizer code of dimension $q^{R_t}$, with $R_t$ the rank of the state, whose entropy is $R_t\ln q$. The replica partition functions are then
\be\label{eq:Zk}
Z_k(T;t)\coloneqq\EE\sum_{m_1,\dots,m_t}\tr\left[R(T)^\dagger\check\rho_t^{\otimes k}\right]=\left\langle p^{k-1}\,q^{-iR_t}\right\rangle\eqqcolon Z_k(i;t),\qquad i=\dist(T,\Delta),
\ee
where the second equality follows by mapping $\rho_t$ via a Clifford unitary to $\ket{0}\!\bra{0}^{\otimes(n-R_t)}\otimes(\id/q)^{\otimes R_t}$, since $\tr\left[R(T)^\dagger\rho_t^{\otimes k}\right]$ contributes $1$ for each pure qudit and $q^{-k}\tr r(T)=q^{-\dist(T,\Delta)}$ for each maximally mixed one. Thus $Z_k$ depends on $T$ only through the distance, a replica counterpart of the flat spectrum of stabilizer states. The Born-rule averages $\langle\tr\rho_t^{\,i+1}\rangle$ are formally recovered at $k=1$, and $Z_k(0;t)=\EE\sum_{m_1,\dots,m_t}p^k$ is again the collision probability of the measurement record.

\begin{proposition}[Replica theory of monitored Clifford circuits]\label{prp:purification}
For uniformly random Clifford unitaries and every $k\ge1$ and $n\ge1$, the replica partition functions~\cref{eq:Zk} evolve as $Z_k(\cdot\,;t)=\mathcal{T}Z_k(\cdot\,;t-1)$, with the transfer matrix $\mathcal{T}=q\,G(d/q)\,\Wg(d)$, from $Z_k(T;0)=d^{-k}G_{T,\Delta}=d^{-i}$. On the sectors $j\le n$, which contain $Z_k(\cdot\,;t)$, the transfer matrix is an affine function of the adjacency matrix $A$ of the dual polar graph (\cref{eq:Phi}),
\be\label{eq:purif-rec}
\mathcal{T}=\frac{q^{1-k}}{d^2-1}\left[\left(d^2-q^{k-1}\right)\id+(q-1)\,d\,A\right],
\ee
with eigenvalues
\be
\Lambda_j=\frac{q\,g_j(d/q)}{g_j(d)}=\frac{q^{1-k}\,(d+q^{r-j})(d-q^j)}{d^2-1}=\frac{q^{1-k}}{d^2-1}\left(d^2-q^{k-1}+(q-1)\,d\,\theta_j\right).
\ee
Hence, for every $t\ge0$,
\be\label{eq:purif-sectors}
Z_k(T;t)=\frac{1}{d^k|\Sig|}\sum_{j=0}^{\min(n,r)}m_j\,\omega_j(i)\,g_j(d)\,\Lambda_j^{\,t}.
\ee
In the replica limit $k\to1$, this gives the death process of Ref.~\cite{MagniGerbinoTurkeshiDeLuca2026}: under the Born rule, the rank $R_t$ is a Markov chain with $R_0=n$ that, from $R_t=s$, decreases by one with probability $p_{\downarrow}(s)=d(q^s-q^{-s})/(d^2-1)$ and otherwise stays at $s$. In particular, $\langle\tr\rho_t^{\,{\alpha}}\rangle=\EE\left[q^{-({\alpha}-1)R_t}\right]$ for every real ${\alpha}\ge1$. Finally, in the scaling limit $n\to\infty$ with $x=t/d$ and $k$ fixed,
\be\label{eq:purif-scaling}
q^{(k-1)t}Z_k(T;t)\to\left[e^{(q-1)xA}\right]_{T,\Delta}&=\frac{1}{|\Sig|}\sum_{j=0}^{r}m_j\,\omega_j(i)\,e^{(q-1)x\theta_j}\\
&=\EE\left[q^{-iR(x)}e^{(q^{k-1}-1)\int_0^xq^{-R(u)}du}\right],
\ee
where $R(x)$, the continuum limit of $R_t$, is the pure-death process started at $+\infty$ with rates $\gamma_s=q^s-q^{-s}$.
\end{proposition}

\begin{proof}
We first solve the replica theory exactly.
Let $X_t=\EE\sum_{m_1,\dots,m_t}\check\rho_t^{\otimes k}$, so that $Z_k(T;t)=\tr\left[R(T)^\dagger X_t\right]$, with $X_0=d^{-k}R(\Delta)$ and $X_t=\EE_C\,\mathcal{M}(C^{\otimes k}X_{t-1}C^{\dagger\otimes k})$. In particular, $Z_k(T;0)=d^{-k}G_{T,\Delta}=d^{-i}$. Each time step has two parts. First, by \cref{eq:intro-wg}, the average over $C$ maps $X_{t-1}$ to $\sum_{T',T''}\Wg(d)_{T',T''}\,Z_k(T'';t-1)\,R(T')$. Second, the measurement acts on the replicas as $q$ times the removal of the qudit: since $\one\in T$, the vectors $(m\one_k,m\one_k)$ belong to every $T$, so $\ket{m}\!\bra{m}^{\otimes k}\,r(T)\,\ket{m}\!\bra{m}^{\otimes k}=\ket{m\one_k}\!\bra{m\one_k}$ and $\tr\left[R(T)^\dagger\mathcal{M}(R(T'))\right]=q\,G_{T,T'}(d/q)$. Together, $Z_k(\cdot\,;t)=\mathcal{T}Z_k(\cdot\,;t-1)$ with $\mathcal{T}=q\,G(d/q)\,\Wg(d)$. Since $G(d/q)$ and $\Wg(d)$ are diagonal in the same sectors $V_j$ and $\Wg(d)$ vanishes for $j>n$, on $V_j$ ($j\le n$) $\mathcal{T}$ acts as $q\,g_j(d/q)/g_j(d)$, whose products telescope to $\Lambda_j$. Because $Z_k(\cdot\,;0)=d^{-k}G(d)\,e_\Delta$ has no component on $j>n$, \cref{eq:Ej} gives \cref{eq:purif-sectors}. Moreover, $A$ acts as $\theta_j=\qi{r-j}-\qi{j}$ on $V_j$, and $(d+q^{r-j})(d-q^j)=d^2-q^{k-1}+(q-1)\,d\,\theta_j$, yielding \cref{eq:purif-rec} on $j\le n$. Finally, since $Z_k$ depends on $T$ only through $i$, using the intersection numbers $\intc_i=\qi{i}$ and $\intb_i=q^i\qi{r-i}$ of $D_r(q)$ (\cref{sec:dual_polar}), \cref{eq:purif-rec} with $z=q^{1-k}$ reads
\be\label{eq:purif-radial}
Z_k(i;t+1)=\frac{\left(zd^2-1\right)Z_k(i;t)+z\,d\,(q^i-1)\,Z_k(i-1;t)+d\,\left(1-zq^i\right)\,Z_k(i+1;t)}{d^2-1}.
\ee

We now take the replica limit $k\to 1$. Each measurement leaves $p$ unchanged if its outcome is deterministic and multiplies it by $q^{-1}$ otherwise, so $p^{k-1}=z^{N_t}$, with $N_t\le t$ the number of random outcomes. By \cref{eq:Zk}, $Z_k(i;t)=P_i(z;t)$, where $P_i(z;t)=\langle z^{N_t}q^{-iR_t}\rangle$ is a polynomial in $z$ independent of $k$. The continuation to $k=1$ is therefore unique, and equals $P_i(1;t)=\langle q^{-iR_t}\rangle$. For fixed $i$ and $t$, both sides of~\cref{eq:purif-radial} with $Z_k$ replaced by $P$ are polynomials in $z$ that coincide at the infinitely many points $z=q^{1-k}$ ($k\ge i+2$); hence they coincide for every $z$, and at $z=1$ give
\be
\langle q^{-iR_{t+1}}\rangle=\langle q^{-iR_t}\rangle+\frac{d\,(q^i-1)}{d^2-1}\left[\langle q^{-(i-1)R_t}\rangle-\langle q^{-(i+1)R_t}\rangle\right].
\ee
The Markov chain of the proposition obeys the same recursion, since $\EE\left[q^{-iR_{t+1}}\,|\,R_t=s\right]=q^{-is}+p_\downarrow(s)(q^i-1)q^{-is}$ and $p_\downarrow(s)\,q^{-is}=d\,[q^{-(i-1)s}-q^{-(i+1)s}]/(d^2-1)$, with the same initial condition $d^{-i}=q^{-in}$. Hence $\langle q^{-iR_t}\rangle=\EE\left[q^{-iR_t}\right]$ for all $i,t\ge0$, which determines the law of $R_t\in\{0,\dots,n\}$. 
Moreover, since the random Clifford unitaries $C_t$ are independent, identically distributed, and act transitively on stabilizer codes of a given rank, the conditional law of $R_{t+1}$ given the past depends only on $R_t$, so $R_t$ is a Markov chain.
Finally, $\tr\rho_t^{{\alpha}}=q^{-({\alpha}-1)R_t}$ follows from the flat spectrum of the stabilizer code.

Lastly, we recover the scaling limit. Let $t=\lfloor xd\rfloor$ with $n\ge r$. By \cref{eq:purif-rec}, $q^{k-1}\mathcal{T}=a_d\,\id+b_d\,A$, with $a_d=1-(q^{k-1}-1)/(d^2-1)$ and $b_d=(q-1)d/(d^2-1)$, so $q^{(k-1)t}\mathcal{T}^t\to e^{(q-1)xA}$. Together with $Z_k(\cdot\,;0)\to e_\Delta$, this gives the first two expressions in \cref{eq:purif-scaling}. Taking the same limit in \cref{eq:purif-radial}, the limit $F_k(i;x)$ obeys
\be
\partial_xF_k(i)=(q^i-1)\,F_k(i-1)+(q^{k-1}-q^i)\,F_k(i+1),\qquad F_k(i;0)=\delta_{i,0},
\ee
closed on $0\le i\le k-1$. For the death process $R(x)$ started at $R(0)=L$, with generator $(\mathcal{L}g)(s)=\gamma_s[g(s-1)-g(s)]$ and $\mu=q^{k-1}-1$, the Feynman-Kac formula shows that $\EE\left[q^{-iR(x)}e^{\mu\int_0^xq^{-R}}\right]$ obeys the same system with initial condition $q^{-iL}$, since $\mathcal{L}q^{-is}+\mu\,q^{-s}q^{-is}=(q^i-1)\,q^{-(i-1)s}+(q^{k-1}-q^i)\,q^{-(i+1)s}$. Letting $L\to\infty$ (valid because $\sum_s\gamma_s^{-1}<\infty$) yields the last expression by dominated convergence.
\end{proof}

The derivation relies only on the fact that a measured qudit acts on the replicas as $q$ times a removed one, making the transfer matrix an affine function of $A$, just as for the matrix-product states of \cref{sec:mps}. Physically, the sectors $j$ correspond to the levels of the stabilizer rank: at $k=1$, $\Lambda_j=1-p_\downarrow(j)$ is the probability that the rank stays at $j$, and in the scaling limit $(q-1)\theta_j=q^{k-1-j}-q^j$ becomes the rate $-\gamma_j$. In particular, the late-time decay rate $\gamma_1=q-q^{-1}$ of the entropy is the $k\to1$ continuation of the spectral gap $(q-1)(\theta_0-\theta_1)=q^{k-1}-q^{k-2}+q-1$ (note that at $k=1$ only the sector $j=0$ exists, so these values are analytic continuations rather than eigenvalues).

\subsubsection{Real and quaternionic Clifford groups}

The same analysis applies to the real and quaternionic Clifford groups of qubits (\cref{sec:real_quater}), with unitaries drawn from $\cC^{\mathbb R}_n$ or $\cC^{\mathbb H}_n$. In the quaternionic case, we take $n\ge2$ and measure a qubit other than the first so that the measurement commutes with $\Theta$. The state $\rho_t$ is then proportional to the projector onto a stabilizer code of dimension $2^{R_t}$ invariant under the antiunitary symmetry, which an element of the group maps to {$(\id/2)^{\otimes R_t}\otimes\ket{0}\!\bra{0}^{\otimes(n-R_t)}$}. Hence \cref{eq:Zk} holds for every $T\in\Sigma^{\mathbb R}_k$, with $R(T)$ replaced by $R^{\mathbb H}(T)$ in the quaternionic case. Because $\one\in T$ and the factor of $R^{\mathbb H}(T)$ on the measured qubit is $r(T)$, a measured qubit still acts on the replicas as twice a removed one. Consequently, for $\cC^{\mathbb R}_n$ the sector expansion \cref{eq:purif-sectors} holds with $|\Sigma^{\mathbb R}_k|$, $m^{\mathbb R}_j$, $\omega^{\mathbb R}_j(i)$, $g^{\mathbb R}_j(d)$, and $\Lambda^{\mathbb R}_j$ summed over $j\le\min(n,r)$, whereas for $\cC^{\mathbb H}_n$ the sign factors $s_T=(-1)^{\dist(T,\Delta)}$ in $E^{\mathbb H}_j=D_s E^{\mathbb R}_{r-j} D_s$ yield
{\be\label{eq:purif-sectors-quat}
Z^{\mathbb H}_k(T;t)=\frac{(-1)^i}{d^k|\Sigma^{\mathbb R}_k|}\sum_{j=0}^{\min(n-1,r)}m^{\mathbb H}_j\,\omega^{\mathbb R}_{r-j}(i)\,g^{\mathbb H}_j(d)\,\left(\Lambda^{\mathbb H}_j\right)^{\!t},
\ee}
with eigenvalues
\be\label{eq:lambda-real}
\Lambda^{\mathbb R}_j=2^{1-k}\,\frac{(d-2^j)(d+2^{k-j})}{(d-1)(d+2)},\qquad
\Lambda^{\mathbb H}_j=2^{1-k}\,\frac{(d-2^{j+1})(d+2^{k-1-j})}{(d+1)(d-2)}=\left.\Lambda^{\mathbb R}_{r-j}\right|_{d\to-d}.
\ee
For the real group, $\Lambda^{\mathbb R}_j=2^{1-k}\left[d^2+d-2^k+d\,\theta^{\mathbb R}_j\right]/[(d-1)(d+2)]$, so the transfer matrix is again an affine function of the adjacency matrix of $C_r(2)$. Using the intersection numbers of this non-bipartite graph from \cref{sec:real_quater}, \cref{eq:purif-radial} with $z=2^{1-k}$ is replaced by
\be\label{eq:purif-radial-real}
Z^{\mathbb R}_k(i;t+1)=\frac{\left(zd(d+2^i)-2\right)Z^{\mathbb R}_k(i;t)+z\,d\,(2^i-1)\,Z^{\mathbb R}_k(i-1;t)+d\,\left(2-z2^{i+1}\right)\,Z^{\mathbb R}_k(i+1;t)}{(d-1)(d+2)}.
\ee

As in the complex case, the death processes follow from counting the measured Pauli strings at fixed rank $R_t=s$. For the real group, the stabilizer group is a subspace $M\subseteq\F_2^{2n}$ of dimension $n-s$ that is totally singular for $Q^+$, and by Witt's theorem the measured string $P$ is a uniformly random non-zero singular vector. The outcome is deterministic if $P\in M$, random with unchanged rank if $P\notin M^\perp$, and decreases the rank by one if $P$ is a logical operator ($P\in M^\perp\setminus M$). Modulo the stabilizers, the logical operators form the $2s$-dimensional space $M^\perp/M$, on which $Q^+$ induces a hyperbolic quadratic form with $2^{2s-1}+2^{s-1}$ singular vectors (zero included). Each non-zero singular vector of $M^\perp/M$ lifts to $|M|=2^{n-s}$ singular strings, giving $2^{n-s}(2^{2s-1}+2^{s-1}-1)$ rank-lowering strings out of $2^{2n-1}+2^{n-1}-1$. For the quaternionic group, $Q^-$ replaces $Q^+$ and induces an elliptic form with $2^{2s-1}-2^{s-1}$ singular vectors. This gives
\be\label{eq:three-rates}
p^{\mathbb R}_\downarrow(s)=\frac{d\,\gamma^{\mathbb R}_s}{(d-1)(d+2)},\quad
p^{\mathbb H}_\downarrow(s)=\frac{d\,\gamma^{\mathbb H}_s}{(d+1)(d-2)},\qquad
\gamma^{\mathbb R}_s=2^s+1-2^{1-s},\quad\gamma^{\mathbb H}_s=2^s-1-2^{1-s},
\ee
which replace $p_\downarrow(s)$ and $\gamma_s=2^s-2^{-s}$ in the death process and its scaling limit.
Concretely, \cref{eq:purif-scaling} ($q=2$) becomes $2^{(k-1)t}Z^{\mathbb R}_k(T;t)\to\left[e^{xA^{\mathbb R}}\right]_{T,\Delta}$ and $2^{(k-1)t}Z^{\mathbb H}_k(T;t)\to(-1)^i\left[e^{-xA^{\mathbb R}}\right]_{T,\Delta}$, which are both given by the Feynman-Kac expectation with the respective rates $\gamma^{\mathbb R}_s$, $\gamma^{\mathbb H}_s$ and with the exponent prefactor $q^{k-1}-1$ replaced by $2^k-2$. 
For the real group, setting $z=1$ in \cref{eq:purif-radial-real} directly recovers the chain with $p^{\mathbb R}_\downarrow$. Continuing to $k=1$ at fixed $j$ gives $1-\Lambda^{\mathbb R}_j=p^{\mathbb R}_\downarrow(j)$ and $1-\Lambda^{\mathbb H}_j=p^{\mathbb H}_\downarrow(j+1)$. The shift by one reflects $\gamma^{\mathbb H}_1=0$: in the quaternionic case, the rank never decreases below one, so the state never purifies below a two-dimensional code.

\section{Conclusion and outlook}\label{sec:conclusion}
In this work, we derived the spectral decomposition of the Clifford-Weingarten calculus for an arbitrary number of copies $k$, number of qudits $n$, and prime local dimension $q$. By identifying the stochastic Lagrangian subspaces that label the Clifford commutant with the vertices of a dual polar graph, we showed that the Gram matrix belongs to the associated Bose-Mesner algebra and is diagonalized across $k$ orthogonal sectors. This yields closed-form expressions for the eigenvalues, multiplicities, and spherical functions (dual $q$-Krawtchouk polynomials), together with hook-diagram rules that directly parallel the Young-tableau calculus of the unitary group. Several consequences follow from this decomposition. First, it determines the exact rational form and leading-order asymptotics of the Clifford-Weingarten functions for all entries, including the off-diagonal terms at arbitrary distance, refining earlier estimates~\cite{BittelEtAl2025}. Second, the same dual-polar-graph construction extends to the real and quaternionic Clifford groups of qubits, providing the Clifford counterpart of Dyson's threefold symmetry classes ($\cU(d)$, $\cO(d)$, and $\USp(d)$)~\cite{Dyson1962}.

We then applied this spectral decomposition to three problems in quantum information and many-body physics that require arbitrary copy numbers. For $t$-doped Clifford circuits, the extreme Gram eigenvalues, the dual-polar distance, and the spectrum at $n=1$ bring the valid system size down to $n\ge k$, give uniform relative and $n$-independent diamond-norm $k$-design bounds for general discrete or continuous gates across all three Clifford groups, and fix the sharp frame-potential cutoff $t_\varepsilon=(1+o(1))\frac{k^2}{2h\log_q k}$ for continuous doping~\cite{HaferkampEtAl2023,LeoneOlivieroHammaEisertBittel2026}. For random matrix-product states with periodic boundary conditions, we obtained the exact moments characterizing anticoncentration across all six unitary and Clifford ensembles, extending open-boundary results~\cite{LamiDeNardisTurkeshi2025,MagniChristopoulosDeLucaTurkeshi2025,MagniHeinrichLeoneTurkeshi2026} to the full sector sum. For a global model of monitored Clifford circuits, we solved the replica theory of purification dynamics for any replica number, system size, and time, recasting recent stabilizer-rank results~\cite{MagniGerbinoTurkeshiDeLuca2026} into an exact replica framework and extending them to the real (orthogonal) and quaternionic (symplectic) Clifford ensembles alongside the corresponding Haar results~\cite{DeLucaLiuNahumZhou2023,Gerbino2026}.

Several open questions remain. First, the explicit spectral representation of the Clifford-Weingarten functions can be used to derive further analytical identities and bounds, for example on signed and unsigned sums of Weingarten entries arising in random-circuit averages. Second, it remains to understand how discrete antiunitary symmetries constrain the Clifford commutant for odd prime $q$, where the real and quaternionic constructions of qubits do not directly carry over. Finally, it would be interesting to clarify how the irreducible decomposition of $\cC_n^{\otimes k}$ studied in Refs.~\cite{MontealegreMoraGross2021,MontealegreMoraGross2022} relates to the sector decomposition of the commutant and the dual polar graph found here. We leave these questions, along with further applications to quantum information and many-body systems, for future work.
\begin{acknowledgments}
We thank D.~Gross, M.~Heinrich, and L.~Leone for insightful discussions, and F.~Gerbino and A.~De Luca for collaborations on related topics. B.M.\ and X.T.\ acknowledge support from the Deutsche Forschungsgemeinschaft (DFG, German Research Foundation) under Germany's Excellence Strategy, Cluster of Excellence \emph{Matter and Light for Quantum Computing} (ML4Q) EXC 2004/2--390534769, and the DFG Collaborative Research Center (CRC) 183 Project No.~277101999 (Project B01). X.T.\ further acknowledges support from the DFG Emmy Noether Programme (Project No.~560726973).
\end{acknowledgments}

\textbf{Code and data availability.}
The code and data for the numerical simulations will be made publicly available on Zenodo upon publication.

\textbf{AI statement.}
Claude Opus 5.5 (Anthropic) and Gemini Neon 4 (Google Antigravity) were used for literature search, optimization and documentation of the numerical codes, and supporting the editing of the manuscript. ChatGPT Astra 6 (OpenAI) pre-reviewed the technical correctness of all steps. The authors developed the original idea and results, wrote the draft and original codes, independently verified all derivations, and take full responsibility for the content of this work.

\appendix
\section{Proofs for doped Clifford circuits}\label{app:doped}

In this appendix we prove \cref{prp:doped-gap,prp:doped-threshold} for the complex Clifford group $\cC_n$, and show how the contraction and diamond-norm bounds extend to $\cC^{\mathbb R}_n$ and $\cC^{\mathbb H}_n$. Throughout, we fix $r=k-1$ and $n\ge k$. By \cref{thm:gram}, all eigenvalues of $G(d)$ and $G(d/q)$ are strictly positive and ordered as $g_0>g_1>\dots>g_r>0$. In particular, $\Wg(d)=G(d)^{-1}$ and the Gram matrix satisfies the two-sided bound
\be\label{eq:doped-extreme}
g_r(d)\,\id \preceq G(d) \preceq g_0(d)\,\id ,
\ee
with the analogous inequality at $d/q$. On operators we use the Hilbert-Schmidt inner product $\langle X,Y\rangle\coloneqq\tr(X^\dagger Y)$ and the norms of \cref{sec:doped}, working directly with $R(T)$ and its single-qudit factor $r(T)$. Throughout this appendix, $X\succeq Y$ denotes the positive semidefinite (L\"owner) order ($X-Y\succeq 0$) on Hermitian matrices and self-adjoint superoperators (with respect to the Hilbert-Schmidt inner product), distinct from the completely positive order used in \cref{sec:doped}, and $X\circ Y$ denotes the entrywise product of matrices. Finally, $c,C>0$ denote constants depending only on $q$ and $\mu$ (independent of $n,k,t$) whose values may change from line to line.

\subsection{Single-qudit reduction and contraction bound}\label{app:doped-gap}

We first express the $t$-doped circuit in the spanning set $\{R(T)\}$ and derive the contraction bound~\cref{eq:doped-gap}. As in \cref{thm:wg}, let $\mathsf{V}:\CC^{\Sig}\to\com_k(\cC_n)$ map $e_T\mapsto R(T)$, so that $\mathsf{V}^\dagger\mathsf{V}=G(d)$ and $\Phi_{\cC_n}^{(k)}=\mathsf{V}G(d)^{-1}\mathsf{V}^\dagger$. Denoting by $\mathsf{v}$ its single-qudit counterpart $e_T\mapsto r(T)$, we similarly have $\mathsf{v}^\dagger\mathsf{v}=G(q)$ and $\mathsf{v}^\dagger\phi_\mu\mathsf{v}=\widetilde{G}$. Because $R(T)=r(T)^{\otimes n}$ factorizes across qudits while $\Phi_\mu^{(k)}$ acts only on the first qudit, the overlap matrix factorizes entrywise as
\be\label{eq:doped-GK}
\mathsf{V}^\dagger\Phi_\mu^{(k)}\mathsf{V} = G_\mu \coloneqq G(d/q)\circ\widetilde{G},\qquad G(d) = G(d/q)\circ G(q) ,
\ee
where the second equality is the undoped case $\phi_\mu=\id$. Consequently, $M\mathsf{V}=\Phi_{\cC_n}^{(k)}\Phi_\mu^{(k)}\mathsf{V}=\mathsf{V}\mathcal{T}_\mu$ with transfer matrix $\mathcal{T}_\mu=G(d)^{-1}G_\mu$.

Since every $K^{\otimes k}$ commutes with all permutation operators $R(\sigma)$ ($\sigma\in\cS_k$), both $\Phi_\mu^{(k)}$ and its adjoint act as the identity on $\com_k(\cU(d))\subseteq\com_k(\cC_n)$. Therefore $M\Phi_{\cU(d)}^{(k)}=\Phi_{\cU(d)}^{(k)}M=\Phi_{\cU(d)}^{(k)}$, which implies $M^t-\Phi_{\cU(d)}^{(k)}=(M-\Phi_{\cU(d)}^{(k)})^t$ for $t\ge 1$ and shows that $M-\Phi_{\cU(d)}^{(k)}$ acts on the orthogonal complement $\com_k(\cC_n)\ominus\com_k(\cU(d))$. Because $\EE|\tr(U^\dagger U')|^{2k}=\Tr(\Phi_U^\dagger\Phi_{U'})$ for independent random unitaries $U,U'$, we have $F_t=\|M^t\|_2^2$ and hence $\mathcal{F}_t=\|M^t-\Phi_{\cU(d)}^{(k)}\|_2^2$. When $\mu$ is invariant under inversion ($K\mapsto K^\dagger$), $M$ is self-adjoint and $\mathcal{F}_t=\Tr(M-\Phi_{\cU(d)}^{(k)})^{2t}$ equals the sum of the $2t$-th powers of the eigenvalues of $\mathcal{T}_\mu$ outside the $k!$-dimensional Haar sector, proving \cref{eq:doped-fp-eig}. For Haar doping on a compact subgroup $H$, $\Phi_\mu^{(k)}$ and $\phi_\mu$ are orthogonal projectors, so that $M\succeq 0$, $\widetilde{G}\succeq 0$, and $\delta_T\ge 0$.

For the induced state ensemble, every spanning operator satisfies $\bra{0}^{\otimes k}R(T)\ket{0}^{\otimes k}=1$, and the uniform vector is the $j=0$ eigenvector of $G(d)$ with eigenvalue $g_0(d)$ (\cref{thm:gram}). Hence the stabilizer-state average is $\Psi_0\coloneqq\Phi_{\cC_n}^{(k)}(\ket{0}\!\bra{0}^{\otimes k})=g_0(d)^{-1}\sum_{T\in\Sig}R(T)$~\cite{GNW2021}, $\Psi_t=M^t\Psi_0$ for $t\ge 1$, and $\Phi_{\cU(d)}^{(k)}\Psi_0=\Psi_{\cU(d)}$. Setting $\delta\Psi_t\coloneqq\Psi_t-\Psi_{\cU(d)}=(M-\Phi_{\cU(d)}^{(k)})^t\delta\Psi_0$, the definition of $\mathcal{R}_t$ in \cref{sec:doped} directly gives
\be\label{eq:doped-Rt}
\mathcal{R}_t = d_{\mathrm{sym}}\|\delta\Psi_t\|_2^2,\qquad \mathcal{R}_0 = \frac{d_{\mathrm{sym}}|\Sig|}{g_0(d)} - 1 .
\ee

We now decouple the $n-1$ undoped qudits from the doped one using the Schur product theorem~\cite{HornJohnson2013}: if $X\succeq X'$ and $Y\succeq 0$, then $X\circ Y\succeq X'\circ Y$. Because $\phi_\mu$ is a contraction in Hilbert-Schmidt norm ($\|\phi_\mu\|_{2\to 2}\le 1$, so $|\langle A,\phi_\mu B\rangle|\le\|A\|_2\|B\|_2$), the $2\times 2$ block superoperator $\begin{pmatrix}\id&\phi_\mu\\\phi_\mu^\dagger&\id\end{pmatrix}$ is positive semidefinite, and so is its compression $\begin{pmatrix}G(q)&\widetilde{G}\\\widetilde{G}^\dagger&G(q)\end{pmatrix}$ by $\mathsf{v}$. Taking the entrywise product of this block matrix with $\begin{pmatrix}1&1\\1&1\end{pmatrix}\otimes G(d/q)\succeq g_r(d/q)\begin{pmatrix}1&1\\1&1\end{pmatrix}\otimes\id$ and using \cref{eq:doped-GK} together with the diagonals $\operatorname{diag}(G(q))=q^k\id$ and $\operatorname{diag}(\widetilde{G})=q^k D_\delta$, where $D_\delta\coloneqq\operatorname{diag}(\delta_T)$, we obtain
\be\label{eq:doped-schur}
\begin{pmatrix}G(d)&G_\mu\\G_\mu^\dagger&G(d)\end{pmatrix}
\succeq q^k g_r(d/q)\bigoplus_{T\in\Sig}\begin{pmatrix}1&\delta_T\\\bar\delta_T&1\end{pmatrix} .
\ee
For Haar doping on $H$, we also have $\widetilde{G}\succeq 0$, so applying the Schur product theorem directly to $g_r(d/q)\,\id\preceq G(d/q)\preceq g_0(d/q)\,\id$ yields the diagonal sandwich
\be\label{eq:doped-Zdiag}
q^k g_r(d/q)\,D_\delta \preceq G_\mu \preceq q^k g_0(d/q)\,D_\delta .
\ee

To prove \cref{eq:doped-gap}, assume $\Sig\neq\cS_k$ (otherwise $\com_k(\cC_n)=\com_k(\cU(d))$ and the bound is trivial with $\delta_*=0$). Take any two unit operators $\Omega=\mathsf{V}x$ and $\Omega'=\mathsf{V}y$ in $\com_k(\cC_n)\ominus\com_k(\cU(d))$, so that $x^\dagger G(d)x=y^\dagger G(d)y=1$ and $\langle\Omega,\Phi_\mu^{(k)}\Omega'\rangle=x^\dagger G_\mu y$. Evaluating the quadratic form of \cref{eq:doped-schur} on the vector $(x,-e^{i\vartheta}y)$, with the phase chosen so that $e^{i\vartheta}x^\dagger G_\mu y=|x^\dagger G_\mu y|$, yields
\bbb
2-2\big|\langle\Omega,\Phi_\mu^{(k)}\Omega'\rangle\big|
&\ge q^k g_r(d/q)\sum_{T\in\Sig}\big(|x_T|^2+|y_T|^2-2|\delta_T|\,|x_T|\,|y_T|\big)\\
&\ge q^k g_r(d/q)(1-\delta_*)\sum_{T\notin\cS_k}\big(|x_T|^2+|y_T|^2\big),
\eee
because the permutations ($\delta_T=1$) contribute $(|x_T|-|y_T|)^2\ge 0$. On the other hand, since $(\id-\Phi_{\cU(d)}^{(k)})R(\sigma)=0$ for every $\sigma\in\cS_k$, setting the $\cS_k$ entries of $x$ to zero defines a vector $x_{\mathrm{out}}$ that still reproduces $\Omega=(\id-\Phi_{\cU(d)}^{(k)})\mathsf{V}x_{\mathrm{out}}$. As $\id-\Phi_{\cU(d)}^{(k)}$ is an orthogonal projector, $1=\|\Omega\|_2^2\le\|\mathsf{V}x_{\mathrm{out}}\|_2^2=x_{\mathrm{out}}^\dagger G(d)x_{\mathrm{out}}\le g_0(d)\|x_{\mathrm{out}}\|_2^2$, and likewise $\|y_{\mathrm{out}}\|_2^2\ge g_0(d)^{-1}$. Substituting both bounds into the inequality above gives
\be\label{eq:doped-gamma-}
\big\|M-\Phi_{\cU(d)}^{(k)}\big\|_{2\to 2} = \sup_{\Omega,\Omega'}\big|\langle\Omega,\Phi_\mu^{(k)}\Omega'\rangle\big| \le 1-\gamma_-(1-\delta_*),\qquad
\gamma_- = \frac{q^k g_r(d/q)}{g_0(d)} = \prod_{l=0}^{k-2}\frac{d-q^{l+1}}{d+q^l} .
\ee
For $n\ge k$ and $0\le l\le k-2$, the exponents $m=n-l-1$ are distinct positive integers, so $\gamma_-\ge\prod_{m\ge 1}(1-q^{-m})/\prod_{m\ge 2}(1+q^{-m})>0$ uniformly in $n\ge k$. That $\delta_*<1$ whenever $\mu$ gives positive weight outside $\cC_1$ is proved in Appendix~\ref{app:doped-local}. Finally, because $\|M^t-\Phi_{\cU(d)}^{(k)}\|_{2\to 2}\le\varepsilon d^{-2k}$ implies a relative $\varepsilon$-approximate $k$-design~\cite{BrandaoHarrowHorodecki2016,LeoneOlivieroHammaEisertBittel2026}, \cref{eq:doped-gamma-} immediately gives $t=O(nk+\log\varepsilon^{-1})$ for $0<\varepsilon<1$.

The same derivation carries over to the real and quaternionic Clifford groups of qubits, with local $\cO(2)$ doping (acting on a qubit other than the first for $\cC^{\mathbb H}_n$, so that each gate commutes with $\Theta$). One replaces $\Sig$ by $\Sigma^{\mathbb R}_k$, $\cS_k$ by the $(2k-1)!!$ Brauer pairings of \cref{sec:OSp}, and $G(d)$ by $G^{\mathbb R}(d)$ or $G^{\mathbb H}(d)$ (\cref{thm:real,thm:quat}), giving $G_\mu^{\mathbb R/\mathbb H}=G^{\mathbb R/\mathbb H}(d/2)\circ\widetilde{G}$. To verify that $\max_{T\text{ non-pairing}}|\delta_T|<1$ whenever $\mu$ gives positive weight outside $\cC^{\mathbb R}_1$, recall from \cref{sec:real_quater} that every $T\in\Sigma^{\mathbb R}_k$ is mapped to a stochastic Lagrangian subspace $T^\Gamma\in\Sig$ by a partial transposition $\Gamma$. For any real gate $K\in\cO(2)$, $\Gamma$ commutes with conjugation by $K^{\otimes k}$ and preserves the Hilbert-Schmidt inner product, so $\delta_T(K)=\delta_{T^\Gamma}(K)$. Because $\Gamma$ maps pairings to permutations and non-pairings to non-permutations, the maximum over non-pairings is again bounded by \cref{eq:doped-sre} (attained by $T_4$ tensored with $\Delta$). Hence \cref{eq:doped-gamma-} holds with $\gamma_-$ replaced by $2^k g_r^{\mathbb R/\mathbb H}(d/2)/g_0^{\mathbb R/\mathbb H}(d)$ whenever $G^{\mathbb R/\mathbb H}(d/2)$ is positive definite, i.e., for $n\ge k$ ($\cC^{\mathbb R}_n$) and $n\ge k+1$ ($\cC^{\mathbb H}_n$).

\subsection{Additive diamond-norm bound}\label{app:doped-diamond}

Passing from $\|M^t-\Phi_{\cU(d)}^{(k)}\|_{2\to 2}$ to the diamond norm naively introduces a factor $d^k=q^{nk}$, which would make the required doping $t$ grow with $n$. To eliminate this $n$-dependence, we measure matrices on $\Sig$ in a norm weighted by the dual-polar distance $\dist(T,T')$. For any matrix $X$ indexed by $\Sig$ and any weight $\alpha\ge 1$, define
\be\label{eq:doped-alphanorm}
\|X\|_{[\alpha]} \coloneqq \max_{T\in\Sig}\sum_{T'\in\Sig}\alpha^{\dist(T,T')}|X_{T,T'}| ,
\ee
which is submultiplicative ($\|XY\|_{[\alpha]}\le\|X\|_{[\alpha]}\|Y\|_{[\alpha]}$) by the triangle inequality for $\dist$. Writing $G(d)=d^k(\id+N)$, where $N=\sum_{i=1}^r d^{-i}A_i$ collects the off-diagonal shells of the dual polar graph, the $q$-binomial identity~\cref{eq:qbinomial} gives the exact norm of $N$:
\be\label{eq:doped-eta}
\|N\|_{[\alpha]} = \sum_{i=1}^{r} k_i\left(\frac{\alpha}{d}\right)^i = \prod_{l=0}^{r-1}\left(1+q^l\frac{\alpha}{d}\right) - 1 \eqqcolon \eta(\alpha/d) .
\ee

We now expand $M^t-\Phi_{\cU(d)}^{(k)}$ in the spanning set $\{R(T)\}$. Let $P_{\cS}$ denote the diagonal projector onto the $\cS_k$ coordinates of $\CC^{\Sig}$. By the unitary Weingarten formula (\cref{eq:unitary-wg}), $\Phi_{\cU(d)}^{(k)}\mathsf{V}=\mathsf{V}Q$, where $Q\coloneqq\Wg^{\cU}(d)\,P_{\cS}G(d)$ is supported on the $\cS_k$ rows (viewing $\Wg^{\cU}(d)$ as zero outside $\cS_k\times\cS_k$). Then $(M-\Phi_{\cU(d)}^{(k)})\mathsf{V}=\mathsf{V}(\mathcal{T}_\mu-Q)$, and iterating $t$ times gives
\be\label{eq:doped-Bmu}
M^t-\Phi_{\cU(d)}^{(k)} = \mathsf{V}\,(\mathcal{T}_\mu-Q)^t\,G(d)^{-1}\,\mathsf{V}^\dagger .
\ee
Set $\eta_0\coloneqq\eta(q\alpha/d)\ge\eta(\alpha/d)$, and suppose $\eta_0<1$. Splitting $\mathcal{T}_\mu-Q=(D_\delta-P_{\cS})+[(\id+N)^{-1}(d^{-k}G_\mu)-D_\delta]-(Q-P_{\cS})$, we bound the three terms in $\|\cdot\|_{[\alpha]}$:
\begin{enumerate}[leftmargin=1.8em,itemsep=1pt,topsep=2pt]
\item The diagonal matrix $D_\delta-P_{\cS}$ vanishes on $\cS_k$ and has entries $\delta_T$ outside $\cS_k$, so $\|D_\delta-P_{\cS}\|_{[\alpha]}=\delta_*$.
\item Since $|\widetilde{G}_{T,T'}|\le\|r(T)\|_2\|r(T')\|_2=q^k$ by Cauchy-Schwarz, the off-diagonal entries of $d^{-k}G_\mu$ satisfy $|(d^{-k}G_\mu)_{T,T'}|\le(q/d)^{\dist(T,T')}$, whence $\|d^{-k}G_\mu-D_\delta\|_{[\alpha]}\le\eta_0$ and $\|d^{-k}G_\mu\|_{[\alpha]}\le 1+\eta_0$. Using the Neumann series $\|(\id+N)^{-1}-\id\|_{[\alpha]}\le\eta_0/(1-\eta_0)$ gives $\|(\id+N)^{-1}(d^{-k}G_\mu)-D_\delta\|_{[\alpha]}\le\frac{\eta_0(1+\eta_0)}{1-\eta_0}+\eta_0=\frac{2\eta_0}{1-\eta_0}$.
\item Restricting $G(d)=d^k(\id+N)$ to $\cS_k\times\cS_k$ gives $Q-P_{\cS}=(P_{\cS}+P_{\cS}NP_{\cS})^{-1}P_{\cS}N(\id-P_{\cS})$, with the inverse taken on $\operatorname{im}P_{\cS}$. Because deleting rows and columns only decreases row sums, its Neumann series obeys $\|Q-P_{\cS}\|_{[\alpha]}\le\frac{\eta_0}{1-\eta_0}$.
\end{enumerate}
Summing the three estimates yields $\|\mathcal{T}_\mu-Q\|_{[\alpha]}\le\delta_*+\frac{3\eta_0}{1-\eta_0}$. Let $\Delta_\mu<1$ denote the $k$-independent upper bound on $\delta_*$ on the right-hand side of \cref{eq:doped-deltastar}. Choosing $\alpha=\xi d/q^k$ with a constant $0<\xi<1$ small enough that $3\eta_0/(1-\eta_0)\le(1-\Delta_\mu)/2$ whenever $\alpha\ge 1$ (using $\eta_0\le e^{\xi/(q-1)}-1$), we obtain $\|\mathcal{T}_\mu-Q\|_{[\alpha]}\le 1-c$ with $c=(1-\Delta_\mu)/2>0$.

Finally, we convert \cref{eq:doped-Bmu} to the diamond norm. For each $T\in\Sig$, let $L\coloneqq\{x:(x,0)\in T\}$ and $B\coloneqq\{y:(0,y)\in T\}$, and let $\pi_L$ be the projection onto the ket coordinates. Since $T=T^\perp$, we have $(\pi_L T)^\perp=L$, so rank-nullity gives $k-\dim L=\dim\pi_L T=k-\dim B$, hence $\dim B=\dim L\eqqcolon d_0(T)$. The subspace $T$ pairs the cosets of $L$ in $\pi_L T$ bijectively with the cosets of $B$ in the bra projection; after independent row and column permutations, $r(T)$ therefore consists of $q^{k-2d_0(T)}$ all-ones blocks of size $q^{d_0(T)}\times q^{d_0(T)}$ (together with zero rows and columns), each having a single non-zero singular value $q^{d_0(T)}$. Taking the $n$-th tensor power yields the trace and operator spectral norms $\|R(T)\|_1=d^{k-d_0(T)}$ and $\|R(T)\|_\infty=d^{d_0(T)}$. Moreover, $d_0(T)-d_0(T')\le\dim T-\dim(T\cap T')=\dist(T,T')$, so $|d_0(T)-d_0(T')|\le\dist(T,T')$. Every rank-one superoperator $O\mapsto R(T)\tr[R(T')^\dagger O]$ thus has diamond norm at most $\|R(T)\|_1\|R(T')\|_\infty=d^{k-d_0(T)+d_0(T')}\le d^{k+\dist(T,T')}$. Writing $W\coloneqq(\mathcal{T}_\mu-Q)^t G(d)^{-1}$ in \cref{eq:doped-Bmu}, the triangle inequality gives (for $d/\alpha=q^k/\xi\ge 1$)
\be\label{eq:doped-diamond}
\big\|M^t-\Phi_{\cU(d)}^{(k)}\big\|_\diamond
&\le d^k\sum_{T,T'\in\Sig}|W_{T,T'}|\,d^{\dist(T,T')}
\le d^k|\Sig|\left(\frac{d}{\alpha}\right)^r\|W\|_{[\alpha]}\\
&\le |\Sig|\left(\frac{d}{\alpha}\right)^r\frac{(1-c)^t}{1-\eta_0} ,
\ee
where we used submultiplicativity and $\|G(d)^{-1}\|_{[\alpha]}\le d^{-k}/(1-\eta_0)$. Whenever $\alpha=\xi d/q^k\ge 1$, the prefactor $|\Sig|(q^k/\xi)^r/(1-\eta_0)=e^{O(k^2)}$ is completely independent of $n$. In the remaining finite window $\alpha<1$ (i.e., $n\le k+O(1)$), the direct bound $\|M^t-\Phi_{\cU(d)}^{(k)}\|_\diamond\le d^k\|M^t-\Phi_{\cU(d)}^{(k)}\|_{2\to 2}\le d^k b^t$ already carries a prefactor $d^k=e^{O(k^2)}$. In both regimes, $t=O(k^2+\log\varepsilon^{-1})$ suffices, completing the proof of \cref{prp:doped-gap}. For $\cC^{\mathbb R}_n$ and $\cC^{\mathbb H}_n$, the absolute Gram entries coincide with $G^{\mathbb R}$, so $\eta(x)$ is replaced by $\eta_{\mathbb R}(x)=\prod_{l=0}^{k-2}(1+2^{l+1}x)-1$ (with $\eta_{\mathbb R}(2\alpha/d)\le e^{2\xi}-1$ for $\alpha=\xi d/2^k$), while the unitary factors $Y_1^{h_T}$ in \cref{eq:RH} preserve all singular values; replacing permutations by Brauer pairings yields the same $O(k^2+\log\varepsilon^{-1})$ diamond-norm upper bound.

\subsection{Local overlaps}\label{app:doped-local}

Here we prove the single-qudit estimates needed for \cref{prp:doped-gap,prp:doped-threshold}, namely the uniform bound $\delta_*<1$ (with its exact qubit form~\cref{eq:doped-sre}), the lower bound on the average $\bar\delta$, and the decay $\delta_T\le\rho_k$ for non-exceptional labels. We first recall two basic properties of a subspace $T\in\Sig$ and its single-qudit operator $r(T)=\sum_{(x,y)\in T}\ket{x}\!\bra{y}$.

First, recall that a subset $I\subseteq\{1,\dots,2k\}$ of size $k$ is an \emph{information set} of $T$ if the projection $T\to\F_q^I$ is a bijection. Because $T$ is maximal $\beta$-isotropic, if $I$ is an information set of $T$, so is its complement $I^c$: in coordinates $(I,I^c)$, $T$ has a generator matrix $(\id_k\ \ \mathsf{A})$, and if $s_I,s_{I^c}$ are the diagonal $\pm 1$ sign matrices of $\beta$ on $I$ and $I^c$, $\beta$-isotropy reads $s_I+\mathsf{A}\,s_{I^c}\,\mathsf{A}^\top=0$, forcing $\mathsf{A}$ to be invertible. As an immediate consequence, $|\bra{\psi}^{\otimes k}R(T)\ket{\psi}^{\otimes k}|\le 1$ for every $n$-qudit unit vector $\ket{\psi}=\sum_{\bm{x}\in\F_q^n}\psi_{\bm{x}}\ket{\bm{x}}$: splitting the $2k$ copies into $I$ and $I^c$ in \cref{eq:R-def}, both tuples of $k$ strings $(\bm{z}_a)_{a\in I}$ and $(\bm{z}_a)_{a\in I^c}$ run once over all of $(\F_q^n)^k$, so Cauchy-Schwarz bounds the sum by $\|\psi\|^{2k}=1$.

Second, let $X,Z$ be the single-qudit Weyl (shift and clock) operators, with $X\ket{s}=\ket{s+1}$ and $Z\ket{s}=e^{2\pi i s/q}\ket{s}$, which are orthogonal under $q^{-1}\tr(P^\dagger P')$. For any $k$-qudit Weyl-Pauli operators $P_L=X^{u_L}Z^{u'_L}$ and $P_R=X^{u_R}Z^{u'_R}$ ($u_L,u_R,u'_L,u'_R\in\F_q^k$), a direct trace evaluation gives
\be\label{eq:doped-pauli-sel}
q^{-k}\tr\!\left[r(T)^\dagger P_L\,r(T)\,P_R^\dagger\right] = \begin{cases} 1 & \text{if }(u_L,u_R)\in T\text{ and }(u'_L,u'_R)\in T , \\ 0 & \text{otherwise.} \end{cases}
\ee
Indeed, $P_L\ket{x}\!\bra{y}P_R^\dagger=e^{\frac{2\pi i}{q}(u'_L\cdot x-u'_R\cdot y)}\ket{x+u_L}\!\bra{y+u_R}$; matching the diagonal trace forces $(u_L,u_R)\in T$, and summing $e^{\frac{2\pi i}{q}\beta((x,y),(u'_L,u'_R))}$ over $(x,y)\in T$ yields $q^k$ if and only if $(u'_L,u'_R)\in T^\perp=T$. In particular, $W_L r(T) W_R^\dagger = r(T)$ whenever $W_L=X^{a_0 v_L}Z^{b_0 v_L}$ and $W_R=X^{a_0 v_R}Z^{b_0 v_R}$ for any $v=(v_L,v_R)\in T$ and $a_0,b_0\in\F_q$.

\emph{1. Uniform bound $\delta_*<1$ and exact qubit values.} Following the minimal-support argument for stabilizer symmetries~\cite{vandenNestDehaeneDeMoor2005,ChenEtAl2008}, fix $T\notin\cS_k$. Because $\beta(v,\one)=0$, $T$ contains no words of weight $1$, and any weight-$2$ word $v\in T$ must pair one ket and one bra coordinate with equal entries (by $\beta(v,\one)=0$ and $\qf(v)=0$). By $\beta$-orthogonality, distinct supports of weight-$2$ words are disjoint, so $T$ splits into disjoint ket-bra pairs plus a non-zero subspace $T'$ containing no words of weight $1$ or $2$. Pick a vector $v=(v_L,v_R)\in T'$ of minimal weight $w\ge 3$ and support $S$; every word of $T$ supported in $S$ is a scalar multiple of $v$.

For a single-qudit unitary $K$ and a single-qudit Pauli $P$, expand $K^\dagger PK=\sum_{P'}c_{P,P'}(K)P'$ and set $\|c_P(K)\|_w\coloneqq(\sum_{P'}|c_{P,P'}(K)|^w)^{1/w}$. Define $a(K)\coloneqq\min_{P\neq\id}\|c_P(K)\|_3\le 1$; because $\|c_P(K)\|_2=1$, we have $a(K)=1$ if and only if $K\in\cC_1$ up to a phase. Since $q$ is prime and $v_i\neq 0$ on $S$, we can choose $a_0,b_0\in\F_q$ so that one single-site factor $P_i=X^{a_0 v_i}Z^{b_0 v_i}$ of the symmetry $(W_L,W_R)$ built from $v$ attains the minimum $a(K)$. Writing $r_K\coloneqq K^{\otimes k}r(T)K^{\dagger\otimes k}$, let us compare the normalized inner product $q^{-k}\langle r_K, W_L r_K W_R^\dagger\rangle$ in two ways. On the one hand, expanding $r_K=\delta_T(K)\,r(T)+r_\perp$ with $\langle r(T),r_\perp\rangle=0$, where $\delta_T(K)\coloneqq q^{-k}\langle r(T),r_K\rangle$, the Hilbert-Schmidt unitary $X\mapsto W_L X W_R^\dagger$ fixes $r(T)$ and preserves its orthogonal complement $r(T)^\perp$, giving
\bbb
q^{-k}\big|\langle r_K, W_L r_K W_R^\dagger\rangle\big| \ge |\delta_T(K)|^2 - \big(1-|\delta_T(K)|^2\big) = 2|\delta_T(K)|^2 - 1 .
\eee
On the other hand, by cyclicity of the trace,
\bbb
q^{-k}\langle r_K, W_L r_K W_R^\dagger\rangle = q^{-k}\tr\!\left[r(T)^\dagger\big(K^{\dagger\otimes k}W_L K^{\otimes k}\big)\,r(T)\,\big(K^{\dagger\otimes k}W_R^\dagger K^{\otimes k}\big)\right] .
\eee
Expanding $K^\dagger P_i K$ on the ket sites of $S$ and $(K^\dagger P_i K)^\dagger$ on the bra sites of $S$, the selection rule~\cref{eq:doped-pauli-sel} leaves only the $q^2$ terms with labels $(\alpha v,\alpha' v)$ ($\alpha,\alpha'\in\F_q$), which run once over all single-qudit Paulis on each site of $S$. By H\"older's inequality with $w$ equal exponents, the modulus is at most $\prod_{i\in S}\|c_{P_i}(K)\|_w\le a(K)$ (since $\|c_P(K)\|_w\le\|c_P(K)\|_3\le\|c_P(K)\|_2=1$ for $w\ge 3$). Combining both bounds yields $|\delta_T(K)|\le\sqrt{(1+a(K))/2}$, and integrating over $K\sim\mu$ gives
\be\label{eq:doped-deltastar}
\delta_* \le \int\sqrt{\frac{1+a(K)}{2}}\,d\mu(K) < 1 ,
\ee
uniformly in $k$ whenever $\mu$ assigns positive weight outside $\cC_1$.

For qubits ($q=2$, $k\ge 4$), $r(T)$ is real and a direct index contraction shows that $\delta_T(K)=\bra{J_K}^{\otimes k}R(T)^\dagger\ket{J_K}^{\otimes k}$, where $R(T)$ acts on $n=2$ qubits and $\ket{J_K}\coloneqq(K\otimes\id)(\ket{00}+\ket{11})/\sqrt{2}$ is the normalized Choi state of $K$. Appending $k-1$ ancillas in $\ket{0}$ to enter the stable range leaves both sides unchanged, so Lemma~59 of Ref.~\cite{BittelEtAl2025} and Theorem~2 of Ref.~\cite{BittelLeone2026} bound $|\delta_T(K)|$ by the fourth Pauli moment of $\ket{J_K}$, which equals $2^{-M_2(K)}=\frac{1}{4}\big(1+\sum_{P,P'\in\{X,Y,Z\}}O_{P,P'}(K)^4\big)$ with $O_{P,P'}(K)=\frac{1}{2}\tr(PKP'K^\dagger)$. This upper bound is attained by $T_4$ (\cref{eq:T4}) tensored with the identity on the remaining $k-4$ copies, proving \cref{eq:doped-sre} and giving $3/4$ ($\mathrm{T}$ gate), $7/8$ (uniform diagonal phases), and $7/10$ (Haar $\cU(2)$).

\emph{2. Mean lower bound via $g_1(q)$ at $n=1$.} For Haar doping on $H$ with projective image $\bar H=H/(H\cap\{e^{i\theta}\id_q\})$, the mean overlap is $\bar\delta=|\Sig|^{-1}\sum_T\delta_T=q^{-k}|\Sig|^{-1}\Tr(\phi_\mu\,\mathsf{v}\mathsf{v}^\dagger)$. At $n=1$, \cref{thm:gram} shows that $G(q)=\mathsf{v}^\dagger\mathsf{v}$ has only two non-zero eigenvalues, $g_0(q)>g_1(q)>0$, so that $\mathsf{v}\mathsf{v}^\dagger\succeq g_1(q)\,\Phi_{\cC_1}^{(k)}$. Using $\phi_\mu\succeq 0$ and keeping only the identity class $U=\id$ in the average over $\cC_1$ gives
\be\label{eq:doped-mean}
\bar\delta &\ge \frac{g_1(q)}{q^k|\Sig|}\,\Tr\!\big(\phi_\mu\,\Phi_{\cC_1}^{(k)}\big)
= \frac{g_1(q)}{q^k|\Sig|}\,\EE_{U\in\cC_1}\int_H|\tr(U^\dagger K)|^{2k}\,dK\\
&\ge c\int_H\left|\frac{\tr K}{q}\right|^{2k}dK \ge c\,k^{-h/2} .
\ee
Here \cref{eq:gj} directly gives the exact ratio $g_1(q)/(q^k|\Sig|)=(q^2-1)/[q^2(1+q^{k-3})(1+q^{k-2})]\ge c\,q^{-2k}$ (canceling the factor $q^{2k}$ in $|\tr K|^{2k}$), and in the last step the ball of radius $k^{-1/2}$ around the identity in $\bar H$ carries Haar measure at least $c\,k^{-h/2}$ with $|\tr K/q|\ge 1-C/k$ throughout. For $h=0$, the identity class is an atom of weight $1/|\bar H|$ and $\bar\delta\ge c$.

\emph{3. Exceptional labels and typical decay.} Let $h>0$ and set $\ell\coloneqq\lfloor k/(\ln k)^3\rfloor$. For each $T\in\Sig$, let $T_\ell$ be the span of all words in $T$ of weight at most $\ell$, and let $\nu_T\coloneqq k-\dim T_\ell$ measure how many basis directions require high weight. We call $T$ \emph{exceptional} if $\nu_T<k/(\ln k)^2$ (all permutations are exceptional, as they are spanned by weight-$2$ words). Because an exceptional $T$ is specified by at most $k$ vectors of weight $\le\ell$ (chosen from at most $(2qk)^{\ell+1}$ possibilities) together with $\nu_T<k/(\ln k)^2$ further vectors in $\F_q^{2k}$, the total number $E$ of exceptional labels obeys
\be\label{eq:doped-E}
E \le (2qk)^{k(\ell+1)}\,q^{2k(k/(\ln k)^2+1)} = \exp\!\big[O\big(k^2/(\ln k)^2\big)\big] .
\ee
We now show that every \emph{non-exceptional} label ($\nu_T\ge k/(\ln k)^2$) exhibits the typical decay
\be\label{eq:doped-rho}
\delta_T \le \rho_k \coloneqq C\,k^{-h/2}(\ln k)^{4h} .
\ee
Equip the identity component of $\bar H$ locally with a bi-invariant Riemannian metric, and let $\phi_\tau$ be the average of $K^{\otimes k}\bullet K^{\dagger\otimes k}$ over the symmetric ball of radius $\tau\coloneqq c\ell/k\sim c/(\ln k)^3$ around the identity (taking $k$ large enough that $\ell\ge 2$). Then $\phi_\tau$ is self-adjoint, fixes all $H$-invariant operators, and leaves their orthogonal complement invariant, so that $\phi_\mu\preceq\phi_\tau^2$. Since $\phi_\tau^2$ corresponds to the product of two independent gates from this ball, its law is supported within radius $2\tau$ and has Haar density at most $C\tau^{-h}$.

For any $K$ at distance $z\le 2\tau$ from the identity, expand $K=\sum_P a_P P$ (modulo a global phase) in the single-qudit Weyl-Pauli basis $\{X^a Z^b\}$, with $\sum_P|a_P|^2=1$. For constants $c_0,C_0>0$ depending only on $q$ and $H$, one has $|a_\id|\le e^{-c_0 z^2}$, $\sum_{P\neq\id}|a_P|\le C_0 z$, and $|a_P|\le|a_\id|$ once $c$ is small enough. Substituting this expansion into $q^{-k}\tr[r(T)^\dagger K^{\otimes k}r(T)K^{\dagger\otimes k}]$, the selection rule~\cref{eq:doped-pauli-sel} restricts the sum to pairs of $2k$-qudit labels $(u,u')\in T\times T$, each carrying unit weight:
\begin{itemize}[leftmargin=1.5em,itemsep=1pt,topsep=2pt]
\item \emph{Terms with $u\notin T_\ell$ or $u'\notin T_\ell$} are non-identity on $j>\ell$ sites, so their moduli sum to at most $\sum_{j>\ell}\binom{2k}{j}(2C_0\tau)^j\le\sum_{j>\ell}(4eC_0 c)^j\le 2^{-\ell}$ for $4eC_0 c\le 1/2$.
\item \emph{Terms with $u,u'\in T_\ell$:} pick an information set $I$ of $T$, so $I^c$ is also an information set. Because $T_\ell\subseteq T$, there exist disjoint information sets $I_1\subseteq I$ and $I_2\subseteq I^c$ of $T_\ell$, each of size $k-\nu_T$. On the remaining $2\nu_T$ sites, each factor has modulus at most $|a_\id|$, contributing at most $|a_\id|^{2\nu_T}\le e^{-2c_0\nu_T z^2}$. On $I_1$ and $I_2$, as $(u,u')$ runs over $T_\ell\times T_\ell$, the labels on $I_1$ and on $I_2$ each run once over all Pauli strings on $k-\nu_T$ qudits, so Cauchy-Schwarz bounds the remaining sum by $\prod_{i\in I_1}(\sum_P|a_P|^2)^{1/2}\prod_{i\in I_2}(\sum_P|a_P|^2)^{1/2}=1$.
\end{itemize}
Integrating against the density of $\phi_\tau^2$ over $z\le 2\tau$ gives $\delta_T\le C\tau^{-h}\int_0^{2\tau}z^{h-1}e^{-2c_0\nu_T z^2}\,dz+2^{-\ell}\le C(\tau\sqrt{\nu_T})^{-h}+2^{-\ell}$, which implies \cref{eq:doped-rho} for every $\nu_T\ge k/(\ln k)^2$.

\subsection{Frame-potential threshold}\label{app:doped-threshold}

We now prove \cref{prp:doped-threshold} for Haar doping on $H$ ($H\not\subseteq\cC_1$), combining the bounds of Appendices~\ref{app:doped-gap} and~\ref{app:doped-local}. In this setting, $M\succeq 0$ is self-adjoint, $\delta_T\ge 0$, and $\delta_T=1$ if and only if $T\in\cS_k$.

\emph{Spectral comparison.} The transfer matrix $\mathcal{T}_\mu=G(d)^{-1}G_\mu$ is similar to the Hermitian matrix $G(d)^{-1/2}G_\mu G(d)^{-1/2}$. Conjugating \cref{eq:doped-Zdiag} by $G(d)^{-1/2}$ preserves the positive semidefinite order, and applying Ostrowski's theorem~\cite{HornJohnson2013} together with \cref{eq:doped-extreme} bounds every sorted eigenvalue $\lambda_i$ of $\mathcal{T}_\mu$ outside the Haar sector by the corresponding sorted overlap $\delta_{(i)}$:
\be\label{eq:doped-gamma+}
\gamma_-\,\delta_{(i)} \le \lambda_i \le \gamma_+\,\delta_{(i)},\qquad
\gamma_+ \coloneqq \frac{q^k g_0(d/q)}{g_r(d)} = \prod_{l=0}^{k-2}\frac{d+q^{l+1}}{d-q^l} \le \frac{\prod_{m\ge 1}(1+q^{-m})}{\prod_{m\ge 2}(1-q^{-m})} .
\ee
Since the top $k!$ eigenvalues and overlaps are all equal to $1$, substituting \cref{eq:doped-gamma+} into \cref{eq:doped-fp-eig} proves \cref{eq:doped-compare}.

\emph{Lower bound (unitaries and states).} Assuming $k\ge 4$ (so $\Sig\neq\cS_k$), the average of $\delta_T$ over the $|\Sig|-k!$ non-permutation labels is $(|\Sig|\bar\delta-k!)/(|\Sig|-k!)\ge\bar\delta-k!/|\Sig|$, where $k!/|\Sig|=e^{-\Omega(k^2)}$ is negligible compared to \cref{eq:doped-mean}. Applying Jensen's inequality to \cref{eq:doped-compare} therefore gives $\mathcal{F}_t\ge(|\Sig|-k!)\big(\gamma_-(\bar\delta-k!/|\Sig|)\big)^{2t}$. For states, \cref{eq:doped-Rt} reads $\mathcal{R}_t=d_{\mathrm{sym}}\langle\delta\Psi_0,(M-\Phi_{\cU(d)}^{(k)})^{2t}\delta\Psi_0\rangle$, so Jensen's inequality for the spectral measure of $M-\Phi_{\cU(d)}^{(k)}\succeq 0$ gives
\be\label{eq:doped-sandwich-state}
\mathcal{R}_0\left(\frac{d_{\mathrm{sym}}\langle\Psi_0,M\Psi_0\rangle-1}{\mathcal{R}_0}\right)^{2t} \le \mathcal{R}_t \le \mathcal{R}_0\,b^{2t} ,
\ee
where we used $\langle\delta\Psi_0,M\delta\Psi_0\rangle=\langle\Psi_0,M\Psi_0\rangle-d_{\mathrm{sym}}^{-1}$ and \cref{prp:doped-gap} for the upper bound. Since $\Psi_0=g_0(d)^{-1}\sum_{T\in\Sig}R(T)$, \cref{eq:doped-Zdiag} yields $d_{\mathrm{sym}}\langle\Psi_0,M\Psi_0\rangle=d_{\mathrm{sym}}g_0(d)^{-2}\sum_{T,T'}(G_\mu)_{T,T'}\ge\gamma_-(\mathcal{R}_0+1)\bar\delta$ (with $\mathcal{R}_0^{-1}=e^{-\Omega(k^2)}$ again negligible compared to $\bar\delta$). Uniformly in $n\ge k$, both $\ln(|\Sig|-k!)$ and $\ln\mathcal{R}_0$ equal $\frac{1}{2}k^2\ln q-O(k\ln k)$ (since $d^k/k!\le d_{\mathrm{sym}}\le d^k$ and $g_0(d)\le C d^k$). Combining with \cref{eq:doped-mean} shows that both $\mathcal{F}_t$ and $\mathcal{R}_t$ are at least $\exp[\frac{1}{2}k^2\ln q-O(k\ln k)](ck^{-h/2})^{2t}$, establishing the lower bound in \cref{eq:doped-threshold} (and $t_\varepsilon=\Omega(k^2)$ when $h=0$, matching \cref{prp:doped-gap}).

\emph{Upper bound for unitaries.} Let $h>0$ and fix any $\eta>0$. By \cref{eq:doped-rho,eq:doped-gamma+}, at most $E$ eigenvalues of $\mathcal{T}_\mu$ outside the Haar sector exceed $\gamma_+\rho_k$, and every one of them is at most $b$ by \cref{prp:doped-gap}. Summing \cref{eq:doped-fp-eig} over the typical and exceptional eigenvalues yields
\be\label{eq:doped-Ft-upper}
\mathcal{F}_t \le |\Sig|\,(\gamma_+\rho_k)^{2t} + E\,b^{2t} .
\ee
At $t=\lceil(1+\eta)\frac{k^2\ln q}{2h\ln k}\rceil$, the first term vanishes as $k\to\infty$ because $-\ln(\gamma_+\rho_k)=\frac{h}{2}\ln k\,(1-o(1))$, and the second vanishes because $\ln E=O(k^2/\ln^2 k)$ is dominated by $t\ln(1/b)=\Theta(k^2/\ln k)$.

\emph{Upper bound for states.} Unlike $\mathcal{F}_t$, the state excess $\mathcal{R}_t=d_{\mathrm{sym}}\|\delta\Psi_t\|_2^2$ tracks a single trajectory $\delta\Psi_{j+1}=M\delta\Psi_j$. The idea is that $\delta\Psi_j$ has uniformly bounded coordinates in the spanning set at every step $j$, so its weight on the $E$ exceptional subspaces remains tiny; hence it contracts rapidly at the typical rate $\gamma_+\rho_k$ down to a residual of order $\sqrt{E}$, which the remaining $t-j$ steps erase at the contraction rate $b$.

Formally, let $P_{\mathrm{typ}}$ be the orthogonal projector in operator space onto $\Span\{R(T):T\text{ not exceptional}\}$. For any unit operators $\Omega=\mathsf{V}x$ and $\Omega'=\mathsf{V}y$ in $\operatorname{im}P_{\mathrm{typ}}$, \cref{eq:doped-extreme} gives $\|x\|_2,\|y\|_2\le g_r(d)^{-1/2}$, while \cref{eq:doped-Zdiag,eq:doped-rho} give $|x^\dagger G_\mu y|\le q^k g_0(d/q)\rho_k\|x\|_2\|y\|_2$, whence $\|P_{\mathrm{typ}}MP_{\mathrm{typ}}\|_{2\to 2}\le\gamma_+\rho_k$. Expanding $\delta\Psi_j=\mathsf{V}x_j$, both $\Psi_j$ and $\Psi_{\cU(d)}$ are mixtures of pure tensor powers, so $|\tr[R(T)^\dagger\delta\Psi_j]|\le 2$ for every $T$ by Appendix~\ref{app:doped-local}. Since $\eta(1/d)\le\exp[1/(q(q-1))]-1<1$ for $n\ge k$, the Neumann series at $\alpha=1$ gives $\|d^k G(d)^{-1}\|_{[1]}\le[1-\eta(1/d)]^{-1}\le C$ (Appendix~\ref{app:doped-diamond}), so the coefficients $x_j=G(d)^{-1}\mathsf{V}^\dagger\delta\Psi_j$ obey $\max_T|(x_j)_T|\le Cd^{-k}$. Discarding the $E$ exceptional coordinates of $x_j$ yields an approximation of $\delta\Psi_j$ in $\operatorname{im}P_{\mathrm{typ}}$, whence $\|(\id-P_{\mathrm{typ}})\delta\Psi_j\|_2^2\le g_0(d)\,E\,\max_T|(x_j)_T|^2\le CE/d^k$. Splitting $\delta\Psi_{j+1}=M\delta\Psi_j$ via $P_{\mathrm{typ}}$ gives $\|\delta\Psi_{j+1}\|_2\le\gamma_+\rho_k\|\delta\Psi_j\|_2+\|(\id-P_{\mathrm{typ}})\delta\Psi_j\|_2+\|(\id-P_{\mathrm{typ}})\delta\Psi_{j+1}\|_2$, and iterating $j$ steps yields (for large $k$, where $\gamma_+\rho_k\le 1/2$)
\be\label{eq:doped-state-iter}
\sqrt{\mathcal{R}_j} \le (\gamma_+\rho_k)^j\sqrt{\mathcal{R}_0} + C\sqrt{d_{\mathrm{sym}}E/d^k} .
\ee
Fixing any $\eta>0$, we set $j=\lfloor(1+\eta/2)\frac{k^2\ln q}{2h\ln k}\rfloor$ and $t=\lceil(1+\eta)\frac{k^2\ln q}{2h\ln k}\rceil$. The first term in \cref{eq:doped-state-iter} vanishes as $k\to\infty$, and the remaining $t-j$ steps contract $\sqrt{\mathcal{R}_j}$ by $b^{t-j}$, which suppresses the second term as well because $d_{\mathrm{sym}}/d^k\le 1$ and $(t-j)\ln(1/b)=\Theta(k^2/\ln k)\gg\ln E$. Together with the lower bound, this proves \cref{eq:doped-threshold} for $\mathcal{R}_t$ uniformly in $n\ge k$.

\bibliography{refs1}

\end{document}